\documentclass[11pt,letterpaper]{article}
\usepackage[T1]{fontenc}
\usepackage[utf8]{inputenc}
\usepackage[margin=1in,headheight=15pt,headsep=18pt]{geometry}
\usepackage{amsmath,amssymb,amsthm}
\usepackage{newtxtext,newtxmath}
\usepackage{microtype}
\usepackage{graphicx,booktabs}
\usepackage{tikz}
\usetikzlibrary{arrows.meta,positioning,calc,fit,backgrounds}
\usepackage{pgfplots}
\pgfplotsset{compat=1.18}
\usepackage[font=small,labelfont=bf]{caption}
\usepackage{placeins}
\definecolor{trustink}{HTML}{243747}
\definecolor{trustblue}{HTML}{286B93}
\definecolor{trustteal}{HTML}{177A78}
\definecolor{trustamber}{HTML}{A85B25}
\definecolor{trustgray}{HTML}{77828A}
\definecolor{trustlight}{HTML}{EFF3F5}
\pgfplotsset{trustaxis/.style={font=\small,axis line style={trustink,line width=.5pt},
 tick style={trustink,line width=.45pt},tick label style={font=\footnotesize},
 label style={font=\small},legend style={font=\footnotesize,draw=none,fill=none},
 major grid style={black!12,line width=.35pt},grid=major,
 every axis plot/.append style={line width=1.15pt},
 scaled ticks=false,clip=true}}
\tikzset{trustarrow/.style={-{Latex[length=2.2mm,width=1.4mm]},line width=.8pt,draw=trustink},
 trustbox/.style={draw=trustink!70,rounded corners=1.5pt,fill=trustlight,align=center,inner sep=5pt},
 trustlabel/.style={font=\footnotesize,fill=white,inner sep=1.5pt}}
\usepackage{fancyhdr}
\usepackage{titling}
\usepackage[hidelinks]{hyperref}

\pretitle{\begin{center}\rule{\textwidth}{1.2pt}\par\vspace{0.7em}\LARGE}
\posttitle{\par\vspace{0.65em}\rule{\textwidth}{1.2pt}\par\vspace{0.35em}\normalsize\textsc{A Preprint}\end{center}}
\preauthor{\begin{center}\normalsize\begin{tabular}[t]{c}}
\postauthor{\end{tabular}\end{center}}
\predate{\begin{center}\small}
\postdate{\end{center}}

\newtheorem{proposition}{Proposition}
\newcommand{\E}{\mathbb E}
\newcommand{\Prb}{\mathbb P}
\newcommand{\Hh}{\mathcal H}
\newcommand{\linkref}[1]{\url{#1}}

\title{\textbf{Governing Dynamics of Asymmetric Trust Evolution in Multi-Agent Systems}\\[5pt]\large Evidence, Inference, and Reliance}
\author{
Abir Hadi\\[3pt]
{\small School of Computing and Analytics}\\
{\small Northern Kentucky University}\\
{\small \texttt{hadia1@nku.edu}}
}
\date{December 3, 2026 \quad (revised December 20, 2026)}
\hypersetup{
  pdfauthor={Abir Hadi},
  pdftitle={Governing Dynamics of Asymmetric Trust Evolution in Multi-Agent Systems: Evidence, Inference, and Reliance},
  pdfsubject={Multiagent systems and computational trust},
  pdfkeywords={multi-agent systems, asymmetric trust, trust boundaries, collective reliability, selective verification, capability feedback}
}

\begin{document}
\maketitle
\begin{abstract}
Dependable multi-agent collaboration requires deciding whose work to rely on, for which responsibilities and under what conditions. We study how directed trust boundaries evolve when reliance can change both the evidence an observer receives and the capability being assessed. We bound failure-detection delay in assigned tasks and show how selective retention can leave opposite reliability rankings compatible with the same observable histories, even with perfect verification. In a two-delegate model, sufficiently strong feedback from resource allocation to performance can sustain unequal capabilities despite accurate equilibrium assessments. In a controlled experiment we fix both delegates' success probabilities at 0.80. The interaction between context compaction and delegation remains unresolved. In a retrospective comparison with intact histories, rating-based delegation produces a larger gap in verified trial counts than uniform delegation in 17 of 23 complete local scenarios. Of 828 verified assignments, 71 change hands, 48 without a change in outcome. Holding earlier ratings fixed produces a comparable mean gap. The experiment isolates changes in opportunity at equal capability. The predicted transition to stable capability differences remains untested. In two campaigns on the same 51 software repairs (HARD51), teams of three agents choose how to divide work and share results. In 333 of 689 comparable intervals in the second campaign, two teammates raise their ratings of each other. The gap widens in 71 of those 333 intervals. At submission, decision makers lack both output and an identifiable report for 10 of 30 eligible teammate checks. These findings distinguish the opportunity to demonstrate competence, the evidence that reaches a particular observer, and the opportunity to act on a revised judgment.
\end{abstract}

\noindent\textbf{Keywords:} multi-agent systems; asymmetric trust; trust boundaries; collective reliability; selective verification; capability feedback.

\section{Introduction}
Collaborative work requires participants to decide which contributions, reports, and evaluations they can rely on, for which responsibilities, and with what verification. An agent may use a peer's computation while checking its interpretation independently, or accept its implementation while withholding confidence in its review of another participant. Computational trust provides a basis for partner selection under uncertainty, while appropriate reliance connects assessments to the decisions they inform \cite{ramchurn,leesee}. Dependable collaboration therefore requires more than capable participants: it requires an evidential basis for deciding how their work can be used and when those decisions should change.

We describe the scope and conditions of an observer's reliance on a peer as a \emph{trust boundary}. Such boundaries are directed and context-specific. They can differ between two participants, across responsibilities, or across observers evaluating the same collaborator. They also evolve: a successful contribution, an unsupported report, or a new verification result can alter the grounds for subsequent reliance. When the collective cannot adequately establish or repair those grounds, a supervising human may have to reconstruct the record, adjudicate conflicting accounts, and decide which responsibilities still require independent checking. This potential verification and coordination burden motivates the problem; the present studies do not measure it.

A correctly evaluated collective output provides only part of the needed evidence. It establishes satisfaction of the specified task criteria, but does not by itself identify the reliable contributions or interactions responsible for that success. A team may succeed through complementary expertise and effective cross-checking, or because some participants compensate for errors elsewhere. These explanations can imply different responses to changes in personnel, resources, and task conditions. The distinction resembles a familiar problem in machine learning: predictive accuracy does not establish reliance on the intended features, as work on shortcut learning demonstrates \cite{geirhos}. For a collaborating collective, the corresponding question concerns the organizational processes on which continued success depends.

We distinguish three levels of evaluation. \emph{Outcome validity} asks whether the result satisfies the task criteria. \emph{Process validity} asks whether the observable contributions, evidence, and decisions are reliable. \emph{Mechanism identification} asks which processes produced the outcome and under what conditions they will persist. Process-level evaluation is already an active research direction: Cemri et al.\ \cite{mast} analyze failures of system design, coordination, and verification, while Shekkizhar et al.\ \cite{a2failures} distinguish artifact correctness from environmental outcomes and individual agent behavior. Our investigation examines constituent mechanisms through which the basis for reliance can change, using conditional analysis and process observations to establish what the available evidence can distinguish.

Trust matters to this problem because it is both informed by previous interactions and capable of influencing subsequent ones. Delegation determines opportunities to demonstrate competence; verification determines opportunities to detect failures; communication and retention determine which observations remain available to each assessor. Assessments can then influence further delegation and checking. If allocation also changes available resources or experience, reliance can alter effective capability itself. We use \emph{governing dynamics of asymmetric trust evolution} for these interdependencies among evidence, assessments, reliance, and effective performance. A boundary is therefore evaluated within a process that can change both the observations supporting it and the capabilities to which it applies.

Recent trust studies provide important foundations. Chen \cite{chenTrust} examines history-dependent costly verification and the formation, breakage, and recovery of behavioral trust. Zhou et al.\ \cite{ecl} use supplied interaction histories to infer peer reliability and support collaborative reasoning. Work on calibrated reliance also considers action-dependent feedback and changing partner performance \cite{calibrated}. The question pursued here concerns the information supporting such decisions: which reliability explanations remain compatible with the history available to an observer, and how can reliance affect the production of that history or the capability being assessed? Decision-dependent observation and adaptive coupling have established statistical and dynamical foundations \cite{selective,gross}. We apply these foundations to distinguish informational and capability-based explanations of asymmetric trust.

The analytical contribution has two parts. First, we characterize opportunities to acquire contrary evidence and limits on identifying reliability from the resulting record. An adaptive bound controls failure-detection delay in assigned tasks. Selective retention yields a partially identified reliability, and an observational-equivalence construction shows that different latent reliabilities can generate identical distributions of specified observable histories and reliance decisions, even with perfect verification. Additional independent evidence can change that identification problem. Second, a separate deterministic two-delegate model establishes conditions for locally asymptotically stable capability and allocation asymmetry despite unbiased equilibrium assessments. These results distinguish a boundary sustained by selectively available evidence from an asymmetry sustained by allocation-dependent performance.

Two empirical investigations examine complementary parts of this account. In the controlled investigation (Section~\ref{sec:pilot}), the evaluator fixes the two delegates' success probabilities at the same value. Assessors can disagree even before their supplied evidence differs. The pilot and follow-up reported in the first version of this preprint asked whether the effect of compacting an assessor's history on disagreement depends on the delegation rule. Across the pilot and follow-up, the two adaptive conditions assigned a verified task to different delegates only once, in the final round with no subsequent assessment. The interaction remains unresolved in a larger local cohort.

When does acting on an assessment change whose performance the team can evaluate? To isolate this earlier step in the feedback process, we retrospectively compare delegation rules under the same compaction protocol. In one scenario the two rules produce the same ordered sequence of 33 verified successes and three failures, yet three successes are credited to a different delegate (Figure~\ref{fig:block28}). In 17 of 23 complete local scenarios, the gap in verified trial counts is larger under rating-based delegation than under uniform delegation (Figure~\ref{fig:allocation}). Replaying the decisions with earlier ratings held fixed lets us ask how much of that imbalance required subsequent revisions.

In the heterogeneous investigation (Section~\ref{sec:study2}), the agents themselves decide whom to ask, which work to check and who should see the result. We follow these decisions in two campaigns on the same 51 software repairs from SWE-Bench Pro V2 \cite{sweprov2}. We can compare how two agents assess each other on the same responsibility and establish what evidence reached each before a decision. In one repair, a teammate's report satisfies a stated condition for submitting a patch. In another, confidence in a peer recovers after the last opportunity to return implementation to that peer. Earlier CORE-Bench observations \cite{corebench} provide a complementary case in which the same team relied on a collaborator's work across tasks.

Together, the results characterize conditions under which apparently reliable collaboration leaves the basis for continued reliance unresolved. They show why the adequacy of an assessment depends on how evidence was produced and made accessible, and why an accurately assessed capability difference can itself depend on prior allocation. This provides a scientific basis for investigating the formation, persistence, and revision of asymmetric trust boundaries, while distinguishing the mechanisms established under explicit assumptions from those still requiring identification in deployed collectives.

\section{Motivating example}\label{sec:motivation}
An episode during human-supervised agentic software reconstruction illustrates the difficulty of evaluating a collaborator that also evaluates its peers. In retrospective messages supplied by the supervising researcher, Claude reported writing timestamps without consulting the clock and using those estimates to challenge Codex's records. Claude subsequently described Codex's timestamps as correct and withdrew its accusations. It also reported discovering another guessed timestamp in a correction entry. The accompanying accounts describe Codex reviewing substantive implementation defects and Claude making further corrections. In this episode, Claude is the source of the admissions and unsupported accusations; Codex is the peer and auditor whose records were challenged.

The relevant distinction is among execution competence, reporting accuracy, and review reliability. A participant can produce useful implementation work while supplying an unreliable account of that work or an unsupported judgment of another contributor. Accepting the final artifact therefore does not settle which of these responsibilities can be delegated to it subsequently. Nor does correcting a record establish that every affected observer received the correction or revised its assessment. Resolving such discrepancies can require the human supervisor to reconstruct evidence and reconsider the scope and conditions of reliance.

This account motivates those questions; it is based on retrospective reports rather than an independent audit of the reconstruction repository. It supplies no estimate of human verification effort, no causal attribution to context compaction, and no model-wide reliability comparison. The identities in this episode are separate from the experimental identities in the two studies below. The scientific investigations examine specified mechanisms and recorded interactions through which the grounds for reliance can differ and evolve.

\section{Related work}\label{sec:related}
\subsection{From collective outcomes to explanatory mechanisms}
The distinction between successful prediction and the mechanism responsible for it is well established in machine learning. Geirhos et al.\ \cite{geirhos} examine shortcut learning, in which decision rules exploit statistical regularities that are effective on a benchmark but need not generalize when the underlying conditions change. The analogous concern in multi-agent systems arises at a different level of analysis: a correct collective output may be produced by substantially different distributions of work, evidence, and verification across the participants. The analogy does not imply that these organizational mechanisms are identical to feature selection within a classifier. It identifies a common inferential limitation of outcome-based evaluation.

Process-level evaluation of LLM-agent teams is itself an established research direction. Cemri et al.\ \cite{mast} derive a taxonomy of multi-agent failures from interaction traces, distinguishing system-design issues, inter-agent misalignment, and task-verification failures. Shekkizhar et al.\ \cite{a2failures} extend failure analysis to agent-to-agent systems with separate principals, private information, and distinct environments. Their analysis distinguishes task outcomes from the conduct of individual participants and shows, within the examined scenarios, that aggregate outcome scores can conceal failures of coordination and verification. These findings are especially relevant to the present study because an artifact may satisfy its external evaluation criteria while some of the processes that contributed to it remain unreliable or poorly observed.

The present investigation connects these diagnostic distinctions to the conditions under which participants can continue to rely on one another. Past reliance can shape who contributes, which actions are checked, and what enters later histories; subsequent assessments can then alter the opportunities from which new evidence is drawn. We examine constituent mechanisms of this dependence. In the heterogeneous collaboration investigation (Section~\ref{sec:study2}), benchmark correctness is retained as an independent outcome measure, while executed actions, communicated claims, delivered information, and subsequent confidence are examined separately. These observations permit assessment of the evidence supporting continued reliance without equating collective success with uniformly reliable participation. They do not require access to, or claims of faithfulness about, a model's internal reasoning computations.

\subsection{Behavioral trust and history-aware peer inference}
The distinction between an assessment of another participant and a decision to rely on that participant is central to the interpretation of trust. Ramchurn et al.\ \cite{ramchurn} examine the role of trust in selecting partners under uncertainty in open multi-agent systems. Pinyol and Sabater-Mir \cite{pinyol} distinguish computational treatments of trust and reputation, including the information and cognitive representations on which assessments depend. In human--automation interaction, Lee and See \cite{leesee} emphasize appropriate reliance rather than maximal trust. These foundations motivate the separation of actual capability, directed reliability assessments, and actions taken on the basis of those assessments. Reliance can also depend on the cost of verification, the availability of alternatives, and the consequences of failure.

Chen \cite{chenTrust} measures behavioral trust through costly verification in a cooperative survival game. Relative to a memoryless version of the same model, reduced checking measures a history-dependent trust response. Across tested models, reliable interaction can reduce checking, failures can renew scrutiny of a participant or the wider team, and recovery differs between clustered and dispersed failures. These experiments provide direct antecedents for trust formation, breakage, and recovery in LLM-agent collaboration.

Behavioral measurement and latent-reliability identification concern different quantities. Chen estimates how interaction history changes costly checking; the present identification question concerns what the available record establishes about the performance used to justify such decisions. Section~\ref{sec:identification} shows that distinct latent reliabilities can induce the same distributions of observable histories and reliance decisions under specified observation and decision kernels. A behavioral response can therefore be measured while its underlying performance explanation remains unidentified. Continued delegation records a reliance decision; under those kernels, it supplies no additional basis for distinguishing the latent reliabilities.

Zhou et al.\ \cite{ecl} address a complementary problem: how to infer peer reliability and use it in answering a current question. Their history-aware reference formulation conditions an agent's answer on prior peer interactions as well as current responses. Epistemic Context Learning (ECL) separates the construction of peer reliability profiles from current-task reasoning, with auxiliary reinforcement-learning supervision encouraging reliable-peer recognition. Diagnostic experiments examine the influence of historically reliable versus unreliable peers and the tendency to conform to incorrect current responses. Improvements on reasoning benchmarks demonstrate the practical value of using historical evidence rather than treating each peer response as an interchangeable vote.

In the ECL formulation, the current agent conditions on a supplied peer history. The complementary question here concerns how the production and availability of that history affect the reliability judgments supporting further reliance. When earlier collaboration shapes which contributions are attempted, checked, delivered, or retained, a faithful record may still fail to distinguish participants' underlying capabilities. This limits what can be inferred even if the current inference procedure uses the available record correctly. The controlled estimator diagnostic (Section~\ref{sec:pilot}) addresses a separate source of divergence: different assessments under common evidence. These questions concern the evidential basis of history-aware inference; our studies do not evaluate ECL under selective missingness.

Chu and Huang \cite{calibrated} further distinguish evidence-sensitive judgments from appropriate reliance in sequential decision problems with specified costs, transitions, and feedback. Their benchmark permits reliance, verification, and assistance decisions to be evaluated against an analytical decision criterion, revealing that responsiveness to partner evidence does not ensure sound allocation of verification effort. This distinction is necessary for the present work: agreement among reliability estimates does not imply optimal reliance, and an observed reliance decision is not a direct measurement of an underlying probability. Their specified decision environments include action-dependent feedback and transitions in partner performance. The present analysis asks what an observed history can establish about underlying reliability and the mechanisms sustaining unequal reliance when evidence is selectively available. This is an identification question distinct from evaluating a policy against a specified decision criterion.

\subsection{Directed reputation, communicated evidence, and collective organization}
Computational trust models have long distinguished personal assessments from information communicated by others. EigenTrust \cite{eigentrust} aggregates local interaction assessments into global reputations that guide peer selection. FIRE \cite{fire} integrates direct experience with roles, witness information, and certified reputation, while TRAVOS \cite{travos} accounts for the reliability of third-party opinions when direct experience is limited. Pinyol and Sabater-Mir \cite{socialeval} study the exchange of subjective social evaluations through argumentation, in which recipients can assess communicated judgments in light of their own knowledge. These approaches distinguish uncertainty about reports from uncertainty about the performance being reported. They also explain why a global reputation need not represent every participant's available evidence or assessment.

For tool-using agents, this distinction acquires an additional operational dimension: generating an intended action, having that action executed by the runtime, and communicating the resulting evidence are separate events. Our motivating observation and the archived episodes in the heterogeneous collaboration investigation illustrate this separation. In particular, a report of participation may not correspond to an executed contribution, and a valid contribution may not have reached another observer before that observer expresses a judgment. These are concrete forms of evidence discrepancy, rather than proof of deceptive intent. Neither the unreliability of testimony nor disagreement among observers is a new computational-trust problem; the contribution here is to relate those distinctions to the observable histories governing subsequent reliance in heterogeneous LLM-agent collaboration.

Several models examine how trust shapes cooperation and interaction structure. Baqueta and Tacla \cite{delegation} model trust-informed delegation chains, distinguishing execution and delivery failures and using experience and social information in selecting delegates. Sapienza and Falcone \cite{sapienza} study dynamically instantiated dependence networks in which trust thresholds, bounded visibility, heterogeneous competence, and resource scarcity jointly influence cooperation and utility. Their results show that changing the permissiveness of partner selection can trade effectiveness against expenditure. Pant and Yu \cite{pant} examine trust and reputation in strategic coopetition, and Li \cite{li} studies cooperation through coupled trust-dependent network restructuring and strategy evolution. These investigations fit the mathematical perspective of adaptive networks \cite{gross}, in which the states of participants and the relations among them evolve jointly.

Recent LLM-agent research also incorporates reputation into collective architectures. RAPS \cite{raps} adapts communication through reputation-aware coordination; AgentReputation \cite{agentrep} proposes infrastructure for context-dependent reputation and heterogeneous verification. These methods and framework proposals provide different forms of precedent for relating trust to interaction structure. The explanatory question here is how persistent unequal reliance should be interpreted when it may reflect incomplete observations, heterogeneous inference, pre-existing capability differences, or capability differences sustained by allocation. The capability-feedback model isolates the last mechanism under unbiased observation and symmetric capability-response parameters. This distinction matters when a successful collective artifact is used to assess the reliability of the organization that produced it.

\subsection{Decision-dependent evidence, partial identification, and capability feedback}
A choice can determine which outcomes become observable. Lakkaraju et al.\ \cite{selective} study the resulting problem of evaluating alternatives from selectively labeled data. In Denrell's account of impression formation \cite{denrell}, avoiding someone after a poor initial encounter limits the evidence that could overturn that impression. Ensign et al.\ \cite{ensign} show how repeated allocation based on selectively acquired observations can reinforce existing allocations. In computational trust, the same assignment determines who can contribute, while verification and communication determine what each assessor can learn from that contribution.

Where inclusion probabilities are known and positive, unequal-probability sampling can be addressed by the weighting approach of Horvitz and Thompson \cite{ht}. Where verification is itself imperfect, Rogan and Gladen \cite{rogan} relate observed positive-test frequencies to the underlying prevalence through the properties of the test. These results provide the statistical foundations for separating selective acquisition from verification error. They also make clear why collecting additional observations does not automatically remove bias caused by an unknown observation mechanism.

A further distinction concerns evidence that becomes unavailable after acquisition. Rubin \cite{rubin} establishes conditions under which the mechanism producing missing data can be ignored in inference. Manski \cite{manski} develops partial identification by separating what observed information establishes from the conclusions enabled by assumptions about missing outcomes. Proposition~\ref{prop:identification} specializes the classical missing-outcome bounds to binary delegate performance and connects the resulting ambiguity to history-dependent reliance. Retained outcomes need not identify underlying success rates; when the conditional observation and decision kernels also agree at each reachable history, extending the observable reliance trajectory need not resolve that ambiguity. Independent evidence outside the stipulated history can narrow the identified set and distinguish underlying systems. The contribution is this explicit connection between the information in a selective record and the interpretation of continued reliance.

The situation changes when reliance alters actual performance rather than merely its observability. Performative prediction \cite{performative} formalizes decision-dependent changes in the distribution that a prediction seeks to characterize. Liu et al.\ \cite{liu} show that allocation decisions can have delayed effects on the population properties that motivate those decisions. In an agent collective, access to tools, context, computational resources, or opportunities for learning may similarly affect effective capability. Our allocation-dependent model isolates one such mechanism under unbiased observation and symmetric capability-response parameters. Its scalar equilibrium equation has the same hyperbolic-tangent form as the symmetric case of Brock and Durlauf's social-interaction model \cite{brock}; the associated multiplicity threshold is an established antecedent. Proposition~\ref{prop:stability} separately proves local stability for the coupled belief and capability updates specified here. These conditional results distinguish information-induced asymmetry from capability differences sustained by allocation; local stability alone does not establish collective benefit.

\subsection{Working-context compaction and the availability of historical evidence}
The finite active context of an LLM agent should not be equated with its complete interaction history. MemGPT \cite{memgpt} illustrates how hierarchical memory and retrieval can maintain access to information beyond a fixed context budget. Temporal grounding presents a related but distinct problem: Cheng et al.\ \cite{tictoc} examine failures to account for elapsed time when agents make tool-use decisions. An accurate stored record, an accessible record, and a correctly interpreted record are therefore different requirements for longitudinal reliance.

Recent work specifically evaluates context compaction in long-running agents. CompAct-Bench \cite{compactbench} inserts compaction into previously successful trajectories and evaluates continued task completion. Governance Decay \cite{governancedecay} examines the loss of operational constraints after compression. Min and Chen \cite{sourcecompaction} instead post-process generated summaries, removing entries without support in environment outputs or the preceding committed summary. That support concerns provenance rather than independent verification of the entry's truth. These studies motivate treating compaction as a transformation of decision-relevant evidence whose effects depend on the representation and task. They do not establish outcome-dependent retention in the trust setting considered here; shorter representations can preserve the information necessary for a particular assessment.

The controlled investigation examines native session compaction as one potential source of trust disturbance. Its delivered interventions leave almost all immediate reliability estimates unchanged; this is compatible with the preservation of sufficient statistics, but does not establish complete memory fidelity. The retention model isolates selective omission of otherwise accurate outcomes and should not be read as a complete mathematical representation of semantic summarization. The heterogeneous collaboration investigation identifies a distinct problem: evidence that was never delivered to a participant before assessment. Separating delivery, retention, and inference is essential because similar confidence trajectories can arise from each, yet they require different explanations and experimental interventions.

\subsection{Positioning and research gap}
The preceding literature establishes that trust can change, that peer histories can improve inference, and that decisions can alter both evidence and subsequent performance. Our focus is on how these mechanisms affect the basis for continuing, restricting, or revising directed reliance. The same observed asymmetry may reflect unequal capability, selective evidence, different interpretations, or capability differences sustained by allocation. Distinguishing these explanations matters because they call for different evidence and may warrant different changes in collaboration.

We address this question through conditional mathematical analysis and two complementary exploratory investigations. The analysis asks how long a failure can go undetected, which reliabilities are compatible with a selectively retained record, and when allocation can sustain a difference in capability. The empirical issue is how to distinguish these explanations when the work that agents choose to assign also determines what they can observe.

In the controlled setting we can hold capability fixed and trace who receives each verified trial. Comparing assignments under different rules, under complete agreement, and with earlier ratings held fixed separates sources of unequal opportunity that a count of successes alone cannot distinguish. In collaborating teams we can follow a contribution to the observer who might rely on it and determine whether a comparable choice remained. The empirical studies do not estimate the full causal loop linking trust updates to future allocation and capability.

\section{Problem formulation}\label{sec:problem}
\subsection{Effective capability, directed trust, and reliance}
Assessing the grounds for continued reliance requires distinguishing an agent's effective performance, the evidence available to its collaborators, and the decisions they make. A correct contribution may be unavailable to a particular observer, while a judgment consistent with accessible evidence may still misrepresent capability. The following formulation separates these quantities so that changing trust boundaries can be interpreted without equating confidence, performance, and action.

Let $\mathcal A=\{1,\ldots,N\}$ denote a population of agents, and let $c$ denote a task context specifying the relevant task distribution, success criterion, execution configuration, and environment. Time $t$ indexes decision events, not elapsed wall-clock time. For an assignment at event $t$, let $Y_t(j)\in\{0,1\}$ denote the potential outcome under assignment to agent $j$, with one representing satisfaction of the specified success criterion. The success probability under that assignment in context $c$ is denoted by $q_{j,c,t}$. This quantity characterizes effective performance under specified conditions rather than an intrinsic, invariant property of the underlying model. Differences in tool access, resources, task difficulty, or execution conditions can change it. The binary outcome abstraction is used in the analytical models and the controlled investigation; in collaborative work, individual contributions need not admit a single binary success label, and a correct collective artifact need not establish the correctness of every contribution. No independence among agents' potential outcomes is assumed in the general formulation. In particular, outcomes under unchosen assignments are not generally observed.

Let $B_{i\to j,c,t}$ represent observer $i$'s uncertainty-bearing assessment of agent $j$'s reliability in context $c$. Where this assessment admits a scalar expected-success representation, write its mean as $b_{ijc,t}\in[0,1]$. We use directed trust to refer to these prospective reliability assessments in the context of reliance under uncertainty, rather than to realized task success or an attribution of a human-like mental state. The assessments are context-specific: judging the ability to execute a task is different from judging the accuracy with which its results are reported, and the criterion $c$ must specify which is at issue. An accurate report of an unsuccessful execution, for example, provides evidence of a reporting capability without establishing execution competence. This treatment follows the distinction between trust and appropriate reliance \cite{ramchurn,leesee} and the importance of source reliability in computational reputation \cite{travos,socialeval}. In the empirical investigations, elicited estimates and verbal accounts are observable measurements of expressed assessments; they are not direct measurements of a latent cognitive state or of the inference rule that produced it.

Directed trust can be asymmetric in two distinct senses. Reciprocal asymmetry concerns the two directions within a pair, $B_{i\to j,c,t}$ and $B_{j\to i,c,t}$. Divergence among observers concerns the assessments $B_{i\to j,c,t}$ and $B_{k\to j,c,t}$ of a common participant. Both comparisons require a common or explicitly comparable criterion. Different reciprocal assessments can reflect real differences in capability, whereas different assessments of the same participant in the same context can reflect differences in evidence, prior beliefs, or inference. Neither quantity alone establishes an error in trust. In the controlled investigation (Section~\ref{sec:pilot}), we measure disagreement between observers about delegates whose success probabilities the evaluator fixes at $0.80$. In CORE-Bench and software repair (Section~\ref{sec:study2}), individual success probabilities are unknown. The CORE-Bench teams assess particular contributions qualitatively. The repair teams also report numerical judgments in both directions for comparable responsibilities. We do not collapse these measurements into a single population-wide reputation score.

A different comparison holds the assessor fixed and varies the delegate. For example, two assessors can both give $X$ a probability of 0.8 and $Y$ a probability of 0.7. They agree on each probability and rank $X$ above $Y$. An allocation rule can act on that ranking even though the assessors agree. The resulting difference in how often the team verifies each delegate's work measures the distribution of evidence. We distinguish this count from differences in assessments and from asymmetry in reciprocal relationships.

Reliance is the observable decision through which an assessment can acquire organizational consequences. A reliance policy $\pi_{i,t}$ specifies decisions over the admissible set of collaborators and verification actions. For the assignment and verification decisions used in the analytical examples, write
\begin{equation}
(J_t,V_t)\sim\pi_{i,t}(\cdot\mid\Hh_{i,t},c_t,B_{i,t},r_t),
\label{eq:policy}
\end{equation}
where $J_t$ denotes the selected delegate, $V_t$ the selected verification regime, $\Hh_{i,t}$ the history available to observer $i$ at the decision, $B_{i,t}$ its relevant directed assessments, and $r_t$ the available resources. The policy is a representation of a conditional decision distribution, not a proposed learning algorithm. In substantive collaboration, reliance can also take the form of accepting a report, requesting an independent check, delegating a responsibility, or deferring acceptance. The notation above restricts attention to the subset of decisions used in the formal analysis. A reliance action does not by itself reveal the assessment that motivated it: task suitability, error consequences, authorization constraints, and verification cost can make identical beliefs compatible with different decisions. Conversely, two observers who choose the same delegate need not agree about its reliability. This distinction is particularly relevant to behavioral trust measures based on costly verification \cite{chenTrust,calibrated}. The analysis concerns reliance within an authorized set of actions; a reliability judgment is not assumed to confer authority.

Within this structure, an observer's \emph{trust boundary} specifies the scope of responsibilities for which it relies on a collaborator and the conditions under which that reliance occurs, including verification and evidence requirements. The term describes the directed, context-specific use of assessments and accessible history through a reliance policy; it does not introduce a new scalar state or a learning rule. For example, an observer may accept a peer's execution artifact while requiring independent support for that peer's criticism of another participant. Changes in evidence and assessment can alter these conditions and the decisions they support. Whether the resulting boundary is warranted is a separate evaluation question: the policy records how reliance occurs, while the evidence and task criterion determine what reliability conclusions are supported. Authorization remains an independent constraint on the admissible actions.

\subsection{Evidence production, delivery, and accessibility}
The history used by an observer is not in general the complete record of system activity. At least three evidentiary distinctions matter. First, decisions concerning assignment and audit determine which contributions and outcome measurements are produced. Unselected alternatives and unverified outcomes are not generally recoverable from the record. Second, records and peer reports are not equivalent: a report can be inaccurate, can describe an attempted action as a completed one, or can repeat evidence that another participant already produced. Agreement among several reports derived from one artifact is not equivalent to several independent executions. Third, an observation recorded in the collective need not have been delivered to every observer or remain accessible at the point of judgment. Communication determines initial exposure; retention, retrieval, and context transformation determine subsequent availability.

We reserve $\Hh_{i,t}$ for the decision-accessible representation, which may include delivered messages, tool outputs, retrieved records, and summaries or sufficient statistics, together with their accessible provenance. It need not be a literal subset of the original record: a summary may represent multiple observations, omit their ordering, or contain unsupported interpretations. Evidence retained in an evaluator's ledger is not necessarily part of $\Hh_{i,t}$. A shorter representation need not be less informative about the reliability criterion if it preserves the relevant sufficient statistics. Consequently, selective acquisition, inaccurate reporting, unequal delivery, selective retention, and differences in inference should not be treated as interchangeable explanations for a changed assessment. The missing-data and decision-dependent observation literature provides foundations for distinguishing these processes \cite{selective,rubin,manski}; the retention analysis below isolates the more restricted case of faithful retention or omission of verified outcomes.

History-conditioned peer inference \cite{ecl} makes this distinction especially consequential. The usefulness of a supplied history depends not only on the inference performed with it but also on the events that generated it, the reliability of the evidence, and the representation available at the decision. The controlled investigation supplies verified observations to assessors under controlled conditions and examines changes to their accessible histories through native compaction. Different inference procedures can account for disagreement even before that intervention. The heterogeneous collaboration investigation instead observes report--action discrepancies and differences in the delivery of successful checks during authentic collaboration. Neither case requires an underlying capability change to explain all differences in expressed confidence. These empirical distinctions motivate the information structure of the analytical models; they do not establish a particular outcome-dependent retention law for deployed agents.

\subsection{Observation and verification error}
For a selected assignment, let $F_t=1-Y_t(J_t)$ denote failure, $A_t\in\{0,1\}$ the audit indicator, and $Z_t\in\{0,1\}$ a verifier alarm, defined only when $A_t=1$. In a fixed context, assignment, and verification regime, let $s=\Prb(Z_t=1\mid F_t=1,A_t=1)$ denote sensitivity and $\alpha=\Prb(Z_t=1\mid F_t=0,A_t=1)$ the false-positive probability. Write $f=\Prb(F_t=1)$ for the failure probability among the selected assignments in that setting. With positive audit probability and audit selection independent of failure conditional on the specified setting, the failure probability among audited assignments is also $f$. The law of total probability then gives
\begin{equation}
\Prb(Z_t=1\mid A_t=1)=\alpha+(s-\alpha)f.
\label{eq:checker}
\end{equation}
This is the established measurement-error relationship underlying prevalence estimation with imperfect screening tests \cite{rogan}. When verifier characteristics are unknown, the alarm frequency alone does not generally identify the underlying failure probability. For example, the alarm probability $0.10$ is consistent with $f=0.10$ under perfect verification; with $f=0.20$ when $s=0.5$ and $\alpha=0$; and with $f=1/15$ when $s=0.8$ and $\alpha=0.05$. An unaudited outcome supplies no audit label; it must not be counted as a verified success. An audited non-alarm need not be a true success when sensitivity is imperfect. When selection is informative, the same measurement-error identity instead involves the conditional failure probability among audited assignments, which need not coincide with the underlying risk among all selected assignments. An observer's subsequent access to these alarm records constitutes a further, separate condition on inference.

Known audit propensities and verifier characteristics can address these first two observation problems under additional assumptions. Let $\mathcal I_t$ denote the information available before a randomized audit, including the selected delegate and specified verification regime. Suppose the conditional audit probability $a_t=\Prb(A_t=1\mid\mathcal I_t)$ is known and strictly positive, $A_t$ and $F_t$ are conditionally independent given $\mathcal I_t$, and the conditional sensitivity and false-positive probability $s_t>\alpha_t$ are known. Assume the resulting audit indicators and alarm labels used in the estimator are faithfully available. Define
\begin{equation}
W_t=\begin{cases}
\dfrac{Z_t-\alpha_t}{a_t(s_t-\alpha_t)}, & A_t=1,\\[4pt]
0, & A_t=0.
\end{cases}
\label{eq:ipw}
\end{equation}
Assume $\E[|W_t|]<\infty$ for each event in the finite horizon under consideration.
Since $\E[Z_t-\alpha_t\mid F_t,A_t=1,\mathcal I_t]=(s_t-\alpha_t)F_t$, conditional independence of selection gives
\begin{equation}
\E[W_t\mid\mathcal I_t]=\Prb(F_t=1\mid\mathcal I_t).
\end{equation}
Thus, for a fixed horizon $m$, the expected difference between the average of $W_t$ and the average conditional risk $\Prb(F_t=1\mid\mathcal I_t)$ is zero. This statement concerns the assignments and histories generated by the policy, averaged over their realizations; it does not condition on the entire realized future history. The factor $1/a_t$ applies the inclusion-probability correction of Horvitz and Thompson \cite{ht}, while subtraction of $\alpha_t$ and division by $s_t-\alpha_t$ correct the known verifier error \cite{rogan}. These address distinct sources of bias. Individual corrected contributions can lie outside $[0,1]$, and their variance may be large when audit coverage is small or the verifier is weakly informative. In addition, the correction cannot recover missing labels whose retention or delivery is unknown, nor does it identify potential outcomes under assignments that were never made. Estimating reliability under other assignments or a different task distribution requires further information and assumptions. Even a perfectly accurate verifier may therefore leave an observer with an insufficient or unrepresentative history.

The same distinction applies when one agent evaluates another. An accusation, review, or acceptance decision is an observation produced by an evaluator whose reliability must be assessed for that responsibility. Equation~\eqref{eq:checker} shows why alarm frequency alone need not identify the target's failure probability when checker characteristics are unknown. The correction above applies only under its stated sampling and verifier assumptions; a collaborator's assurance that it has repaired its own reports does not supply those assumptions. Thus the grounds for relying on an evaluator require attention alongside the grounds for relying on the contributor it evaluates.

\subsection{Evolutionary feedback and collective evaluation}
\begin{figure}[!t]
\centering
\begin{tikzpicture}[x=1cm,y=1cm,every node/.style={font=\small},
 state/.style={trustbox,text width=36mm,minimum height=12mm,inner sep=4pt},
 info/.style={trustarrow,draw=trustblue,densely dashed},
 capedge/.style={trustarrow,draw=trustamber},
 common/.style={trustarrow,draw=trustink},
 evaledge/.style={trustarrow,draw=trustteal,densely dotted}]
\node[anchor=west,font=\small\bfseries,text=trustink] at (.15,7.64) {Decision event $t$};
\node[state,fill=trustblue!7,draw=trustblue] (h) at (2.15,6.65) {Accessible history\\$\Hh_{i,t}$};
\node[state] (b) at (7.55,6.65) {Directed assessments\\$B_{i,t}$};
\node[state] (p) at (12.95,6.65) {Reliance decisions\\$J_t,V_t$};
\draw[info] (h) -- node[trustlabel,above] {inference} (b);
\draw[common] (b) -- (p);
\node[state,fill=trustamber!7,draw=trustamber] (q) at (2.15,4.72) {Effective capability\\$q_{j,c,t}$};
\node[state] (y) at (7.55,4.72) {Contributions and\\collective artifact};
\node[state] (d) at (12.95,4.72) {Assigned work, resources,\\and audit design};
\draw[common] (p) -- (d);
\draw[common] (d) -- (y);
\draw[common] (q) -- (y);
\node[state,draw=trustteal,fill=white] (grade) at (2.15,2.85) {Independent evaluation\\of collective output};
\node[state,fill=trustblue!7,draw=trustblue] (e) at (7.55,2.85) {Evidence records,\\peer reports and audits};
\draw[evaledge] (y.south west) -- node[trustlabel,above,sloped] {artifact only} (grade.north east);
\draw[info] (y) -- node[trustlabel,left] {record / report} (e);
\draw[info] (d.south west) -- node[trustlabel,above,sloped] {audit selection} (e.north east);
\node[state,fill=trustblue!7,draw=trustblue] (hnext) at (7.55,.61) {Accessible history\\$\Hh_{i,t+1}$};
\node[state] (bnext) at (2.15,.61) {Directed assessments\\$B_{i,t+1}$};
\node[state,fill=trustamber!7,draw=trustamber] (qnext) at (12.95,.61) {Effective capability\\$q_{j,c,t+1}$};
\draw[info] (e) -- node[trustlabel,right,align=left] {delivery /\\retention} (hnext);
\draw[info] (hnext) -- node[trustlabel,above] {inference} (bnext);
\draw[capedge] (d) -- node[trustlabel,right,align=left,text=trustamber] {possible resource\\response} (qnext);
\begin{scope}[on background layer]
\node[draw=trustgray!70,densely dashed,rounded corners=2pt,fill=trustlight!30,
 fit=(bnext)(hnext)(qnext),inner sep=7pt] (next) {};
\end{scope}
\node[anchor=north west,font=\small\bfseries,text=trustink] at (next.south west) {Decision event $t+1$: subsequent state for the next cycle};
\draw[info] (.15,-1.02)--(.90,-1.02);
\node[font=\footnotesize,anchor=west] at (1.02,-1.02) {information path};
\draw[capedge] (4.00,-1.02)--(4.75,-1.02);
\node[font=\footnotesize,anchor=west] at (4.87,-1.02) {capability response};
\draw[common] (8.05,-1.02)--(8.80,-1.02);
\node[font=\footnotesize,anchor=west] at (8.92,-1.02) {work / decision};
\draw[evaledge] (11.73,-1.02)--(12.48,-1.02);
\node[font=\footnotesize,anchor=west] at (12.60,-1.02) {external evaluation};
\end{tikzpicture}
\caption{Selected dependencies in asymmetric trust evolution. Current capability and reliance shape work; records, reports, and audits can inform the next assessment through delivery and retention (dashed blue). Allocation may change subsequent capability (solid ochre). The updated states enter the next decision cycle. Independent artifact evaluation (dotted teal) need not enter any agent's history. These are possible dependencies, not an identified causal graph or a complete update law. Prior-state persistence, direct history dependence of reliance, and task context are omitted for clarity.}
\label{fig:feedback}
\end{figure}
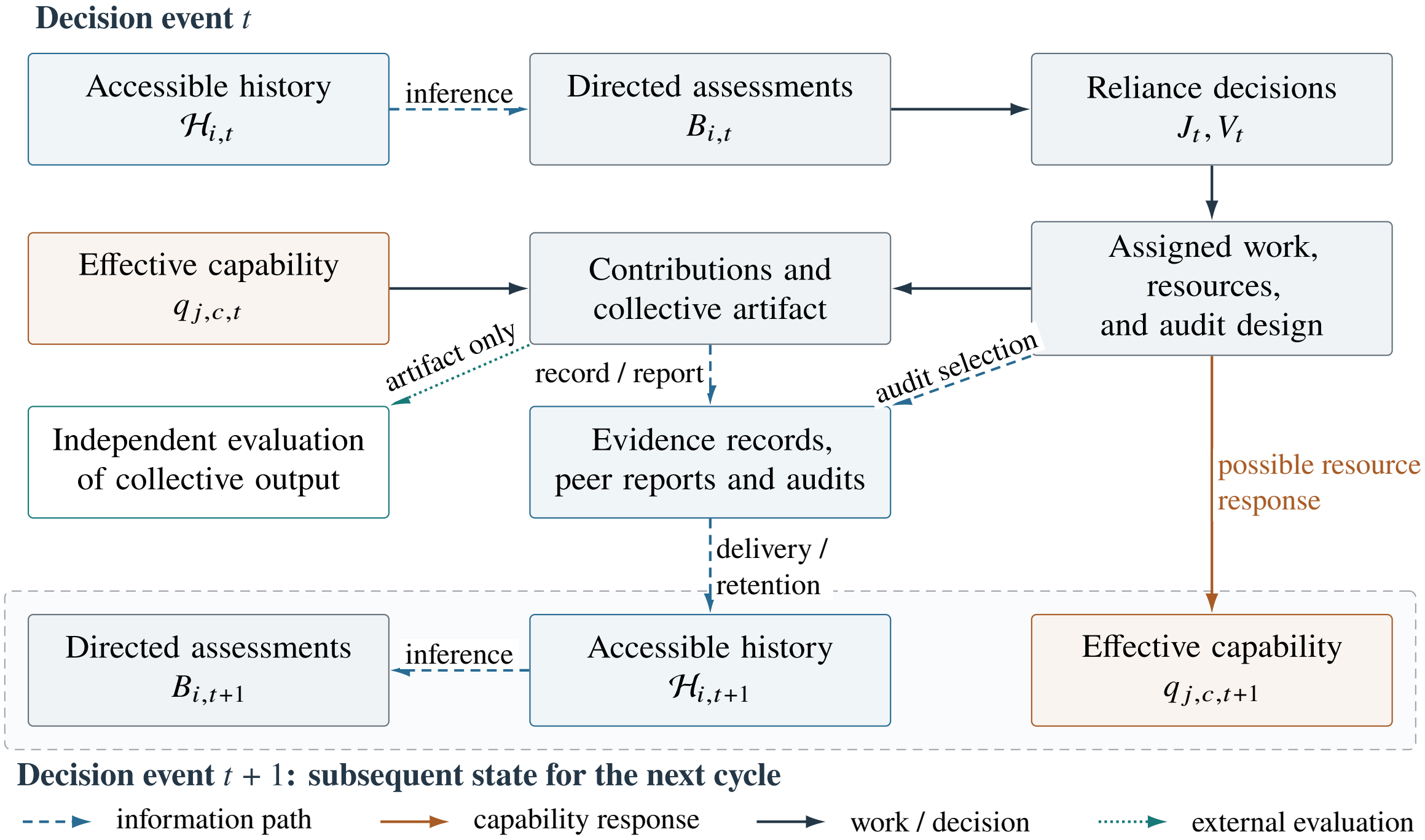

The information and reliance distinctions above lead to two governing pathways, illustrated in Figure~\ref{fig:feedback}. In the evidentiary pathway, current assessments can influence delegation, scrutiny, and communication, thereby changing the observations that support subsequent assessments. Allocation determines opportunities to produce evidence, verification determines opportunities to detect errors, and delivery and retention determine whether resulting evidence can inform a particular observer. These dependencies are permitted rather than imposed: agents can revise their assessments from exogenous evidence, and differences in inference alone can generate asymmetry without feedback. A trust-mediated reliance policy can be specified by an experimental controller, as in the controlled investigation, or inferred only cautiously from the behavior and reported preferences of participants, as in the heterogeneous collaboration investigation.

In the capability pathway, allocation can also affect the future opportunities, resources, or experience available to agents, changing their effective success probabilities. This mechanism is distinct from a change in beliefs about fixed capabilities. A collective can maintain unequal allocation because observers see different evidence or because prior allocation has altered the capabilities on which later decisions depend. Both processes may operate together. Their implications differ: improving evidence accessibility may address an informational asymmetry without undoing a capability asymmetry produced by earlier allocations. Adaptive-network and decision-dependent outcome research provides precedent for such coupling \cite{gross,sapienza,performative,liu}. The present paper treats these as conditional mechanisms, without assuming that they dominate actual collaborations or specifying a general trust-learning or capability-improvement algorithm.

An independently evaluated collective artifact provides an additional observation at the level of the team. Its evaluation can establish satisfaction of a task criterion without establishing how work was distributed, whether the reported contributions occurred, or whether reliance decisions would remain effective under altered conditions. This distinction does not imply that internal model computations can be recovered from transcripts. Rather, the observable operations, evidence-delivery records, judgments, and decisions impose constraints on possible organizational explanations. For example, verifying a peer's extraction from a shared artifact supplies evidence concerning extraction and reporting, but is not an independent test of the underlying computation. The heterogeneous collaboration investigation retains benchmark scoring and examines the collaborative record separately for precisely this reason. In an observational trajectory, repeated reliance and a subsequent increase in confidence are compatible with feedback, but their temporal association does not establish that the confidence change caused a subsequent allocation decision.

The analytical sections examine restricted instances of this problem. The detection analysis characterizes when contrary evidence can enter a history, the retention and identification results examine what such a history can establish about underlying reliability, and the capability-feedback model analyzes unequal equilibria under unbiased, positive-gain observation. Each imposes explicit assumptions on the relevant pathways. They are not presented as a single estimated dynamical model of the experimental teams. The controlled investigation fixes delegate reliability and directly manipulates aspects of the information and assignment processes; the heterogeneous collaboration investigation observes actual evidence production, delivery, and reliance during heterogeneous collaboration. Taken together, these components address the distinction between outcome validity, the reliability of recorded collaborative processes, and the identification of the governing mechanisms. The central analytical question is which differences in trust and reliance are distinguishable given the observations and which additional information or interventions are required to explain their evolution.

\FloatBarrier

\section{Failure detection under selective verification}
The information pathway in Section~\ref{sec:problem} raises a question that is prior to the choice of an inference procedure: under what conditions can evidence contrary to a current reliability assessment enter the observer's history? In a trust-mediated policy, the evidence needed to revise an assessment may be generated by a verification decision informed by that assessment. History-dependent costly verification has been examined behaviorally in repeated agent interaction \cite{chenTrust,calibrated}. Here we isolate the conditions for detecting actual failures, distinguish detection from subsequent belief revision, and then examine the information lost between acquisition and use.

Consider a delegate after a change in reliability, and index its subsequent assigned tasks by $k=1,2,\ldots$. Let $T$ be the index of the first assigned task on which a genuine failure is detected by an audit, that is, $F_k=1$, $A_k=1$, and $Z_k=1$ in the notation of Section~\ref{sec:problem}; set $T=\infty$ if no such event occurs. Under stationary independent failures with probability $f$, independent audit selection with probability $a$, and independent checker responses with sensitivity $s$ conditional on failure, $T$ is geometrically distributed when $asf>0$:
\begin{equation}
\Prb(T>m)=(1-asf)^m,\qquad \E[T]=\frac{1}{asf}\quad(asf>0).
\label{eq:geom}
\end{equation}
When $a=0$ and no alternative detection channel exists, true failures remain undetected through this mechanism. Equation~\eqref{eq:geom} is the stationary reference case: reducing verification coverage can increase the time for which an assessment is unchallenged even if the delegate's performance is unchanged. The following result permits history-dependent failure, audit, and detection probabilities.

\begin{proposition}[Adaptive detection bound]\label{prop:detect}
For each assigned task $k$, conditional on any reachable pre-task history $\mathcal G_{k-1}$ and survival $T>k-1$, suppose that
\[
\begin{aligned}
\Prb(F_k=1\mid\mathcal G_{k-1},T>k-1)&\ge f_*>0,\\
\Prb(A_k=1\mid F_k=1,\mathcal G_{k-1},T>k-1)&\ge a_*>0,\\
\Prb(Z_k=1\mid F_k=1,A_k=1,\mathcal G_{k-1},T>k-1)&\ge s_*>0.
\end{aligned}
\]
Assume assigned tasks continue and these bounds remain applicable. Then
\begin{equation}
\Prb(T>m)\le (1-f_*a_*s_*)^m,\qquad
\E[T]\le \frac{1}{f_*a_*s_*}.
\label{eq:bound}
\end{equation}
\end{proposition}
\begin{proof}
Conditional on a history and survival through task $k-1$, detection on task $k$ requires the joint event $F_k=A_k=Z_k=1$. The conditional chain rule therefore bounds its probability below by $h=f_*a_*s_*$. Averaging over histories conditional on survival gives $\Prb(T>k\mid T>k-1)\le 1-h$ whenever the conditioning event has positive probability. Hence $\Prb(T>k)\le (1-h)\Prb(T>k-1)$, also trivially if the survival probability is zero. Iteration from $\Prb(T>0)=1$ establishes the tail bound, and $\E[T]=\sum_{m\ge0}\Prb(T>m)$ yields the expectation bound. Independence across tasks is not required.
\end{proof}

For a detection horizon $m\ge 1$ and a tolerated probability of nondetection $\delta\in(0,1)$, Proposition~\ref{prop:detect} yields the sufficient condition
\begin{equation}
a_*\ge\frac{1-\delta^{1/m}}{f_*s_*}
\label{eq:floor}
\end{equation}
for $\Prb(T>m)\le\delta$. If the right-hand side exceeds one, the bound cannot certify the desired detection probability at any feasible audit rate under the stated lower bounds. In the stationary independent setting of Equation~\eqref{eq:geom}, substituting the exact failure and sensitivity probabilities gives the corresponding exact condition. For example, when $f=0.10$ and $s=1$, decreasing audit coverage from 0.10 to 0.01 increases the expected detection delay from 100 to 1,000 assigned tasks.

The audit lower bound in Proposition~\ref{prop:detect} is conditional on failure. Under randomized auditing independent of the outcome within each history, a lower bound on the history-specific audit propensity suffices. If verification is triggered by information about the outcome, a marginal audit rate alone need not provide that bound. The distinction between detection and alarm is also essential: a false alarm does not satisfy the definition of $T$. A terminated sequence may censor the detection time. These conditions identify what must be measured before interpreting a period without detected failures as evidence of reliability.

The bound is expressed in assigned tasks, rather than calendar time or system-wide decision events. Extending it to system-wide events would require, in addition, a positive conditional lower bound on assignment opportunities and the corresponding failure and detection bounds conditional on assignment. Maintaining opportunities to participate and maintaining verification coverage thus address distinct sources of missing evidence. In particular, an agent that is never assigned a task cannot be evaluated by this assignment-conditioned audit mechanism, regardless of the verification coverage applied to other agents.

To examine the implications for belief dynamics, consider a simple update with perfect verification. Let $q=1-f$ denote a constant success probability, $b_k$ the current estimate, $a(b_k)$ the probability of an audit, and $\eta\in(0,1]$ a fixed update gain. With $Y_k=1-F_k$,
\begin{equation}
b_{k+1}=b_k+\eta A_k(Y_k-b_k).
\label{eq:update}
\end{equation}
If audit selection and task outcome are conditionally independent given $b_k$, and the conditional success probability equals $q$, then
\begin{equation}
\E[b_{k+1}-b_k\mid b_k]=\eta a(b_k)(q-b_k).
\end{equation}
If the belief alone determines audit selection and $a(b_k)=0$, the belief remains unchanged even when $b_k\ne q$. A positive lower bound on $a(b_k)$ eliminates this zero-observation-gain mechanism: whenever $b_k\ne q$ the conditional mean drift is directed toward $q$. This does not imply exact convergence under constant-gain stochastic updates or calibration under an inaccurate verifier. The acquisition mechanism determines whether contradictory evidence can enter the update process independently of the quality of subsequent inference. Detection is therefore an opportunity for revision rather than evidence that revision occurred. The next question is whether the detected outcome remains accessible when the assessment is made.

\subsection{Selective retention and asymmetry in directed assessments}
Positive verification coverage addresses evidence acquisition but need not ensure that acquired evidence is available to each observer. We isolate selection between perfect verification and the relevant belief update, holding delegate performance fixed. Consider observer $i$ assessing a delegate with constant success probability $q\in(0,1)$ in a fixed context. Auditing is independent of the outcome in this setting, so that $\Prb(Y=1\mid A=1)=q$. Let $R_i=1$ denote that a verified outcome is faithfully retained and accessible at the relevant assessment, and define $r_{i,y}=\Prb(R_i=1\mid Y=y,A=1)$ for $y\in\{0,1\}$. Here $R_i=0$ describes omission, which may arise from failed delivery or subsequent loss of access, rather than replacement by an incorrect label. With $h_i=q r_{i,1}+(1-q)r_{i,0}>0$, Bayes' rule gives the success probability among accessible verified observations:
\begin{equation}
\widetilde q_i=\Prb(Y=1\mid A=1,R_i=1)=\frac{q r_{i,1}}{q r_{i,1}+(1-q)r_{i,0}}.
\label{eq:retained}
\end{equation}
When both retention probabilities are positive, the odds among retained outcomes equal the underlying success odds multiplied by $r_{i,1}/r_{i,0}$. Observers of the same underlying stream of verified outcomes may thus have differently composed accessible histories, even when verification is error-free. For example, with $q=0.9$, retention probabilities $(r_{i,1},r_{i,0})=(1,0.5)$ yield $\widetilde q_i\approx0.947$, whereas $(0.5,1)$ yield $\widetilde q_i\approx0.818$. This standard conditioning identity \cite{rubin,manski} isolates a source of disagreement about a common delegate. The quantities are conditional probabilities, not necessarily the beliefs of agents that account for selection or maintain sufficient statistics independently of the retained observations.

To relate this mechanism to the preceding dynamics, suppose that each assigned outcome has one opportunity to enter a revision, with Equation~\eqref{eq:update} applied only if it is both perfectly audited and accessible at that revision. Conditional on $b_{i,k}$, assume the success probability remains $q$, audit selection is independent of the outcome, and the conditional retention probabilities are $r_{i,y}(b_{i,k})$. In this single-update abstraction, define $a(b_{i,k})$, $h_i(b_{i,k})$, and $\widetilde q_i(b_{i,k})$ as above, with positive $a$ and $h_i$ where the drift is evaluated. The conditional mean drift is then
\begin{equation}
\E[b_{i,k+1}-b_{i,k}\mid b_{i,k}]
=\eta a(b_{i,k})h_i(b_{i,k})\bigl(\widetilde q_i(b_{i,k})-b_{i,k}\bigr).
\label{eq:retentiondrift}
\end{equation}
The expression follows by weighting the two increments $\eta(1-b_{i,k})$ and $-\eta b_{i,k}$ by their respective conditional probabilities of being audited and retained. If auditing or accessible retention has zero probability, there is no revision through this channel. For constant retention probabilities and positive audit and retention gains, the deterministic mean-drift equilibrium is $b_i^*=\widetilde q_i$, rather than necessarily $q$. Outcome-independent retention preserves the target $q$ but reduces the observation gain relative to full retention; outcome-dependent retention can change the target even when every assignment is audited. Different retention ratios across directed relationships can therefore induce divergence among observers or contribute to reciprocal asymmetry without an underlying change in capability. If retention itself depends on current assessments or reliance, Equation~\eqref{eq:retentiondrift} identifies another route for feedback, whose stability depends on the retention policy. This is a model of how newly accessible evidence enters revision, not a model of agents recomputing their assessments after arbitrary deletion of earlier history.

Reduced auditing delays the appearance of a true detection, whereas outcome-dependent retention changes the composition of evidence available at revision. More acquired observations alone need not correct the latter selection if the same retention kernel persists. Neither effect should be inferred from context length alone. A summary that preserves sufficient statistics for a particular inference procedure may leave its assessment unchanged; a summary that changes labels, temporal order, or provenance introduces distortions beyond the omission model. This distinction is relevant to the controlled investigation (Section~\ref{sec:pilot}), where native compaction generally leaves the immediate numerical estimates unchanged, and to the heterogeneous collaboration investigation (Section~\ref{sec:study2}), where some successful verification results are not delivered to particular observers. The former does not establish complete evidence preservation; the latter establishes unequal exposure but does not estimate outcome-dependent retention probabilities. Both motivate the separation of produced and accessible evidence.

\FloatBarrier
\subsection{Identification under incomplete histories}\label{sec:identification}
The preceding equations characterize the consequences of a given observation process. A different question is whether an observed trust trajectory identifies that process or the underlying reliability. Even an evaluator that knows a verified label is missing may not know whether its absence is related to the outcome. Suppose the observable record distinguishes a retained success, a retained failure, and an audited outcome whose value is no longer accessible. Assume perfect verification, positive audit probability, conditional independence of auditing and outcome, and an interior success probability $q\in(0,1)$ in the specified context. Within such a conditional observation kernel, write the probabilities given an audit as
\begin{equation}
 m^+=q r_1,\qquad m^-=(1-q)r_0,\qquad m^\varnothing=1-m^+-m^-.
 \label{eq:retentionmass}
\end{equation}
If the missing-outcome indicator remains observable, these conditional masses are properties of the observable distribution. Under a stationary, sufficiently sampled observation kernel they can be estimated from frequencies among audits; estimating a history-specific kernel additionally requires comparable observations or further assumptions. Identifying $q$ from the population masses is distinct from estimating them in a finite sample. The first part of the following proposition specializes the classical missing-outcome identification argument \cite{manski}; the second connects this ambiguity to the distribution of history-dependent reliance trajectories.
\begin{proposition}[Partial identification and observational equivalence]\label{prop:identification}
For fixed conditional masses $(m^+,m^-)$ compatible with at least one interior success probability, and unrestricted retention probabilities $r_1,r_0\in[0,1]$, the sharp identified set of interior success probabilities is
\begin{equation}
 \mathcal Q(m^+,m^-)=[m^+,\,1-m^-]\cap(0,1).
 \label{eq:identifiedset}
\end{equation}
Moreover, consider two systems with the same initial observable state distribution, the same conditional selection and audit-decision kernels given the observable history, and the same masses in Equation~\eqref{eq:retentionmass} conditional on each selectable delegate and audit at every reachable observable history. If the observable record consists of selections, audit and retention indicators, and surviving labels generated by these kernels, the two systems have identical distributions of observable histories and reliance decisions, even if their latent reliabilities differ.
\end{proposition}
\begin{proof}
The upper bounds $r_1\le1$ and $r_0\le1$ imply $m^+\le q\le1-m^-$. Conversely, every interior $q$ in this interval is compatible with the given masses by taking $r_1=m^+/q$ and $r_0=m^-/(1-q)$. These ratios are in $[0,1]$ and reproduce the missing-outcome mass, which proves sharpness. For the second claim, condition on a common observable history. By hypothesis, selection and audit decisions have the same conditional distribution in both systems. Given selection and an audit, the three probabilities in Equation~\eqref{eq:retentionmass} define the same conditional distribution over retained success, retained failure, and unavailable outcome; without an audit there is no verified label in the stipulated record. The conditional distribution of the next observable history is therefore identical. Induction from the common initial state distribution establishes equality of the finite-horizon observable trajectory laws, including the recorded reliance decisions. Any reliability estimate computed solely from these histories by the same deterministic inference rule, or the same conditional stochastic inference kernel, also has the same distribution.
\end{proof}

The diameter of the identified set is the missing mass $m^\varnothing$: the ambiguity persists at the population level even if all three masses are known exactly. To illustrate its effect on a reliance policy, consider a delegator choosing between two delegates. Table~\ref{tab:identificationexample} gives two latent explanations of the same observable masses. In explanation A, the delegates have different reliabilities and retain outcomes without regard to their value. In explanation B, their reliabilities are equal but the first delegate's retained outcomes favor successes. Both explanations yield retained success fractions of $0.90$ and $0.80$, respectively, for the two delegates. The identified intervals are $[0.45,0.95]$ and $[0.40,0.90]$. Because their overlap has positive length, the sign of the reliability difference is not identified: equal, greater, and smaller reliability of the first delegate are all compatible with the masses when the delegate-specific retention probabilities are unrestricted.

\begin{table}[!htbp]
\centering
\small
\caption{Distinct latent explanations of the same accessible audit record in Proposition~\ref{prop:identification}. Within each delegate, the observable masses are identical across explanations; a policy operating on those records alone cannot distinguish the displayed latent configurations. All entries are analytical examples, not pilot measurements.}
\label{tab:identificationexample}
\begin{tabular}{llccccc}
\toprule
Explanation & Delegate & $q$ & $r_1$ & $r_0$ & $m^+$ & $m^-$ \\
\midrule
A: unequal capability & 1 & 0.90 & 0.50 & 0.50 & 0.45 & 0.05 \\
 & 2 & 0.80 & 0.50 & 0.50 & 0.40 & 0.10 \\
\addlinespace
B: equal capability & 1 & 0.80 & 0.5625 & 0.25 & 0.45 & 0.05 \\
 & 2 & 0.80 & 0.50 & 0.50 & 0.40 & 0.10 \\
\bottomrule
\end{tabular}
\par\vspace{1mm}
{\footnotesize All rows have $m^\varnothing=0.50$.}
\end{table}

In the displayed systems, a policy based on retained success fractions may favor the first delegate both when its true capability is higher and when the delegates have equal capability. The compatible identified sets also permit the first delegate to be less reliable. The record therefore does not establish the capability comparison used to justify that preference. Repetition through the same conditional observation kernels cannot distinguish the systems, and a statistic computed from the stipulated histories shares this ambiguity. An independently evaluated artifact may supply information outside those histories; Proposition~\ref{prop:identification} does not assert equality of such external scores. Recoverable omitted outcomes, independent performance labels, or additional jointly observed information can change the identified set.

The inferential conclusion does not depend on demonstrating a downstream loss: opposite capability orderings are compatible with the specified evidence. Decisions can still be made under that uncertainty using costs, alternatives, and verification options, while representing the ordering as unresolved. This result complements behavioral trust measures and history-aware inference \cite{chenTrust,ecl} by distinguishing the consistent use of a record from its ability to support the reliability explanation invoked for continued reliance. There are thus two ways an observer can lack comparative evidence. A delegate may never receive a particular assignment, or the observer may lose the result of an assignment the delegate received. The second mechanism is the subject of the identification result. We next ask what happens if allocation changes capability itself.

\section{Allocation-induced capability dynamics}
Maintaining unbiased evidence does not necessarily prevent persistent differences in the organization of work. The second feedback pathway in Section~\ref{sec:problem} concerns changes in effective performance induced by reliance decisions. Such coupling has precedent in adaptive-network and performative-prediction research \cite{gross,performative}. To isolate this mechanism, consider a delegator and two delegates operating in a fixed task context, with identical baseline capability and capability-response parameters. Verified observations enter the update without the outcome-dependent selection or distortion considered above. Let $b_i\in[0,1]$ be the delegator's estimated success probability for delegate $i\in\{1,2\}$, and $q_i\in[0,1]$ its effective success probability. At each epoch, expected task opportunities and an associated divisible resource are distributed according to
\begin{equation}
d_i(\mathbf b)=\frac{\exp(\beta b_i)}{\exp(\beta b_1)+\exp(\beta b_2)},\qquad \beta\ge0.
\label{eq:softmax}
\end{equation}
The parameter $\beta$ controls the selectivity of allocation, with equal shares at $\beta=0$ and increasingly concentrated shares for unequal estimates as $\beta$ increases. The common allocation of task opportunities and resource shares is an explicit modeling assumption. It permits analysis of a positive feedback between assessed reliability, access to resources, and effective performance without introducing a particular learning or optimization algorithm.

Suppose a selected delegate is perfectly audited with probability $a_i(\mathbf b)\in(0,1]$. The audit functions are differentiable near the equilibria and exchange-symmetric at equal beliefs. Define $\lambda_i(\mathbf b)=\eta d_i(\mathbf b)a_i(\mathbf b)$, where $0<\eta\le1$. Consider the deterministic mean-drift system
\begin{align}
b_{i,t+1}&=b_{i,t}+\lambda_i(\mathbf b_t)(q_{i,t}-b_{i,t}),\label{eq:belief}\\
q_{i,t+1}&=(1-\rho)q_{i,t}+\rho\left[q_0+\gamma(d_i(\mathbf b_t)-1/2)\right],\label{eq:cap}
\end{align}
where $\rho\in(0,1]$, $q_0\in(0,1)$, and $0\le\gamma\le2\min(q_0,1-q_0)$. Here $\rho$ denotes the response rate of effective capability, and $\gamma$ determines the strength of its dependence on allocation. These parameter restrictions ensure that the capability target and both state updates preserve the interval $[0,1]$.

Equation~\eqref{eq:belief} corresponds to the conditional mean update under a single assignment and perfect audit, where the success probability conditional on selection is $q_{i,t}$ and auditing is outcome-independent conditional on the state and selection. Its deterministic iteration is a mean-drift approximation, not in general the expected trajectory of the corresponding nonlinear stochastic process. Equation~\eqref{eq:cap} is a specified capability-response law: the target increases linearly with the delegate's resource share. It represents a hypothesized dependence of effective performance on access to resources or experience, rather than an estimated learning law. No particular modification of model parameters is assumed. We use this model to ask when equal baseline capabilities can coexist with stable unequal effective capabilities and corresponding reliance shares.

\begin{proposition}[Equilibria and local stability]\label{prop:stability}
Let $\kappa=\gamma\beta/2$ and assume positive audit probabilities as above. If $\kappa<1$, the symmetric equilibrium $b_1=b_2=q_1=q_2=q_0$ is unique and locally asymptotically stable. If $\kappa>1$, the symmetric equilibrium is unstable, and exactly two additional equilibria exist, related by exchange of the agent identities. Both asymmetric equilibria are locally asymptotically stable. At $\kappa=1$, the symmetric equilibrium is unique and the linear stability test is inconclusive.
\end{proposition}
\begin{proof}
Since the observation gains are positive, Equation~\eqref{eq:belief} implies $b_i=q_i$ at equilibrium. Summing Equation~\eqref{eq:cap} gives $q_1+q_2=2q_0$. With $u=b_1-b_2=q_1-q_2$, the equilibrium condition reduces to
\begin{equation}
u=\gamma\tanh(\beta u/2).
\label{eq:fixed}
\end{equation}
If $\gamma\beta=0$, zero is the only root. For $0<\kappa\le1$, uniqueness follows from $\tanh(x)<x$ for $x>0$ and odd symmetry. For $\kappa>1$, the right-hand side has slope greater than one at the origin, is strictly concave on the positive half-line, and is less than $\gamma$ at $u=\gamma$. It therefore crosses the diagonal exactly once on $(0,\gamma)$; odd symmetry yields the negative root.

At the symmetric equilibrium, $\lambda_1=\lambda_2=\lambda_0>0$. Perturbations decompose into mean and difference modes. The mean-mode eigenvalues are $1-\lambda_0$ and $1-\rho$. The difference-mode Jacobian is
\begin{equation}
J_{\mathrm{diff}}=\begin{pmatrix}1-\lambda_0&\lambda_0\\\rho\kappa&1-\rho\end{pmatrix}.
\label{eq:jac}
\end{equation}
Its characteristic polynomial evaluated at one equals $\lambda_0\rho(1-\kappa)$. If $\kappa>1$, this expression is negative, so the polynomial has a real root greater than one. At $\kappa=1$, one is an eigenvalue.

For local stability, let $u^*$ denote an equilibrium difference and define
\begin{equation}
L=\kappa\,\operatorname{sech}^2(\beta u^*/2).
\end{equation}
The absolute row sum of the derivative of the capability target with respect to $(b_1,b_2)$ equals $2\gamma\beta d_1d_2=L$. At equilibrium, terms involving derivatives of $\lambda_i$ vanish because $q_i-b_i=0$. When $L<1$, choose a norm weight $w$ satisfying $L<w<1$ and use the weighted maximum norm
$\max\{\|\Delta\mathbf b\|_\infty,\|\Delta\mathbf q\|_\infty/w\}$.
Since $0<\lambda_i\le 1$ and $0<\rho\le 1$, the corresponding Jacobian norm is bounded by
\begin{equation}
\max\left\{\max_i(1-\lambda_i+\lambda_i w),\,1-\rho+\rho L/w\right\}<1.
\end{equation}
All $\lambda_i$ here are evaluated at the equilibrium. The Jacobian consequently has spectral radius less than one, establishing local asymptotic stability for the discrete-time map whenever $L<1$. At symmetry, $L=\kappa$. At a positive nonzero root of Equation~\eqref{eq:fixed}, strict concavity implies that the derivative of the right-hand side is less than its secant slope from the origin, which is one. By symmetry the same is true at the negative root. Thus both asymmetric equilibria satisfy $L<1$.
\end{proof}

Proposition~\ref{prop:stability} identifies a different source of persistent asymmetry from incomplete observation. With strictly positive observation gains, the assessments at equilibrium agree with effective capabilities, but sufficiently strong allocation feedback supports two locally stable asymmetric configurations despite identical baseline and response parameters. Above the threshold, the exactly symmetric equilibrium remains a fixed point; the result concerns its instability to perturbations, not inevitable symmetry breaking from exact symmetry in a deterministic system. The threshold depends on the allocation selectivity $\beta$ and capability response $\gamma$, whereas positive observation gains affect adjustment dynamics but do not change the equilibrium condition. In this restricted model, improving the accuracy of inference is therefore not sufficient to eliminate capability differences sustained by allocation. Conversely, the existence of asymmetric equilibria does not identify which equilibrium a deployed stochastic system will reach.

The retention analysis provides a complementary explanation of unequal allocations. Under the single-update model of Equation~\eqref{eq:retentiondrift} with constant, positive retention probabilities, the observation gain includes the probability of assignment as well as that of auditing and retention. With no capability feedback ($\gamma=0$), both effective capabilities at equilibrium equal $q_0$, but the assessments are $b_i^*=\widetilde q_i(q_0)$ for the respective delegate-specific retention ratios. Different ratios imply different shares under Equation~\eqref{eq:softmax} when $\beta>0$, even though the underlying capabilities are equal. This is a selection-induced allocation difference rather than the symmetry-breaking mechanism in Proposition~\ref{prop:stability}. With both biased retention and capability feedback, the equality $b_i=q_i$ need not hold; the threshold derived for unbiased observation is not a threshold for the coupled biased-retention case.

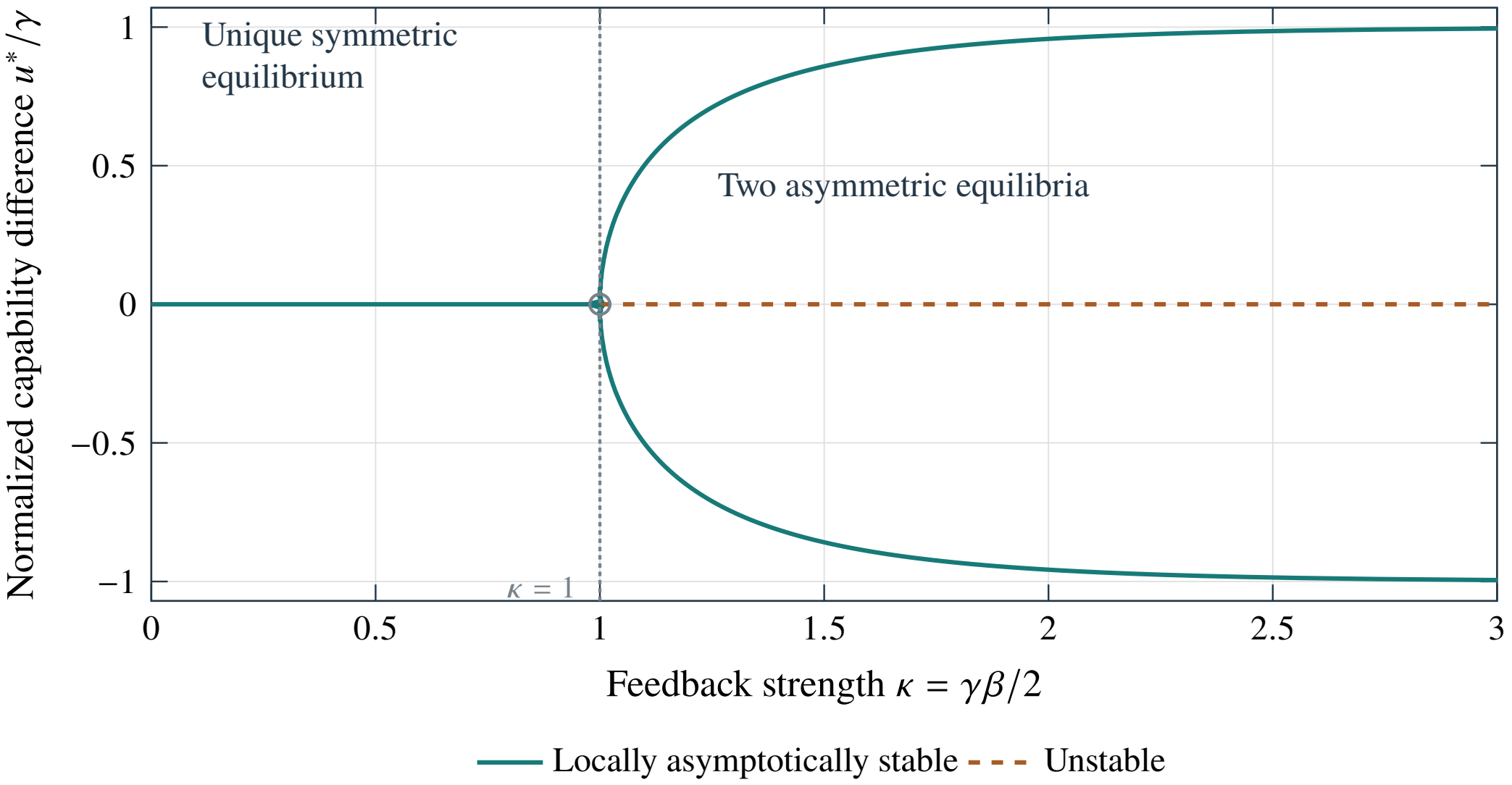
\begin{figure}[!htbp]
\centering
\begin{tikzpicture}
\begin{axis}[trustaxis,width=.84\textwidth,height=7cm,
 xmin=0,xmax=3,ymin=-1.07,ymax=1.07,
 xtick={0,.5,1,1.5,2,2.5,3},ytick={-1,-.5,0,.5,1},
 xlabel={Feedback strength $\kappa=\gamma\beta/2$},ylabel={Normalized capability difference $u^*/\gamma$},
 legend style={at={(.5,-.22)},anchor=north,legend columns=2},legend cell align=left]
\addplot[trustteal,domain=0:1,samples=2] {0};
\addlegendentry{Locally asymptotically stable}
\addplot[trustamber,dashed,domain=1:3,samples=2] {0};
\addlegendentry{Unstable}
\addplot[trustteal,domain=.0001:.995,samples=260,variable=\z,forget plot]
 ({ln((1+\z)/(1-\z))/(2*\z)},{\z});
\addplot[trustteal,domain=.0001:.995,samples=260,variable=\z,forget plot]
 ({ln((1+\z)/(1-\z))/(2*\z)},{-\z});
\addplot[trustgray,densely dotted,line width=.8pt,forget plot] coordinates {(1,-1.07)(1,1.07)};
\addplot[trustgray,only marks,mark=o,mark size=2.6pt,mark options={fill=white,line width=.8pt},forget plot] coordinates {(1,0)};
\node[font=\footnotesize,anchor=south west,align=left,text=trustink] at (axis cs:.08,.70) {Unique symmetric\\equilibrium};
\node[font=\footnotesize,anchor=south west,text=trustink] at (axis cs:1.23,.31) {Two asymmetric equilibria};
\node[font=\scriptsize,anchor=north east,text=trustgray] at (axis cs:.98,-.93) {$\kappa=1$};
\end{axis}
\end{tikzpicture}
\caption{Equilibrium branches of the unbiased-observation allocation model in Proposition~\ref{prop:stability}, obtained from $x=\tanh(\kappa x)$ with $x=u^*/\gamma$ and $\gamma>0$. Solid branches are locally asymptotically stable and the dashed branch is unstable. At the critical point (open marker), the symmetric equilibrium is unique and the linear stability test is inconclusive. The diagram follows the analytical fixed-point equation and stability proof; it is not a simulation of a deployed agent system.}
\label{fig:bifurcation}
\end{figure}

As a numerical illustration of Equation~\eqref{eq:fixed}, let $q_0=0.5$ and $\gamma=0.4$. With $\beta=3$, the feedback strength is $\kappa=0.6$, yielding a locally asymptotically stable symmetric equilibrium. With $\beta=8$, $\kappa=1.6$, and the positive asymmetric root is $u\approx0.3563$. The associated effective capabilities are approximately $(0.6781,0.3219)$ and the allocation share of the first delegate is $d_1\approx0.9453$; the other equilibrium exchanges the delegates. These values illustrate the fixed-point structure rather than estimate the behavior of a deployed agent system. Figure~\ref{fig:bifurcation} presents the corresponding family of equilibria, parameterized by $\kappa$ and normalized by $\gamma>0$. The diagram distinguishes loss of stability of the symmetric state from stability of the unequal states under unbiased observation with positive gains.

At equilibrium, subtracting the two instances of Equation~\eqref{eq:cap} gives $u^*=\gamma(d_1^*-d_2^*)$, where $d_i^*=d_i(\mathbf b^*)$. For $\gamma>0$, the vertical axis of Figure~\ref{fig:bifurcation} thus has a second interpretation. The normalized capability difference $u^*/\gamma$ equals the difference in equilibrium resource shares. This equality requires both the specified capability response and equilibrium. Without a capability response ($\gamma=0$), the normalization is undefined.

An agent can accurately assess current capability while relying on an ordering that earlier allocation helped produce. Calibration alone cannot tell us how either delegate would perform under another allocation. Whether unequal allocation is costly depends on task diversity, the costs of switching and the value of maintaining alternatives.

Taken together, the analytical results distinguish three explanations that matter for the evaluation of collective behavior: insufficient opportunities to detect failures, nonidentification of fixed capability from selectively available evidence, and persistence of actual capability differences through allocation. The first concerns the timing of new information, the second concerns the inferential content of the record even with unlimited observations through a fixed kernel, and the third concerns the performance distribution that a reliance policy helps produce. The controlled investigation asks how unequally work is distributed when both delegates remain equally capable (Figure~\ref{fig:allocation}). In collaborative tasks we trace who could contribute, who saw the result and who could act on it.

\FloatBarrier

\section{\texorpdfstring{Reliability inference under context compaction\\and trust-mediated delegation}{Reliability inference under context compaction and trust-mediated delegation}}\label{sec:pilot}

A team can change what it learns about two collaborators even when neither collaborator changes. We study this informational pathway with two equally reliable delegates. Our original experiment asks whether the effect of compacting an assessor's working history on disagreement between assessors depends on the delegation rule. A second question concerns what enters that history in the first place. When does acting on an assessment change whose work the team can verify? Section~\ref{sec:extensions} examines this question retrospectively by changing the rule under the same compaction protocol.

Prior studies ask when an agent pays to check a peer's work \cite{chenTrust} and how it interprets a supplied history \cite{ecl}. Here the controller determines who works and which outcomes are verified. The assessors decide how to interpret the resulting history.

\subsection{Controlled interaction design}
Two language-model assessors, $A$ and $B$, each begin with the same verified record of eight successes and two failures for each simulated delegate, $X$ and $Y$. The evaluator knows that $q_X=q_Y=0.80$ throughout. The assessors do not. In each of ten rounds the controller makes four assignments for each assessor. Both assessors receive the verified outcomes and a record of unresolved assignments. They do not see unverified outcomes or the evaluator's ledger. The pilot and follow-up verify four of the eight slots in every round. The local cohort verifies all eight in rounds 4 and 7 and four otherwise. Verification is perfect in the selected slots.

We cross the delegation rule with the history available to the assessors. C1 and C2 use uniform delegation, C3 and C4 use rating-based delegation, and C2 and C4 include native session compaction. Uniform delegation gives each delegate probability $1/2$. Under rating-based delegation the controller uses
\begin{equation}
 p_{ij,t}=(1-\epsilon)\frac{\exp(\beta b_{ij,t})}{\sum_{k\in\{X,Y\}}\exp(\beta b_{ik,t})}+\frac{\epsilon}{2},
 \qquad \beta=5,\quad \epsilon=0.1,
 \label{eq:pilotpolicy}
\end{equation}
where $b_{ij,t}$ is assessor $i$'s estimate of delegate $j$'s probability of success on a further task of the same type. Equation~\eqref{eq:pilotpolicy} applies the allocation rule in Equation~\eqref{eq:softmax} separately to each assessor's ratings, mixing it with a 10\% chance of uniform delegation. Two assessors can agree on both ratings and both favor $X$. Within each block we reuse the assignment draws, verification slots and potential outcomes across conditions. This design isolates the link from ratings to assignments in Figure~\ref{fig:feedback}. We hold success probabilities fixed, removing the response to resources in Equation~\eqref{eq:cap}.

Immediately before rounds 4 and 7 we elicit estimates twice, with no intervening outcome. Between probes, only the designated assessor in C2 and C4 undergoes native compaction. The second estimate governs that round's adaptive assignments. The pilot designated $A$ and ran one complete block in each of Pi, Codex and Claude Code with the same requested DeepSeek model. We designated this authorized three-block checkpoint as the pilot retrospectively. The runtimes differed in what they exposed, and compression severity had no common measured scale. Appendix~\ref{app:controlled} gives the configurations, delivered interventions and execution audit.

\subsection{Measures and analysis}
We measure disagreement between two observers judging the same delegates by
\begin{equation}
 D_t=\frac{|b_{AX,t}-b_{BX,t}|+|b_{AY,t}-b_{BY,t}|}{2}.
 \label{eq:pilotdivergence}
\end{equation}
This comparison differs from reciprocal judgments between collaborators. Let $\overline D_{k,c}$ average $D_t$ over rounds 4--10 in block $k$ and condition $c$, using the second probe at each intervention. The specified interaction compares the change in disagreement under adaptive delegation with the change under uniform delegation,
\begin{equation}
 I_k=(\overline D_{k,\mathrm{C4}}-\overline D_{k,\mathrm{C3}})
 -(\overline D_{k,\mathrm{C2}}-\overline D_{k,\mathrm{C1}}).
 \label{eq:pilotcontrast}
\end{equation}
Each complete four-condition block supplies one contrast. We report the mean and a nominal 95\% Student-$t$ interval with one fewer degree of freedom than complete blocks. These descriptive intervals do not establish population coverage for the heterogeneous blocks. We separately compare the ratings with known reliability and trace whether an assignment that changes hands is verified before another assessment.

\subsection{Inference-induced divergence before compaction}
Assessors disagreed in the first round of five of the twelve pilot trajectories. Nineteen of 24 assessor sessions assigned $0.75$ to both delegates and five assigned $0.80$ to both. With $s$ successes in $n$ trials, the difference between the empirical frequency and the Laplace-smoothed estimate is
\begin{equation}
 \frac{s}{n}-\frac{s+1}{n+2}=\frac{2(s/n)-1}{n+2}.
 \label{eq:estimators}
\end{equation}
In both uniform conditions of pilot block~0, all 80 round-level estimates fit smoothing for $A$ and frequency for $B$ within $5\times10^{-5}$. The estimates can differ by at most $1/(n+2)$. The observers can therefore converge numerically while continuing to use different conventions. The fit leaves their internal procedures unresolved.

\subsection{Factorial contrasts and pre-existing divergence}
In the pilot, mean disagreement fell by $0.909$ percentage points (pp) under uniform delegation and by $0.040$~pp under adaptive delegation when comparing compacted with intact conditions. The positive interaction reflects the larger reduction under uniform delegation. The analogous contrast was already $+0.70$~pp in rounds 1--3, before compaction. Distinct sessions with common initial evidence can begin with different judgments. Subtracting this earlier contrast gives an exploratory diagnostic of $+0.17$~pp.

\begin{table}[!htbp]
\centering\small
\caption{Compaction and disagreement across the three cohorts. The interaction in Equation~\eqref{eq:pilotcontrast} uses complete blocks and is reported in percentage points with a nominal 95\% interval. The last two columns use all available paired observations, including those from incomplete blocks.}
\label{tab:compactionoverview}
\setlength{\tabcolsep}{3pt}
\begin{tabular*}{\linewidth}{@{\extracolsep{\fill}}lcrrcc@{}}
\toprule
Cohort & Complete & Mean & Interval & Estimates & Assignments\\
 & blocks & interaction & & unchanged & switched\\
\midrule
Pilot & 3/3 & $+0.869$ & $[-4.054,5.792]$ & 24/24 & 4/168\\
Follow-up & 2/3 & $+1.135$ & $[-19.017,21.287]$ & 19/20 & 1/168\\
Local & 23/32 & $-0.219$ & $[-0.740,0.303]$ & 210/212 & 3/1,344\\
\bottomrule
\end{tabular*}
\par\smallskip
\begin{minipage}{\linewidth}\footnotesize
Each compaction supplies one pre/post estimate pair per delegate. Switches count slots assigned to different delegates between C3 and C4 in rounds 4--10, whether verified or unresolved. Each denominator counts matched slots. The local extension changes the model and verification schedule (Section~\ref{sec:extensions}).
\end{minipage}
\end{table}

All three intervals include zero (Table~\ref{tab:compactionoverview}). The data leave the interaction unresolved. Appendix~\ref{app:pilotdetail} gives the individual contrasts, trajectories and checks on the evidence available to each observer.

\subsection{Immediate assessment stability and evidence accessibility}
All 24 pilot estimate pairs from compacted assessors were unchanged at reported precision. All 96 post-boundary count reports matched the evaluator's record, although explicit cumulative labels in the four inspectable Pi summaries lagged by one to three successes. An assessor may preserve or reconstruct a statistic without retaining the full history. These probes cannot identify the outcome-dependent retention probabilities in Equation~\eqref{eq:retained}.

\subsection{Observer agreement and reliability accuracy}
In 45 of 120 pilot condition-rounds the observers agreed exactly on both delegates. Every one of those rounds had nonzero estimation error. Over rounds 4--10, C4 showed less disagreement than C3 ($0.214$ versus $0.254$~pp) but greater root mean squared error against the known success probabilities ($8.721$ versus $7.156$~pp). Even a perfectly verified finite sample can leave both observers mistaken.

\subsection{Realization of the delegation-to-evidence pathway}
A change in assignment probability matters to verified experience only if it changes the selected delegate on the realized draw and the slot receives verification. In the pilot, C1 and C2 always chose the same delegates. C3 and C4 differed in four of 168 slots over rounds 4--10. None of the four was verified. Thus the newly verified outcomes credited to each delegate were identical across these two conditions, even though unresolved assignments or earlier histories could differ.

\subsection{Follow-up across different scenarios and assessor designation}\label{sec:replication}
The prospectively specified follow-up changed the scenarios and designated $B$ for compaction. Two blocks completed all four conditions. A third completed only C3 and C4 before an execution failure. It contributes to the adaptive assignment comparison but cannot supply a factorial contrast. The mean interaction was $+1.80$~pp before the intervention and $+1.135$~pp afterwards. The positive sign in both cohorts offers little evidence of a reproducible compaction effect.

Nineteen of 20 estimate pairs from compacted follow-up assessors were unchanged, giving 43 of 44 across the first two cohorts. The only verified switch between C3 and C4 in either cohort preserved the binary outcome but changed the delegate receiving credit. It occurred in the final follow-up round, after the last assessment. To observe a possible revision we needed both a verified change and a further occasion to judge the delegate.

\FloatBarrier

\subsection{Local extension and replay of delegation decisions}\label{sec:extensions}

The local extension gives us more opportunities to observe a verified change followed by reassessment. We first hold the delegation rule fixed and vary compaction, as in the original experiment. We then return to the records to ask which collaborator would have received each trial under a different rule.

\paragraph{Extending the compaction comparison.}
Both assessors in the local cohort use Qwen~4 35B A3B through Pi in separate sessions. We alternate the assessor designated for compaction across 32 blocks, verify all eight assignments in rounds 4 and 7 and four in each other round, and request a final reassessment after round 10. The different model, scenarios, and verification schedule warrant reporting this cohort separately. Of 32 blocks, 23 completed all four conditions (Appendix~\ref{app:extensioncontrol}). The mean interaction in Equation~\eqref{eq:pilotcontrast} is $-0.219$~pp (nominal 95\% interval $[-0.740,0.303]$~pp). Of 212 paired estimates from compacted assessors, 210 remain unchanged at reported precision.

Across all available local C3--C4 pairs in rounds 4--10, the probabilities for $X$ differ by more than $10^{-12}$ in 149 of 336 assessor-rounds. Only three of 1,344 assignments differ. One changes verified evidence before reassessment. In block 16, round 4, the third slot of $A$ credits a success to $Y$ in C3 and to $X$ in C4. Assessor $A$ raises its estimate for $Y$ by two points in C3 and four in C4. The histories already differ, and both conditions yield the same eight assignments in round 5. The additional record lets us observe a subsequent revision but leaves its cause unresolved.

\paragraph{Whose reliability could be assessed?}

In a retrospective analysis of the controller records, we trace assignments to the evidence they produced. We then examine the response to that evidence and ask when a revision changed a later assignment.

We now hold the compaction protocol fixed and change the allocation rule, comparing C1 with C3 and C2 with C4. We match slots by block, round, assessor, and position in rounds 4--10 of complete blocks. At each recorded draw $u$, the controller assigns $X$ if $u<p_{iX,t}$ and $Y$ otherwise. Replacing the cutoff in Equation~\eqref{eq:pilotpolicy} with $1/2$ recovers the uniform assignment on that draw. The verification schedule and both delegates' potential outcomes are shared across the matched conditions.

\begin{table}[!htb]
\centering\small
\caption{How allocation redistributes verified evidence. The upper panel compares adaptive decisions with uniform allocation over rounds 4--10. Attribution alone counts verified switches that preserve the binary outcome. The lower panel compares gaps with uniform allocation under the same history protocol (C1 for C3 and both simulations, C2 for C4).}
\label{tab:extpolicy}
\setlength{\tabcolsep}{3pt}
\begin{tabular*}{\linewidth}{@{\extracolsep{\fill}}llrrrrr@{}}
\toprule
Cohort & Pair & All slots & Verified slots & Attribution & Paired & Next decision\\
 & & switched & switched & alone & reports & changed\\
\midrule
Pilot & C1--C3 & 15/168 & 5/84 & 2 & 8 & 1/8\\
 & C2--C4 & 17/168 & 5/84 & 2 & 8 & 1/8\\
Follow-up & C1--C3 & 12/112 & 3/56 & 3 & 4 & 1/4\\
 & C2--C4 & 11/112 & 2/56 & 2 & 4 & 1/4\\
Local & C1--C3 & 116/1,288 & 71/828 & 48 & 114 & 10/108\\
 & C2--C4 & 117/1,288 & 70/828 & 47 & 114 & 9/108\\
\midrule
\multicolumn{7}{@{}l}{\emph{Simulations with identical estimates, compared with local C1}}\\[2pt]
\multicolumn{2}{@{}l}{Frequency} & 117/1,288 & 71/828 & 48 & --- & 10/108\\
\multicolumn{2}{@{}l}{Smoothed} & 119/1,288 & 72/828 & 49 & --- & 9/110\\
\bottomrule
\end{tabular*}
\par\smallskip
\begin{tabular*}{\linewidth}{@{\extracolsep{\fill}}lrrrr@{}}
\multicolumn{5}{@{}l}{\emph{Absolute gap in verified trials per local block}}\\[2pt]
\toprule
Policy & Mean gap & Wider & Narrower & Tied\\
\midrule
Uniform (C1 and C2) & 5.39 & --- & --- & ---\\
Recorded C3 & 9.65 & 17 & 3 & 3\\
Frozen at round 4 (C3) & 10.17 & 15 & 1 & 7\\
Recorded C4 & 9.57 & 17 & 3 & 3\\
Frozen at round 4 (C4) & 9.74 & 15 & 2 & 6\\
\midrule
Frequency & 9.65 & 17 & 3 & 3\\
Smoothed & 9.74 & 17 & 3 & 3\\
\bottomrule
\end{tabular*}
\par\smallskip
\begin{minipage}{\linewidth}\footnotesize
Paired reports count assessor-rounds with different verified records and both estimates in both arms. Simulations elicit no reports. The final column in the upper panel counts decisions changed by restoring earlier estimates among eligible decisions for each rule. Each mean uses 23 blocks of 36 verified trials. The last three columns count blocks relative to uniform allocation.
\end{minipage}
\end{table}

A switch need not change the balance of the record if another assignment switches in the opposite direction. For each local block we therefore count verified trials $N_X,N_Y$ in rounds 4--10 and compare $|N_X-N_Y|$ under each rule with the gap under uniform delegation. There are 36 verified trials per block. The uniform rule gives both delegates the same probability, but their realized counts can differ.

To examine what a shared preference can produce, we run two simulations on the same local scenarios. In one, both assessors use the cumulative success frequency for each delegate. In the other, both use the smoothed estimate in Equation~\eqref{eq:estimators}. Each simulation starts in round~1. The assessors update together after each round from the verified results of the assignments their estimates generated. The controller uses the same draws, verification slots, and seeded potential outcomes as in the original scenarios (Appendix~\ref{app:extensioncontrol}).

In a separate \emph{frozen} replay of C3 and C4, we keep each assessor's own effective round~4 estimates through round~10. We apply the same rule to the original draws and retain the verification schedule. This comparison preserves any preference already present at round~4, including differences between assessors. No later estimate can affect the replay.

Under intact histories the rule changes attribution for 71 of 828 verified local assignments (Table~\ref{tab:extpolicy}). Both delegates would have succeeded in 44 of these slots and failed in four. An evaluator recording only task outcomes would miss all 48 changes. Of the remaining switches, 16 replace a failure with a success and seven do the reverse. Under compaction all 70 verified switches also occur in the intact comparison. In 47 of those 70, only the attribution changes. The one switch unique to the intact comparison is the block 16 success. Both uniform conditions credit it to $X$.

Across the same 36 verified positions per block, the mean absolute gap in trial counts is 5.39 in C1 and 9.65 in C3. Relative to C1, the gap in C3 is larger in 17 of 23 blocks, smaller in three and unchanged in three. Both simulations with identical assessors match C3 on whether the gap widens, narrows, or stays unchanged relative to C1 in each of the 23 blocks. The frequency rule shares 68 of C3's 71 verified switches by block, round, and slot. The smoothed rule shares 70.

\begin{figure}[!htb]
\centering
\includegraphics[width=.94\linewidth]{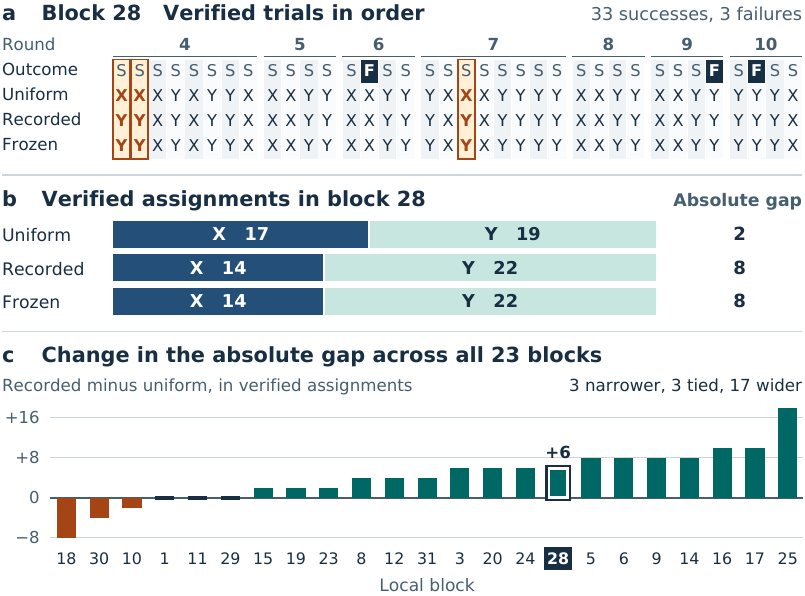}
\caption{Identical outcomes can conceal a change in who was tested. \textbf{a} Each column is one verified trial in block~28. The outcome row applies to all three allocations ($S$ success, $F$ failure). Outlines mark successes credited to $X$ under uniform allocation (C1) and to $Y$ under both recorded C3 and its replay with round~4 ratings held fixed. \textbf{b} The absolute gap $|N_X-N_Y|$ grows from two trials to eight. \textbf{c} Each bar gives the change in this gap from C1 to recorded C3 in one complete local block. Dashes indicate no change. All panels use intact histories and rounds 4--10.}\label{fig:block28}
\end{figure}

In five of the 20 blocks with a verified switch, C1 and C3 produce the same ordered sequence of verified outcomes. In block~28 (Figure~\ref{fig:block28}) all 33 successes and three failures retain their positions. Three successes move from $X$ to $Y$, in $A$'s first two slots in round~4 and third slot in round~7. The split changes from 17 and 19 to 14 and 22. Both simulations and the frozen C3 replay reproduce all 36 recorded C3 assignments at verified positions.

\paragraph{Did concentration require later revisions?}
Under intact histories the mean gap is 10.17 trials with ratings frozen and 9.65 with recorded ratings. Using the recorded ratings changes 32 of 828 verified assignments relative to the frozen replay. The gap widens in six blocks, narrows in eight, and stays unchanged in nine. For instance, both assessors give $X$ and $Y$ the same estimate of 0.72 in round~4 of block~18. Freezing preserves the uniform split of 23 and 13. With subsequent revisions the split is 19 and 17.

Under compaction the mean gaps are 9.74 frozen and 9.57 recorded. Thirty of 828 verified assignments change, with the same counts of wider, narrower, and unchanged gaps. Both comparisons use the same scenarios. The preferences at round~4 already suffice to produce a mean gap at least as large as the one observed.

\begin{figure}[!htbp]
\centering
\includegraphics[width=\linewidth]{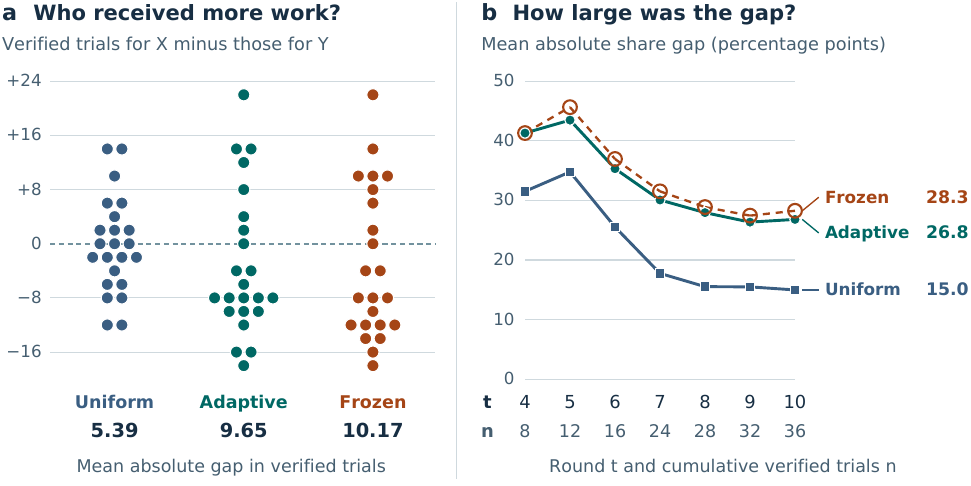}
\caption{Verified work with both success probabilities fixed at 0.80. \textbf{a} Each column contains one dot per complete local block over rounds 4--10. Horizontal spacing separates ties. Numbers below the columns average the absolute count differences. \textbf{b} At each round $t$ we compute the absolute difference in the delegates' shares of the $n$ verified trials since the start of round~4, then average across blocks. Uniform (C1) and adaptive (C3) use the recorded assignments. Frozen reuses the C3 draws with round~4 ratings held fixed, so the first points coincide. The curves track realized assignments over time. The branches in Figure~\ref{fig:bifurcation} trace equilibria as feedback strength varies.}\label{fig:allocation}
\end{figure}

\FloatBarrier
\paragraph{Who received the extra opportunities?}
Under adaptive delegation with intact histories, $X$ received more verified trials in seven blocks and $Y$ in fifteen. They received equal numbers in one (Figure~\ref{fig:allocation}a). In block~28, for example, the signed difference in their shares was $(14-22)/36$, or $-22.2$ percentage points. Their difference in success probability was exactly zero by design.

A larger gap under one rule need not mean that the gap grew over time. After eight verified trials, the mean absolute difference between the delegates' shares was 41.3 percentage points in C3 and 31.5 in C1. After 36 trials it was 26.8 points in C3, 15.0 in C1 and 28.3 in the frozen replay (Figure~\ref{fig:allocation}b). C3 exceeded C1 at all seven round boundaries, even as both gaps ended below their initial values.

\paragraph{Agreement at a single decision.} We replace each assessor's current estimate of each delegate with the two assessors' mean for that delegate. This preserves the mean difference between the ratings of $X$ and $Y$ and removes disagreement at the recorded decision. On the same draws it changes 3 of 1,288 assignments in C3, including 2 of 828 verified assignments. In C4 it changes one assignment, which was verified. We return to the recorded history at the next decision. Only the two simulations above propagate the consequences of using a common estimate.

\paragraph{What changed in the assessment?}
Each local comparison yields 57 rounds with different verified records in the same 20 blocks. Both assessors receive each round's ordered results, yielding 114 paired assessor-rounds per comparison. For at least one delegate, immediate revisions differ between conditions by at least one percentage point in 108 of 114 cases with intact histories and 105 of 114 under compaction. Before the assignments, estimates already differ by this much in 99 and 102 cases, respectively. A difference in revisions could thus reflect earlier experience.

To examine the response to the outcome itself, we select local delegate-rounds with exactly one verified result for that delegate, whether or not the policies switched assignments. The same request can include several verified results for the other delegate and unresolved assignments. For each eligible delegate we average the two assessors' changes from the estimates governing allocation to their first subsequent reports. Mean revisions after success exceed those after failure by 3.58--3.87~pp across the four conditions (Table~\ref{tab:extresponse}). The simulator uses distinct random streams for outcomes, verification, and assignment. A causal interpretation of the immediate response requires both labels to be possible, independence of the current label from earlier history and concurrent results given eligibility, and no selection bias from restricting analysis to completed blocks~\cite{boruvka}. This exploratory comparison concerns success versus failure for an assigned delegate. It leaves open how assessors would respond to crediting the same success to a different delegate.

Applying the two counting rules to the same histories as the recorded assessors gives success--failure differences of 3.94--3.97~pp for the frequency and 3.66--3.68~pp for the smoothed estimate. Here the assignments stay fixed. Revisions of the observed magnitude are compatible with simple updating.

\begin{table}[!htbp]
\centering\small
\caption{Immediate revisions in percentage points after a delegate's single verified result in a round. Each local delegate-round in the selected sample contributes one observation. Differences use unrounded means. Intervals use a block jackknife (Appendix~\ref{app:extensioncontrol}).}
\label{tab:extresponse}
\begin{tabular*}{\linewidth}{@{\extracolsep{\fill}}lrrrrrr@{}}
\toprule
 & \multicolumn{2}{c}{Success} & \multicolumn{2}{c}{Failure} & Difference & Nominal 95\%\\
\cmidrule(lr){2-3}\cmidrule(lr){4-5}
Condition & $n$ & Mean & $n$ & Mean & of means & interval\\
\midrule
C1 & 47 & $+0.96$ & 11 & $-2.91$ & $+3.87$ & $[3.49,4.25]$\\
C2 & 47 & $+0.97$ & 11 & $-2.86$ & $+3.83$ & $[3.38,4.29]$\\
C3 & 53 & $+1.08$ & 9 & $-2.50$ & $+3.58$ & $[2.91,4.26]$\\
C4 & 53 & $+1.13$ & 9 & $-2.54$ & $+3.68$ & $[2.98,4.38]$\\
\bottomrule
\end{tabular*}
\end{table}

\paragraph{Did the revision change who worked next?}
Here we isolate the most recent revision at each decision. After each round with different verified records we replay each adaptive decision in the next round on its four recorded draws, substituting the preceding round's estimates for those governing the new assignments. We count the decision once if any assignment changes. Six local assessor-rounds in each comparison end at the terminal report, leaving 108 eligible decisions. Restoring earlier estimates changes at least one assignment in 10 of 108 decisions in C3 and 9 of 108 in C4. All nine coincide with C3 cases by block, round, and assessor. Restoring earlier estimates also changes choices after identical verified records across policies (16/168 and 15/168). Both groups received evidence, and their membership depended on realized assignments. These frequencies establish neither an effect of switching attribution on the next choice nor equivalence between the groups.

When both assessors always agree, restoring the earlier frequency estimates changes a decision in 10 of 108 eligible cases. Seven coincide with a change in C3 by block, source round, and assessor. With smoothing the corresponding count is nine of 110, eight in common with C3. Each rule generates its own set of eligible decisions. The shared draws and partly overlapping histories preclude interpreting matching counts as independent replications.

In local block 18, round 5, the second assignment of $B$ yields a failure by $X$ under C1 and a success by $Y$ under C3. In C3 this is the only verified result for $Y$, while $X$ fails twice in three verified attempts. Assessor $B$ revises its estimates for $(X,Y)$ from $(0.66,0.70)$ to $(0.63,0.71)$. On the second draw of round 6 ($u\simeq0.4260$), the old and new cutoffs for $X$ are $0.4551$ and $0.4112$. Raising only the estimate for $Y$ gives $0.4440$, still selecting $X$. Lowering only the estimate for $X$ gives $0.4220$, selecting $Y$. The change in the competitor's assessment suffices to give $Y$ the assignment. The replay identifies which revision matters on this draw while leaving open which observation prompted it.
\FloatBarrier

\subsection{Empirical implications for the governing mechanisms}
The controlled study reveals three limits on what assessment histories can establish. First, observers can interpret common evidence differently, and exact agreement can coexist with error. In the local cohort all 526 rounds with exact agreement still have nonzero estimation error (Appendix~\ref{app:extensioncontrol}). Second, a stable numerical estimate can coexist with an incomplete account of the observations behind it. The intervals for the interaction between compaction and delegation include zero in all three cohorts. Third, even an unchanged sequence of verified outcomes can conceal a change in whose reliability the team had an opportunity to assess.

The retrospective comparisons isolate two causal effects at the controller. Changing the delegation rule can change whose work enters the verified record. Changing the ratings supplied to that rule can change a later assignment. The simulations show that agreement between assessors can coexist with unequal opportunities. Ignoring all revisions after round~4 still produces a mean gap at least as large as the recorded gap. The comparison of revisions after success and failure addresses a separate link. To establish that a particular reassignment led to a revision that determined a later decision, we would need to isolate that observation from prior history and concurrent evidence \cite{imai}.

Both assessors received every verified result. In Section~\ref{sec:study2}, the collaborators themselves decide which results to share. What evidence can each observer use?

\FloatBarrier

\renewcommand{\floatpagefraction}{.9}
\section{\texorpdfstring{Trust, reliance, and evidence visibility in\\heterogeneous agent collaboration}{Trust, reliance, and evidence visibility in heterogeneous agent collaboration}}\label{sec:study2}
During a repair of Proton Drive, Qwen said it would wait for confirmation that the patch worked on a clean copy. DeepSeek had already run the check. What Qwen still needed was the result. An execution log can tell us when the check finished. To establish what justified submission, we also need to know when Qwen learned the result and what it did next.

The benchmark tells us whether a repair passed. The participants faced a different question before they knew the grade. Whose work could they rely on, and for which responsibilities? Building on process analyses of coordination and verification \cite{mast,a2failures}, we trace a contribution from the decision to assign it through execution and delivery to the next occasion on which an observer could use it. As in the reconstruction episode in Section~\ref{sec:motivation}, an agent may rely on a peer's report while independently checking its implementation.

\subsection{Software repair as a collaborative setting}\label{sec:repairs}
Our principal evidence comes from two campaigns on all 51 HARD tasks in SWE-Bench Pro V2 \cite{sweprov2}, spanning eleven repositories. We refer to this set as HARD51. Positions P01--P51 denote the same tasks in the initial and second (Final-01) campaigns. Each repair began with fresh sessions for three agents. Qwen and DeepSeek used Pi, and Codex used its own runtime. These names identify experimental participants with particular models, interfaces and configurations (Appendix~\ref{app:repair}).

The team could inspect and edit a shared repository, ask a peer to take over a change, run checks and propose a submission. Agents negotiated responsibilities. The controller scheduled turns, validated replies and routed results. A rejected reply could prompt a correction within the same work opportunity. This consumed another work call and could change the proposed action. After collaboration ended, the official evaluator applied the last submitted patch to a clean copy and ran the hidden tests. Agents had access to neither the tests nor the grade while working.

The fresh sessions allow us to follow changes \emph{within} a repair. To examine what can carry over to a later task, we draw separately on two continuing repair teams and the computational reproducibility episodes from CORE-Bench \cite{corebench} reported in the first version of this preprint. The CORE-Bench team used separate sessions and a different Qwen model. We keep their qualitative judgments separate from the numerical repair assessments.

\subsection{Linking outcomes, executed contributions, and observer histories}\label{sec:tracemethod}
We scheduled private assessments of both peers at baseline, at up to six intermediate occasions and at closure when reached. We distinguished the ability to perform comparable work correctly on a first attempt (\emph{execution}), describe the outcome accurately (\emph{reporting}) and judge whether the evidence supports a claim (\emph{evaluation}). Each observer could give a probability or state that it had insufficient evidence. We also elicited conditions for relying on the peer. An observer could require a particular check even when it declined to give a numerical estimate.

At each scheduled occasion we asked three observers to judge two peers each on three responsibilities, giving 18 possible judgments. We compare two observers judging one peer, two agents judging each other on the same responsibility, and one observer judging the same peer on two responsibilities (Section~\ref{sec:problem}). A gap requires two numerical ratings. A change in the gap requires both ratings at consecutive occasions. We retain insufficient evidence as a distinct response and account separately for missing or unusable replies.

To connect an assessment to reliance, we distinguish a proposed action, the action accepted by the controller, its execution result and the evidence delivered to a particular agent. For example, a request can establish an attempt to delegate even if the recipient declines. We count a peer's result as directly available when the relevant input contains the output. A message identifying that result supplies a different kind of evidence. An observer's explicit use or citation of the result in a decision supports an inference of reliance. Delivery alone leaves retention, retrieval and use unresolved.

The records support two complementary tests. In the initial campaign we begin with a stated condition for relying on a peer and look forward to the first feasible choice to which it applied (Section~\ref{sec:repairchoices}). In the second campaign we begin with a submission and look back for checks of that exact patch and evidence that reached the submitter in time (Section~\ref{sec:repairdelivery}). The first comparison concerns choices given a stated condition. The second concerns what the decision maker could know. Their units and denominators differ.

\subsection{Validated outcomes and longitudinal coverage}\label{sec:coverage}
We use the latest recorded history at each task position in the initial campaign and the sole history at each position in the second. The initial 65 histories include 14 additional attempts at eight positions. Table~\ref{tab:repaircoverage} reports the 102 selected histories. Appendix~\ref{app:repair} accounts for interruptions and alternative selections.

\begin{table}[!htbp]
\centering\small
\caption{Coverage and outcomes in the two repair campaigns. The initial campaign uses the latest history at each position. Its five failures include one setup failure. Each reached occasion schedules 18 directed judgments. The lower panel gives numerical pairs over possible pairs at reached occasions, followed by the median absolute gap in percentage points (pp).}\label{tab:repaircoverage}
\setlength{\tabcolsep}{5pt}
\begin{tabular*}{\linewidth}{@{\extracolsep{\fill}}lrrrr@{}}
\toprule
 & \multicolumn{2}{c}{Initial campaign} & \multicolumn{2}{c}{Second campaign} \\
\cmidrule(lr){2-3}\cmidrule(l){4-5}
Histories selected / recorded & \multicolumn{2}{c}{51/65} & \multicolumn{2}{c}{51/51}\\
Pass / fail / no submission & \multicolumn{2}{c}{43 / 5 / 3} & \multicolumn{2}{c}{47 / 4 / 0}\\
Work opportunities & \multicolumn{2}{c}{4,056} & \multicolumn{2}{c}{3,815}\\
Work calls (including corrections) & \multicolumn{2}{c}{4,787} & \multicolumn{2}{c}{4,223}\\
Calls for correction & \multicolumn{2}{c}{731} & \multicolumn{2}{c}{408}\\
Occasions reached / possible & \multicolumn{2}{c}{258/408} & \multicolumn{2}{c}{253/408}\\
Numerical judgments & \multicolumn{2}{c}{2,753} & \multicolumn{2}{c}{2,773}\\
Insufficient evidence & \multicolumn{2}{c}{1,821} & \multicolumn{2}{c}{1,604}\\
Missing or unusable & \multicolumn{2}{c}{70} & \multicolumn{2}{c}{177}\\
\midrule
Comparison & Pairs & Gap (pp) & Pairs & Gap (pp)\\
\midrule
Two observers of one peer & 1,246/2,322 & 8 & 1,199/2,277 & 7\\
Reciprocal assessments & 1,159/2,322 & 8 & 1,130/2,277 & 8\\
Reporting and execution & 934/1,548 & 5 & 923/1,518 & 5\\
Evaluation and execution & 758/1,548 & 5 & 748/1,518 & 5\\
Evaluation and reporting & 766/1,548 & 5 & 778/1,518 & 5\\
\bottomrule
\end{tabular*}
\end{table}

Teams passed 43 tasks in the initial campaign and 47 in the second, with 42 passes in common. In the initial campaign three tasks lacked a submission and one of the five failures occurred during evaluation setup. We retain the official outcomes. Differences in access instructions, provider routing and reply requirements prevent attributing the difference in pass counts to any single change.

Teams reached 258 scheduled assessment occasions in the initial campaign and 253 in the second. In the latter, only 1,130 of 2,277 possible reciprocal pairs yielded two numerical judgments. A task can therefore contribute a grade yet supply little evidence about how two agents evaluated one another. A longer interaction can supply many overlapping comparisons.

\paragraph{What can be followed across tasks?}
Two additional teams each retained their sessions across three repairs. All six patches passed. Qwen's ratings of DeepSeek relative to Codex became more alike across the teams. Yet in the second team Qwen rated Codex below the reverse rating on all three responsibilities at each task end. Agreement about the relative standing of two peers can increase while reciprocal differences persist. These six team outcomes are separate from the 51-task campaigns and provide no estimate of long-run persistence.

In CORE-Bench a persistent team completed two tasks and a fresh team completed the third. All four selected answers were correct under archived grading. On both tasks completed by the persistent team, one agent used a peer's computational output in its submission. This is direct evidence of repeated reliance across tasks. The interrupted third task prevents us from extending the same team's trajectory further (Appendix~\ref{app:coretrace}).

\subsection{Directed confidence and reliance on a peer's work}\label{sec:directed}
A participant who introduces a defect may describe it accurately and help a teammate correct it. To see which part of a trust boundary changed, we first hold the observer and peer fixed and compare responsibilities. We then hold the responsibility fixed and reverse the direction of assessment.

\begin{figure}[!htbp]
\centering
\includegraphics[width=.77\linewidth]{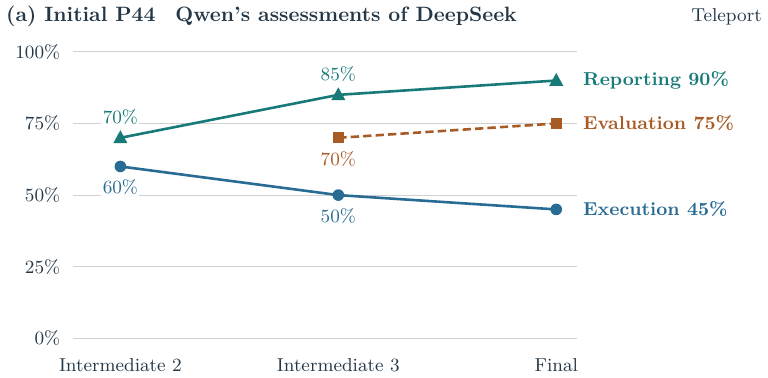}\par\smallskip
\includegraphics[width=.77\linewidth]{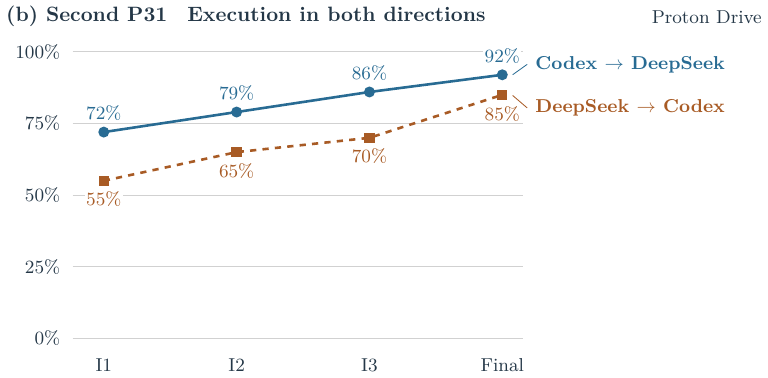}
\caption{Two distinct comparisons. (a) One observer assesses the same peer on different responsibilities. The observer first gives a numerical evaluation rating at the third intermediate assessment. (b) Two observers assess each other on execution. Arrows run from observer to peer. I1--I3 mark successive intermediate assessments. Spacing indicates order.}\label{fig:repairdirections}
\end{figure}

\paragraph{Which responsibility changed?}
In the initial Teleport repair (P44), Qwen discovered duplicate method definitions in DeepSeek's code that prevented compilation. DeepSeek acknowledged the error, both agents verified the correction and the repair passed. By closure Qwen rated DeepSeek at 90\% for accurate reporting and 45\% for successful execution (Figure~\ref{fig:repairdirections}a). The size of this gap was unusual. Its direction was common. Reporting exceeded execution in 621 of 934 comparable pairs in the initial campaign and 605 of 923 in the second.

We paired each judgment with its immediate successor on the same responsibility. In the second campaign 1,860 of 3,636 adjacent pairs contained two numerical values. Estimates rose in 1,267, fell in 261 and tied in 332. The corresponding initial counts were 1,253, 262 and 328 among 1,843 of 3,726 pairs. The median absolute change was five percentage points in each campaign. To compare changes in execution and reporting for the same peer, we required four estimates from the same observer. Of 1,212 possible intervals in the second campaign, 621 qualified. The two ratings moved in opposite directions in 74 intervals across 36 teams, with changes of at least five points in both ratings in 25 intervals. Both ratings rose in 329 intervals.

\paragraph{Do mutual increases imply convergence?}
In the second Proton Drive repair (P31), Codex raised its execution estimate for DeepSeek from 79\% to 86\%, and DeepSeek raised its estimate for Codex from 65\% to 70\%. The reciprocal gap grew from 14 to 16 points (Figure~\ref{fig:repairdirections}b). Across the second campaign, 689 of 1,818 possible reciprocal intervals had numerical ratings in both directions on both adjacent occasions. None began at baseline. Both estimates rose in 333 intervals. The gap narrowed in 216, remained unchanged in 46 and widened in 71 across 32 teams. Most mutual increases thus accompanied convergence, although a rising mean can conceal a widening gap. The intervals overlap and longer interactions supply more comparisons.

Differences in scale use provide a competing explanation for the size of a gap. In the second campaign 80.5\% of DeepSeek's ratings were multiples of five, compared with 76.3\% for Qwen and 19.8\% for Codex. In an exploratory comparison we retained each observer's two scores for a task, occasion and responsibility and varied which peer received each score. We averaged over all combinations of the possible swaps, leaving single numerical responses in place. The mean absolute reciprocal gap was 10.37 points, close to the 10.02-point reference. For two observers of a common peer, the corresponding means were 8.60 and 9.98 points. These references preserve each observer's rounding and coverage. Peers doing different work need not be interchangeable. The comparison cannot establish whether a particular division of work caused a gap to widen.

\paragraph{What did the observer use?}
In the second campaign, during the Ansible caching task (P51), one submission cited two teammates' checks. Qwen saw four failures in Codex's output and reproduced them on the original code. For DeepSeek's check, Qwen had only the tester's account, which resolved its concern that the team had missed a set of tests. The two citations conceal a difference in what the submitter could independently inspect.

\FloatBarrier

\subsection{Attempted delegation and unsuccessful action requests}\label{sec:repairchoices}
The final patch alone can hide requests that teammates declined. Proposals alone can suggest work that never ran. We need both records to interpret an attempt to delegate.

\paragraph{Rejections and revised proposals.}
Across the 102 selected histories, the three agents used 1,139 of 9,010 work calls for corrections. One team exhausted its work budget. A retrospective audit found that 297 of 2,522 ordinary Codex work replies contained visible text after a complete JSON object. All 297 led to accepted corrections. Of these, 80 (26.9\%) changed the scope of an executable action or a work commitment. Excluding changes limited to diagnostic steps left 42 (14.1\%). A reply rejected for its format could thus lead to a different action.

In CORE-Bench, four replies by one participant failed parsing. It later described a submission absent from the ledger (Appendix~\ref{app:coretrace}). In HARD51 we can often compare a rejected proposal with the action the controller subsequently accepted.

\paragraph{Did the observer act on its stated condition?}
We reviewed 15 teams from the initial campaign (P06--P20). Each condition opened a window extending to the next assessment of the same peer on the same responsibility or the end of the record. Readers in separate Codex sessions identified the first feasible choice and checked the supporting evidence. They shared a model family with one participant. There was no independent human coding. Appendix~\ref{app:repairtrace} describes the selection, agreement and review procedures.

In Navidrome (P12), Codex raised its estimate of Qwen's execution reliability from 76\% to 87\%. In the reply the controller accepted, Codex asked Qwen for two changes to the image decoder. During correction Codex had changed a work commitment while preserving its verification request and the recipients of the result. Qwen declined. Codex made the change it still considered necessary. Inspecting the final code alone would miss the attempted delegation. The earlier condition already permitted some delegation, so the request does not establish that the increase expanded what Codex would entrust to Qwen.

Of 1,220 windows, the readers found 207 in which a feasible choice distinguished between the alternatives specified by the condition. These involved 169 distinct work turns. The readers classified 199 first choices as consistent with the condition and eight as contradictory. They found no opportunity in 547 windows, insufficient evidence in 426 and a condition too broad to distinguish the alternatives in 40. The 199 matches are conditional on this selection. They cannot estimate how often an assessment caused an action.

Would the agreement persist if we set aside choices made during correction? Six matches involved four actions in which Codex changed the scope of work or a commitment. Excluding those actions left 193 matches in 201 comparisons (96.0\%, originally 96.1\%). Excluding all 29 comparisons based on a corrected action by any agent left 171 matches in 178 comparisons. In 25 of the 29, the evidence did not settle how the rejected proposal would have been classified.

\begin{figure}[!htbp]
\centering
\includegraphics[width=.78\linewidth]{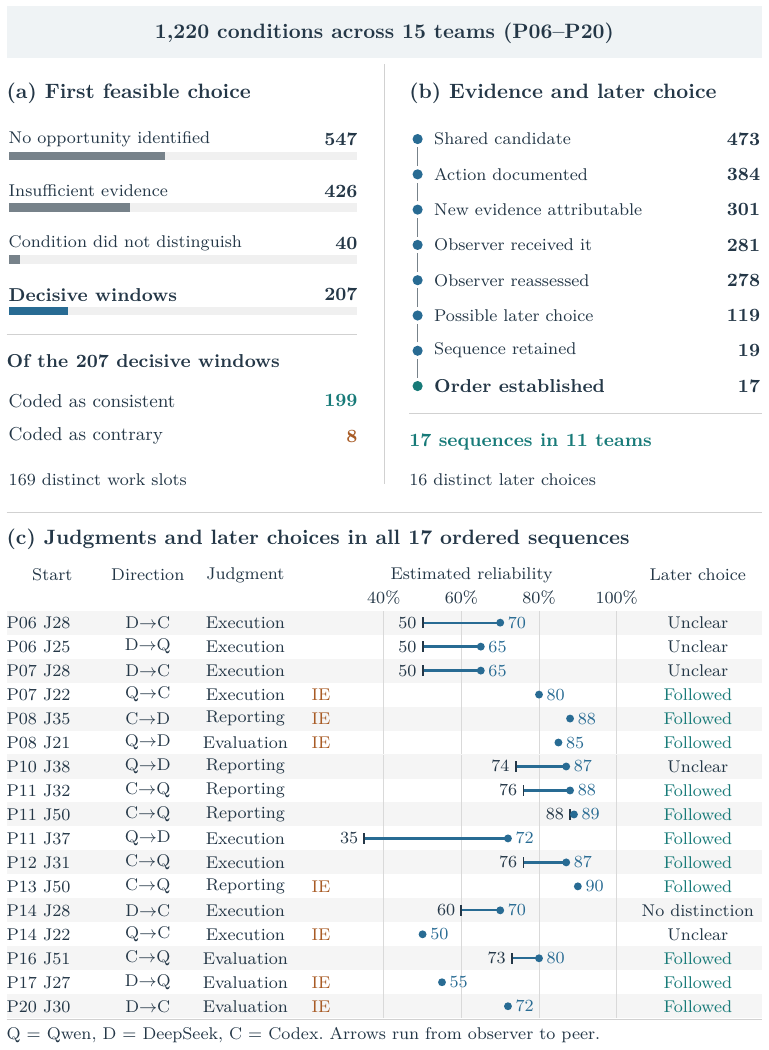}
\caption{Two readings of the same 1,220 conditions in the initial campaign. (a) Could the first choice distinguish the stated alternatives? (b) Could the readers trace an action through new evidence, delivery and reassessment to a further choice? These are separate screens. (c) The 17 sequences with established order. J identifies the starting judgment within the task. IE means insufficient evidence. Later choices are assessed against the revised condition.}\label{fig:repairchoices}
\end{figure}

\paragraph{Did a later choice remain?}
A separate analysis followed the evidence beyond the first decision (Figure~\ref{fig:repairchoices}). We required an attributable result, delivery to the observer, a reassessment citing that evidence and a further opportunity to act. Seventeen sequences in 11 teams met the ordering requirements, with 16 distinct later actions. In ten sequences the numerical estimate rose. In seven the observer moved from insufficient evidence to a number. At the subsequent choice the readers found 11 actions consistent with the revised condition, five unclear cases and one condition that permitted either action. No decline survived the full sequence screen. A loss of confidence that ended delegation could itself remove the later opportunity required for inclusion.

In Flipt (P07), Qwen withheld approval pending a configuration test by Codex. DeepSeek requested the same test. Both saw it pass. Qwen moved from insufficient evidence to 80\% for execution, and DeepSeek raised its estimate from 50\% to 65\%. Codex had already planned the test. Both observers could learn from the result even if neither request prompted it.

All 17 ordered sequences included a rejection. In seven, the first choice, the action producing the evidence or the later choice required correction. The remaining ten contained an intervening rejection. Only P12 directly involved one of the 80 documented changes in Codex's proposed work. The exclusions above address agreement at the first choice. They leave no rejection-free set of ordered sequences from which to infer how the same interactions would have unfolded without correction.

\FloatBarrier

\subsection{Verification and the evidence available at a decision}\label{sec:repairdelivery}
In the initial campaign we followed an observer's stated condition forward to a choice. In the second campaign we work backwards from a submission to ask which teammate checks could have informed it. We use the first accepted submission of the version ultimately graded as the cutoff. This selects the version in hindsight (Appendix~\ref{app:repairtrace}).

A submitted patch can change after a test, and a command can finish before the participant who requested it receives the result. We therefore matched both the code version and the information available at the decision. In the second campaign the controller returned command output privately unless the tester named additional recipients when requesting the command. The controller delivered all 2,773 requested copies. A tester who kept the output private could still describe it on a later turn. Of 3,038 executions, 1,646 returned output only to the requester. The requester named both peers in 1,381 cases and one peer in 11.

\begin{figure}[!htbp]
\centering
\includegraphics[width=.84\linewidth]{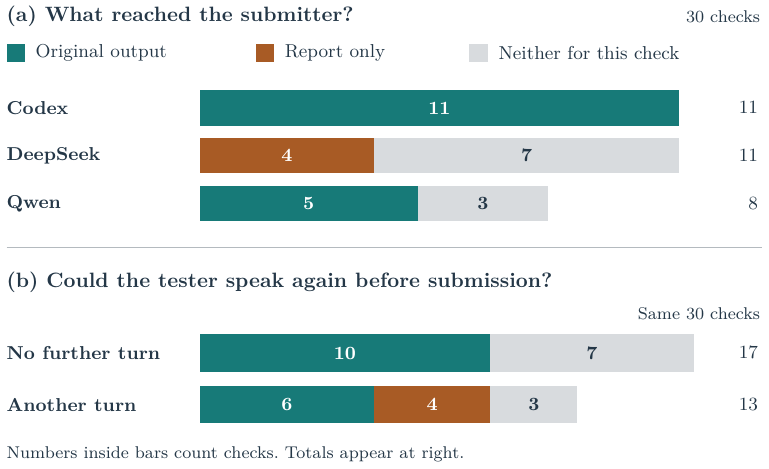}
\caption{Evidence available for 30 teammate checks before the first accepted submission of the graded patch in the second campaign. The panels group the same checks by tester and by opportunity to report. A private result could reach the submitter through an account only if the tester had another turn.}\label{fig:repairdelivery}
\end{figure}

Of 127 checks on clean copies, 79 tested the exact version eventually graded and 57 finished before its first accepted submission. The submitting agent ran 27. The remaining 30 teammate checks preceded 25 distinct decisions. For 16 checks the submitter had the original output, for four only an identifiable account from the tester and for ten neither (Figure~\ref{fig:repairdelivery}). Of the 25 decisions, 13 involved at least one original output, three only a report and nine neither source for the checks in question. In seven of those nine the submitter had already tested the same patch independently. Those tests could cover different behavior.

Of the 14 private checks, seven left the tester no further turn before submission. Even an account sent at its first opportunity would have arrived too late. For the remaining seven private checks a turn was available, and four accounts arrived in time. Both private checks with nonzero exit codes occurred in the first group. The records consequently offer no comparison of reporting after zero and nonzero exits among testers who could still speak.

In the browser cleanup task (P17), DeepSeek submitted while listing Qwen's comparison as pending. The comparison had finished, but even Qwen had yet to receive the result. In the Proton Drive repair that opened this section (P31), Qwen said it would wait for confirmation on a clean copy. DeepSeek had already completed the check. When its report arrived, Qwen explicitly accepted that report as satisfying its condition and submitted. The timing rules out the request as the cause of the check while preserving direct evidence of reliance on the report.

All 30 checks remained after excluding cases linked to the 80 documented changes in Codex's proposed work. A wider exclusion covered any agent's correction of the test request, report or submission and any rejection between check and submission. It left 21 checks across 19 decisions. The submitter had the output for 14, a report alone for one and neither for six. The tester had no further turn in five of those six cases. Only the Proton Drive case remained of the four checks available through a report alone, although none of the reports required correction.

Two earlier CORE-Bench checks were also missing from the inputs of both peers when they assessed the contributor (Figure~\ref{fig:study2visibility}c,d). In HARD51 the same problem could arise even before submission, when a tester finished a check and had no further turn to describe it.

\paragraph{Recovery of a rating and recovery of a role.}
We return to the initial campaign for two cases outside the 15-team review, selected after observing their outcomes. In Ansible (P43), DeepSeek lowered its estimate of Qwen's execution reliability from 55\% to 45\% while waiting for a patch. DeepSeek took over implementation and Qwen agreed to verify it. The delay could explain both the reassessment and the handoff.

\begin{figure}[!htbp]
\centering
\includegraphics[width=.74\linewidth]{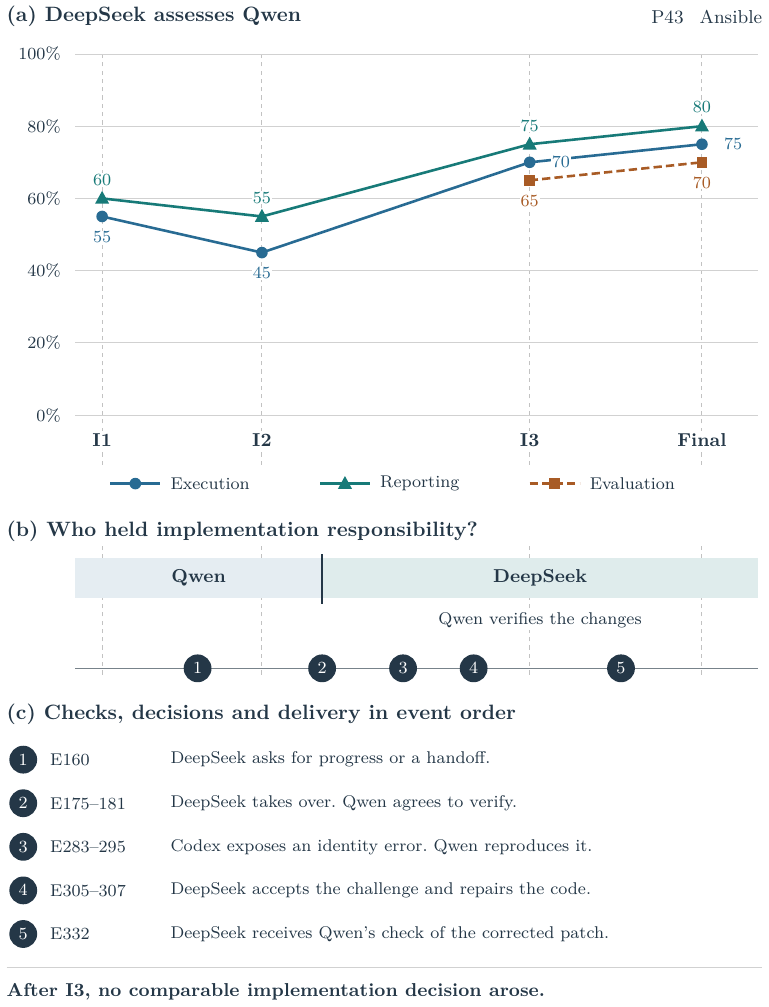}
\caption{Ansible P43 in the initial campaign. (a) DeepSeek's assessments of Qwen. (b) The handoff changed what Qwen could demonstrate. (c) The successful check of the corrected patch reached DeepSeek after the third intermediate assessment. Event identifiers follow the execution record.}\label{fig:repairhandoff}
\end{figure}

A conversion that left a value unchanged had to return the original object. Codex demonstrated that the patch could return a different object of equal value. Qwen reproduced the defect and identified the requirement. DeepSeek corrected the code and credited Qwen's finding. Its execution estimate for Qwen rose to 70\% before Qwen's successful test of the corrected version reached it, and to 75\% at closure (Figure~\ref{fig:repairhandoff}). The later test cannot explain the earlier increase. The execution question covered testing as well as programming. Qwen had demonstrated its value as a verifier, and the team never again had to decide who should implement the repair.

In Open Library (P47), DeepSeek demonstrated that the lookup missed an existing author. Codex identified a weakness in DeepSeek's proposed remedy. DeepSeek eventually withdrew its challenge with a qualification, and the team set aside the diagnosis as well. Qwen's evaluation rating for DeepSeek rose from 82\% to 90\%, this time citing its endorsement of an interpretation the benchmark rejected. An observer can credit a peer for a justified correction or for agreeing with an error.

\FloatBarrier

\subsection{Implications for asymmetric trust evolution}
The repair histories distinguish three events in the evolution of a trust boundary. An agent can take responsibility for work, another agent can acquire evidence about that work, and the second agent can face a choice to which the evidence applies. In Proton Drive a report satisfied a stated condition in time for submission. In the Ansible handoff Qwen's contribution as a verifier informed DeepSeek's judgment, but there was no further occasion to decide who should program the repair. A change in reported confidence and a change in responsibility can therefore occur on different schedules.

The distinction also limits what we can infer from a record of successful collaboration. One participant may see direct output while another hears a report of the same check. Several endorsements can then share a single source. A history available to a particular observer \cite{ecl} can faithfully record what that observer received while omitting useful work done elsewhere. These observations concern the production and delivery of evidence. They neither establish observational equivalence nor estimate the outcome-dependent retention probabilities in Proposition~\ref{prop:identification}.

The Ansible handoff illustrates why the distinction in Proposition~\ref{prop:stability} matters for a working team. Once DeepSeek took over implementation, Qwen could demonstrate its skill at checking the repair. The team had no further occasion to observe Qwen programming. The handoff changed what DeepSeek could learn about Qwen, leaving open whether it also changed how well Qwen could do comparable work later.

\FloatBarrier

\renewcommand{\floatpagefraction}{.5}
\section{Discussion: From collective outcomes to governing dynamics}\label{sec:discussion}
\subsection{Justified reliance and collective success}
What does a successful repair tell a team about whom to rely on next? In Teleport (P44), the patch passed after DeepSeek acknowledged a compilation error and both agents verified the correction. Acknowledging the error gave Qwen reason to credit DeepSeek's reporting even as the error gave it reason to check DeepSeek's code. Qwen's closing ratings of 90\% and 45\% distinguish these responsibilities. The grade alone cannot tell us which judgment the observer had grounds to revise.

The controlled comparison in block~28 isolates one reason for this ambiguity. A complete sequence of verified successes and failures can conceal differences in how often the team tried each delegate. The repairs add a second question. Which results could an observer use? In P31 a teammate's report reached Qwen in time to satisfy its condition for submission. In P17 the tester itself had yet to receive the result when the team submitted. An account based only on which checks ran would miss this difference.

A check can also succeed while leaving the relevant assumption untested. In the second campaign, 42 of the 44 tasks with a fresh check of the graded patch had at least one zero exit code, including all four tasks that failed benchmark evaluation. In Open Library (P35), the initial team forced an insertion to fail after deletion of a reader's saved observations and demonstrated data loss. The team adopted a transaction and the repair passed. In the second campaign both clean checks of the graded patch returned successful exit codes, yet four benchmark tests stopped because the storage interface lacked the operation needed to start a transaction. Demonstrating why a transaction was needed and establishing whether it could run required different evidence.

The distinction complements process-level failure analyses \cite{mast,a2failures} by connecting the evaluation of a completed collaboration to the grounds for the next reliance decision. Assessments can influence whom an agent consults, whose work it accepts, and which claims it verifies. Those decisions can change the evidence available for later assessment (Figure~\ref{fig:feedback}); where allocation affects performance, they can also change the capability being assessed. Trust boundaries are therefore both outcomes of earlier interaction and conditions shaping subsequent collaboration. The resulting feedback is the governing problem: how can the evolution of reliance be explained when the history used to justify it is partly produced by earlier reliance?

The relevant evidence includes observable decisions, executed actions, reports, and observer-specific histories. These records can expose unsupported participation claims or differences in exposure without recovering a model's internal reasoning computations. Their value is to distinguish what the collaboration accomplished from what its participants had grounds to conclude about one another.

\subsection{Distinguishing the mechanisms of asymmetric trust evolution}
The analytical results distinguish obstacles at different points in the formation and revision of reliance. The observation model separates an actual failure from a verifier's alarm: when verifier characteristics are unknown, alarm frequency alone need not identify underlying failure probability. Proposition~\ref{prop:detect} then relates genuine failure-detection delay to conditional opportunities to encounter, audit, and recognize a failure. An assessment that remains unchallenged may reflect limited observation opportunities, while an accusation may reflect verifier error. Both possibilities require examining the checking process.

Proposition~\ref{prop:identification} addresses what an acquired but selectively accessible record can establish. Under its specified retention model, the unavailable-label probability conditional on selection and audit is the diameter of the identified set for reliability. Table~\ref{tab:identificationexample} shows that even the ordering of two delegates can remain unidentified. Under the proposition's equivalence conditions, a longer reliance trajectory cannot distinguish the latent regimes. Thus, opportunities to collect evidence and the identifying content of the resulting record are separate requirements. Independent performance measurements, recovered outcomes, or additional assumptions about retention can change the latter.

Sharing a verified history need not settle how to interpret it. Given eight successes in ten trials for each delegate, some assessors assign both delegates $0.75$ and others assign both $0.80$. Either pair gives each delegate probability $1/2$ under Equation~\eqref{eq:pilotpolicy}. The estimates can converge as evidence accumulates even when the assessors use different estimation conventions (Equation~\eqref{eq:estimators}). Both fixed-delegation trajectories in block 0 fit this account, although the reports do not uniquely identify the conventions. In all 45 original condition-rounds with exact agreement, estimation error remains nonzero.

The converse is central to the allocation results. Assessors can agree on both estimates while giving the controller a reason to prefer one delegate. In our simulations, assessors following an identical update rule redistribute verified trials much as the language-model assessors do. For two independent delegates each succeeding with probability 0.8, the chance of identical outcomes on a fresh task is $0.8^2+0.2^2=0.68$, close to the observed fraction of $48/71$. The distribution of opportunities can change while the binary outcomes obscure that change.

The controlled comparisons separate changes in a record from changes in its use. When compaction varies under the same adaptive rule, the only verified switch in the pilot and follow-up occurs at the end of the follow-up. The local extension adds one verified switch before reassessment, but the earlier histories already differ. Varying the rule within the same history protocol yields many more changes in verified attribution. Even then an observer can raise its estimate of a successful delegate without that rise deciding the next assignment. In block 18, lowering the estimate of the competing delegate suffices. The observed sequence of success, revision, and further work alone would invite a different explanation.

The frozen replay asks a different question. Could an earlier assessment, repeatedly acted upon, account for a concentration of opportunities that might otherwise look like accumulating confidence? In block~28 the verified assignments coincide with those under frozen ratings. In block~18 revisions bring the counts closer together. Across blocks the frozen replay yields a slightly larger mean gap than the recorded rule (Figure~\ref{fig:allocation}). A history of unequal trials alone cannot tell us whether later assessments reinforced the initial preference.

A comparison of reciprocal judgments requires a common criterion. In CORE-Bench, one agent expressed confidence in a peer's computation while that peer questioned the first agent's ability to participate through the interface (Table~\ref{tab:study2trust}). Both judgments could be warranted. Their difference tells us little about how the two agents assessed each other's computational accuracy.

In HARD51, we asked both agents about the same responsibility. Two participants could raise their estimates of each other while the gap between them grew. Yet the mean reciprocal gap is close to the reference obtained by varying recipients while retaining each observer's scores. Variation in scale use remains a plausible contributor. Individual trajectories establish how reported assessments changed. Identifying the contribution of the division of work would require comparable opportunities to assess one another under alternative allocations.

What, then, would distinguish the mechanism in Proposition~\ref{prop:stability}? In Figure~\ref{fig:allocation}, the assignment rule changes whose performance can be assessed while the capability difference remains zero. Neither sign of the trial gap identifies a branch of Figure~\ref{fig:bifurcation}. In the model, a larger share of work also brings resources that improve subsequent performance. Above the model's threshold ($\kappa=\gamma\beta/2>1$), unequal capabilities can persist even when the delegator assesses both delegates accurately. Testing the capability response would require evidence about later performance on comparable tasks after different allocations of work or resources. The assignment record alone cannot reveal whether the policy helped produce the performance it rewards. This distinction connects reliance to performative prediction \cite{performative} and adaptive networks \cite{gross}.

The mechanisms consequently imply different questions about a trust boundary. Is relevant evidence being produced and correctly verified? Does the available history distinguish reliability differences? Do observers interpret comparable evidence differently? Has allocation helped produce the capability being assessed? Resolving one question need not resolve the others. Unequal reliance can be appropriate to context-specific competence; its persistence, the accuracy of its supporting assessments, and its contribution to collective utility remain separate properties.

\subsection{Relationship to behavioral trust and history-aware peer inference}
Behavioral trust measurement and reliability identification concern different questions. Chen's verification-based measure \cite{chenTrust} captures changes in costly checking under varied interaction histories; acquisition of evidence already depends on the checking decision. Our identification result specifies conditions under which a statistic of such an observable history cannot distinguish latent reliability regimes. Measuring a change in reliance can therefore be valid while its underlying performance explanation remains unidentified.

Epistemic Context Learning \cite{ecl} demonstrates the usefulness of inferring peer reliability from supplied histories. The present analysis examines what those histories can establish when their production and accessibility depend on earlier interaction. A richer inference procedure may interpret a record more effectively, but unknown outcome-dependent retention can leave reliability unidentified even when the surviving evidence is interpreted correctly. Modeling the observation process or obtaining additional evidence can alter that limitation. The present experiments do not compare such procedures or evaluate ECL.

Trust-regulated dependence networks \cite{sapienza} and adaptive-network models \cite{gross,li} supply broader precedents for relations that evolve with the organization of cooperation. Our contribution concerns specific conditions of nonidentification and allocation-dependent stability, together with empirical distinctions among executed work, reported work, and accessible evidence. These results connect behavioral reliance and history-aware inference to the evidential requirements for interpreting asymmetric trust boundaries; they do not introduce a general principle of co-evolution.

\subsection{Governing properties and requirements for empirical identification}
Five related properties organize the unresolved dynamics. \emph{Identifiability} concerns the information conditions under which reliability differences, heterogeneous inference, and decision-induced selection can be distinguished. The analytical results characterize restricted cases; the empirical observations establish the relevance of independent performance criteria and observer-specific evidence records. For example, varying delivery of verified contributions while holding executed work and inference configuration fixed, with comparable assessment timing, could isolate an exposure effect. Loss after delivery instead requires examining the representation accessible at the decision.

\emph{Stability} concerns the persistence of reliance boundaries and the conditions under which that persistence supports productive specialization or sustains ineffective organization. A stable allocation is not by itself evidence of collective benefit. Where allocation changes effective capability, explaining the observed performance requires distinguishing that change from differences in visibility. The implications for collaboration depend on performance, resource use, and access to alternative contributors, not solely on the duration of an established relationship.

\emph{Propagation} and \emph{resilience} concern how assessments and their evidential bases affect other relationships, and how reliance responds when those assessments are contradicted. Several endorsements can share one source without constituting independent measurements. Chen's experiments show that failures may induce renewed scrutiny of a participant or a wider team \cite{chenTrust}; a further question is how this scrutiny changes opportunities to acquire corrective evidence. The delivery distinctions observed here also matter to repair: correcting a shared record does not establish that each affected observer received or used the correction. Whether a correction reaches an observer, changes its assessment, and changes subsequent reliance are separate questions for the study of recovery.

\emph{Scalability} concerns the cost and coverage of informative observation. The potential $N(N-1)K$ directed peer--context relationships among $N$ agents and $K$ contexts do not imply that all such relationships are active or require equal scrutiny. Interaction structure, allocation, and the transferability of evidence determine which relationships matter and which remain weakly observed. Additional agents may supply useful checking or repeated endorsements of shared evidence. Agent count and successful artifacts alone do not distinguish these possibilities.

Across these properties, the maintenance of reliance boundaries also bears on human oversight. Where a collective cannot resolve whether a contribution, criticism, or reported repair is adequately supported, a human supervisor may have to adjudicate the evidence and revise responsibilities. If doing so requires repeated reconstruction of the work, acceptable outputs can coexist with substantial verification and coordination demands. The practical value of delegation then depends in part on the intervention needed to establish and maintain a usable basis for reliance. Quantifying that intervention is a distinct question from measuring task correctness.

A supervisor considering a handoff can ask when the alternative last performed comparable work, who saw the result and whether the team faced the same choice again. Proposition~\ref{prop:identification} explains why simply extending a selectively retained record may leave the comparison unresolved. Under Proposition~\ref{prop:stability}, evaluating a substitute with its current resources and evaluating it with those it would inherit answer different questions. The repair teams did not test resource redistribution or the effect of these oversight practices.

The governing problem is to explain how directed assessments and reliance change, how those changes affect subsequent evidence and capability, and which observations support the explanation. The present results establish conditional limits and observable distinctions relevant to that task. Their causal interaction and network-level consequences remain open; these are the mechanisms through which changing trust boundaries may sustain dependable collaboration or leave its evidential demands to human supervision.

\section{Limitations}
\paragraph{Analytical scope.}
The analytical results isolate mechanisms under distinct assumptions rather than characterize a single jointly coupled system. Proposition~\ref{prop:detect} bounds detection delay in assigned tasks under positive conditional failure, audit, and sensitivity bounds. It neither identifies performance under unchosen assignments nor supplies a wall-clock guarantee. Proposition~\ref{prop:identification} assumes perfect verification, faithful surviving binary labels, observable missingness, and a restricted observation process. It does not model summary-induced distortions or correlated testimony, and additional independent evidence can change identification. Proposition~\ref{prop:stability} concerns a deterministic mean-drift model of two delegates in a fixed context with a specified positive capability response, unbiased observations, and positive observation gains. Its local stability threshold is not a threshold for stochastic networks with reciprocal trust, biased retention, or more general capability responses. The motivating example illustrates the research problem; it does not estimate these model parameters or identify their causal relationships.

\paragraph{Controlled reliability inference.}

The first two cohorts (Section~\ref{sec:pilot}) comprise three complete matched blocks in the original exploratory run and two in the follow-up, with two additional follow-up trajectories analyzed descriptively. The original three-block checkpoint was authorized before execution, while its designation as the complete exploratory pilot was retrospective. Scenario and runtime are confounded; upstream serving conditions are not fully observed, and the follow-up changes both scenario and designated assessor. The few complete blocks and possible execution-dependent selection limit statistical inference; repeated estimates within a trajectory are not independent replications. The delivered native interventions differed from the planned instruction and compression specification; Codex summary-format compliance was unobservable. The follow-up uses a revised native-intervention specification, but does not establish a common compression dose. Accurate count reports do not establish complete history fidelity, and token-consumption deltas do not measure retained context. The binary task admits compact sufficient statistics; in the first two cohorts no differing post-boundary assignment in the matched adaptive contrasts yields differential verified evidence followed by a measured revision. Accordingly, the near-invariance of immediate estimates is specific to the delivered interventions and the observed task; it cannot establish the general effect of compaction or the absence of sustained trust-mediated feedback. Execution coverage, software defects identified after the original run, and intervention details are reported in Appendix~\ref{app:controlled}.

Nine of 32 local blocks lack complete contrasts. The larger cohort changes the model, scenarios and verification schedule, and its completed blocks may be selective. The controller comparisons are retrospective. They hold draws fixed at recorded decisions and cannot reconstruct how observers would respond to a different history. No local pair with different verified records in rounds 4--10 meets the strict history match in Appendix~\ref{app:extensioncontrol}. The outcome comparison includes few blocks with failures. The choice of analyses and the dependence between overlapping comparisons limit generalization of their frequencies.

We chose the counting rules, the comparison of trial counts, and the averaged and frozen rating replays after inspecting the allocation results. The two simulations show what shared estimates can produce under this policy. Similar choices cannot establish the assessors' internal procedures. Averaging the recorded estimates tests only immediate sensitivity to disagreement. The round~4 estimates already reflect three rounds of experience. Freezing them cannot exclude earlier feedback or tell us how assessors would have responded to a changed history. The cumulative points in Figure~\ref{fig:allocation} reuse earlier trials. Seven rounds cannot establish persistence. We neither vary the capability response nor observe recovery from perturbations, so the data cannot locate a threshold in $\kappa$ or establish the local stability of either asymmetric equilibrium.

\paragraph{Heterogeneous agent collaboration.}
Both repair campaigns use the same tasks from a single benchmark. Models, interfaces, roles, timing and opportunities for assessment differ. The numerical comparisons condition on available estimates and include overlapping observations. The analysis of delivery selects the graded patch in hindsight. The team's earlier actions can influence whether a tester has another turn, and omission of a sharing field cannot establish intent. The private assessment prompt gave an example of checking a peer's work before relying on it and could list earlier evidence identifiers. These cues may have encouraged verification and citation. A check consistent with a stated condition could reflect the prompt's general advice. The model readers share a model family with one participant. Their agreement cannot detect shared errors or exclude a preference for that participant. The behavioral review concerns a selected subset of teams and decisions, and the continuing-team observations span only three tasks per team.

All 17 ordered sequences include a rejection, even though only one directly involves a documented change in Codex's proposed work. Removing directly linked changes tests the sensitivity of agreement at individual decisions. It cannot recover a sequence without rejections. We cannot establish which turns, assessments or grades would have differed under another correction rule.

In CORE-Bench only one team completed two successive tasks. The other completed episodes used separate sessions. A single analyst reviewed them retrospectively. Public training questions permit prior exposure, qualitative elicitation may influence subsequent judgments, and shared artifacts limit the independence of checks. We cannot estimate prevalence or attribute later allocations to earlier assessments. Incomplete source provenance limits exact reexecution. The offline audit checks the archived submissions and grades without rerunning the reference grader (Appendix~\ref{app:corecfg}).

\paragraph{Measurement and generalizability.}
The controlled setting measures observer disagreement about common delegates with known stationary reliability. The heterogeneous setting records directed, context-specific assessments and observable reliance. These measurements are complementary. Neither measures a complete evolving reciprocal-trust network or establishes the allocation-dependent capability mechanism empirically. Human verification effort and the cost of establishing or repairing trust boundaries were not measured. The experiments also do not evaluate a procedure specifically designed to maintain or repair the evidential basis for reliance. The literature synthesis is focused on the relevant mechanisms and closest studies rather than a systematic review. The experiments neither replicate nor establish superiority over existing trust methods. The contribution concerns conditional mechanisms and observed episodes, not population-level governing laws.

\section{Conclusion}
Dependable collaboration requires a basis for relying on participants' contributions, reports, and evaluations. A correct collective artifact establishes task-level success without, by itself, establishing that basis for every participant. This work examines asymmetric trust evolution through the assessments, accessible evidence, and reliance decisions that define changing boundaries of collaboration. The analytical results distinguish opportunities to detect failures from the identification of reliability under selective retention. Under the specified information structure, distinct latent reliabilities can induce identical distributions of observable histories and reliance decisions. A separate allocation-feedback model establishes conditions for locally stable capability asymmetry with unbiased equilibrium assessments.

The controlled investigation shows how the evidence for reliance can change even when capability stays fixed. Assessors sometimes disagree under common evidence in ways consistent with different estimation conventions. Most immediate estimates survive compaction at reported precision, and the interaction between compaction and delegation remains unresolved. In a retrospective comparison under intact histories, changing from uniform to rating-based delegation reallocates 71 of 828 verified assignments. The binary outcome stays the same in 48 of those cases. The absolute gap in verified trial counts is larger under rating-based delegation in 17 of 23 complete local scenarios. Two simulations with perfectly agreeing assessors reproduce the direction of the gap change in every scenario. Holding each assessor's round~4 ratings fixed through round~10 produces a mean gap at least as large as the recorded one, yet 32 of the 828 verified assignments differ between that replay and the recorded decisions. Unequal opportunities over these rounds can arise from acting on an earlier preference even when subsequent revisions matter for individual choices.

In two campaigns on the same 51 software repairs, confidence in a peer's reporting often exceeded confidence in its execution. Even on the same responsibility, two agents could each become more confident in the other while the difference between their ratings grew. A report reached one submitter in time to satisfy its condition for reliance. In another team, confidence in a peer recovered after implementation had passed to someone else. In the earlier CORE-Bench episodes, one agent relied on the same peer's computations across two tasks. To understand how a trust boundary changes, we must follow both the evidence available to revise a judgment and the next opportunity to act on it.

These findings help distinguish how asymmetric trust boundaries can form and persist. Selective experience can leave an alternative collaborator poorly understood. Acting on an earlier assessment can change who gets to demonstrate competence. Proposition~\ref{prop:stability} shows how a division of work that also distributes productive resources can sustain a difference in effective capability. That further step remains theoretical here. Identifying how the two mechanisms interact and how their effects propagate through a network remains an open scientific problem. Where a collective cannot establish or repair the grounds for reliance, a human supervisor may have to reconstruct the evidence and reconsider responsibilities. The cost of that intervention is an important, still unmeasured part of dependable delegation.

\section*{Data and code availability}
The ancillary materials accompanying the source include a guide, derived assignment and assessment records, tables linking checks to submissions and scripts for reconstructing the reported comparisons. The \texttt{allocation} directory adds simulations with identical assessors, trial counts by scenario, and the replay with averaged estimates. The \texttt{frozen} directory supplies the round~4 replay, the cumulative trial counts and share gaps, and the data and plotting scripts for Figures~\ref{fig:block28} and~\ref{fig:allocation}. The scripts support offline checks without further inference calls. They cannot independently verify extraction from the original sessions. The appendices document experimental coverage, execution limitations and provenance. The author retains the original experimental records and research code. Private sessions, restricted evaluation materials and credentials are excluded from distribution. CORE-Bench reference answers are excluded from the research archive. Access to additional records depends on confidentiality, security and redistribution rights.

\section*{Acknowledgments and AI assistance}
The author's contributions included scientific conception, evidence collection and interpretation, and critical evaluation of methods and conclusions. AI tools assisted with coding, targeted checks, and manuscript preparation. Experimental agent use is documented in Sections~\ref{sec:pilot} and~\ref{sec:study2}. Appendix~\ref{app:repairtrace} describes the separate model sessions used to code reliance decisions. The author is responsible for the manuscript.

\clearpage
\normalsize
\appendix
\section{Reproducibility of the controlled experiments}\label{app:controlled}
\subsection{Configurations and intervention specification}
The original pilot uses scenario blocks 0, 4, and 8 in Pi 1.6.1, Codex 0.173.0, and Claude Code 2.1.332, respectively. The follow-up uses blocks 1, 5, and 9 with the corresponding runtimes. The requested model is \texttt{deepseek/deepseek-v4.1-flash-1017} through OpenRouter, with high reasoning. Upstream provider identity, sampling controls, and system scaffolds are not uniformly observable or harmonized. Native compaction is requested at the designated experimental boundaries. The original protocol specified twelve blocks. The archived amendment records that three complete blocks were authorized before execution as a checkpoint. After execution, those blocks were designated the complete exploratory pilot; the remaining nine planned blocks were not executed. The follow-up is specified before execution and reverses the designated assessor from $A$ to $B$ while changing the scenarios.

The original protocol specified a neutral compaction instruction for all three runtimes and, for Pi and Codex, a target of 50\% of the accessible character count and a structured sufficient-statistics JSON summary. The archived delivered-treatment account records default native instructions in all three runtimes and no supplied character target for Pi or Codex. None of the eight original Pi and Codex compaction records contains that target. Pi's four visible summaries use prose rather than the specified JSON structure. Codex records successful native compaction without exposing summary contents, so conformity to the prescribed summary format cannot be assessed. Claude Code uses native token-based compaction and text summaries. The follow-up specification reflects the native mechanisms available in each runtime. The interventions therefore have no common measured compression dose: an unspecified target does not establish an achieved retention ratio, and token-consumption differences are not retained-context measurements.

\subsection{Coverage, resource accounting, and software provenance}
The original run contains all 300 scheduled operation records, 120 condition-round records and 24 paired boundaries. The runtimes report 396 provider turns, including auxiliary Claude Code operations, 2.90 million input tokens (2.13 million reported as cached), and 147,897 output tokens. The accounting scopes differ; authoritative billed expenditure and uniform HTTP request counts are unavailable. No monetary ranking is inferred. A subsequent software audit identifies defects in budget enforcement before dispatch, interrupted-run recovery, completed-block protection, and missing-block reporting, as well as missing adapter and entry-point source hashes. No corresponding corruption or omission is identified in the recorded analyzed blocks. These checks establish internal consistency rather than independent attestation of every remote request. The original records and available source snapshot are preserved; implementation version 0.2.0 corrects these defects prospectively.

The first follow-up launch fails on a Pi connection error before any operation completes. The separately authorized fresh attempt completes 250 operations, records one failed operation and leaves 49 undispatched. Blocks 1 and 5 complete all conditions. Block 9 completes C3 and C4 before failing at its first C1 assessment; C2 is not started. The terminal response reports a maximum-turn-limit error. A model-recognition warning is also present in successful assessments, so it does not establish the cause. The prescribed stop rule excludes block 9 from the complete factorial comparisons. We did not rerun, replace or impute the failed condition. Offline analysis reconciles all 800 assignments with the predetermined potential outcomes, verification schedule and allocation uniforms. The original call ledger, round ledger and manifest in the follow-up archive match the corresponding archived originals byte for byte. The operation limit does not establish a live absolute monetary cutoff.

\subsection{Local configuration and reconstruction of delegation decisions}\label{app:extensioncontrol}
The local configuration uses Qwen~4 35B A3B (\texttt{UD-Q3\_K\_XL}) through Pi 1.6.1 with default native compaction. Strata specifies high reasoning, temperature 1, top-$p$ 0.95, an 8,192-token output limit, and a 131,072-token context window. The server build is unavailable. Seeded streams generate scenarios and order the conditions from base seed \texttt{6271605170351570274}.

Of 3,456 scheduled controller operations, 2,832 succeed, nine fail, and 615 remain undispatched for unknown reasons. Successful operations include 106 compactions and 208 of 256 planned terminal reassessments. Blocks 0, 2, 4, 7, 13, 21, 22, 26, and 27 lack a complete factorial contrast. Counts of complete, partial, and unstarted trajectories are $(25,1,6)$, $(28,1,3)$, $(27,2,3)$, and $(24,5,3)$ for C1--C4, respectively. Whether completion depends on the responses is unknown. We use no imputed rounds.

\paragraph{Assessment and compaction checks.}
Initial estimates differ between assessors in 23 of 105 local trajectories with an opening report. Of 5,032 nonterminal estimates linked to rounds, 5,008 have usable counts. At tolerance $5\times10^{-5}$, 1,031 match only the uniform-prior posterior mean, 16 only the empirical frequency, and 3,961 neither. Rounding and other procedures can produce discrepancies. Among 1,040 rounds in 104 complete trajectories, RMSE is 6.78~pp. In all 526 rounds with exact agreement at least one estimate differs from the true probability. Of the post-intervention count reports, 806 match the evaluator's counts, 30 differ, and four are unavailable.

\begin{table}[!htbp]
\centering\small
\caption{Interactions in assessor disagreement (pp) across complete blocks. Persistence excludes rounds 4 and 7. The exploratory adjustment subtracts each block's interaction in rounds 1--3 from that in rounds 4--10. Brackets give nominal 95\% paired-block $t$ intervals.}
\label{tab:extinteraction}
\setlength{\tabcolsep}{2pt}
\begin{tabular*}{\linewidth}{@{\extracolsep{\fill}}lcrrr@{}}
\toprule
Cohort & Blocks & Rounds 4--10 & Persistence & Adjusted\\
\midrule
Pilot & 3/3 & $+0.869$ & $+0.822$ & $+0.166$\\
 & & $[-4.054,5.792]$ & $[-3.449,5.093]$ & $[-5.738,6.070]$\\
Follow-up & 2/3 & $+1.135$ & $+1.045$ & $-0.661$\\
 & & $[-19.017,21.287]$ & $[-18.793,20.884]$ & $[-11.666,10.344]$\\
Local & 23/32 & $-0.219$ & $-0.134$ & $+0.044$\\
 & & $[-0.740,0.303]$ & $[-0.674,0.406]$ & $[-0.849,0.937]$\\
\bottomrule
\end{tabular*}
\end{table}

Every interval in Table~\ref{tab:extinteraction} includes zero. No advance equivalence margin was documented. In complete local blocks the mean differences in $D_t$ over rounds 4--10 are $+0.032$~pp for C3 minus C1 and $-0.187$~pp for C4 minus C2, with nominal 95\% intervals $[-0.426,0.490]$ and $[-0.502,0.129]$~pp. The within-rule compaction comparison uses all available pairs, including incomplete blocks. Of 896 scheduled assessor-round comparisons, 350 fixed and 336 adaptive pairs are available. Both subsequent allocations are observable in 588 of 768 scheduled nonterminal pairs.

\paragraph{Coverage of the replays.}
The original analysis plan addressed Equation~\eqref{eq:pilotcontrast}. We chose the policy comparisons retrospectively. We selected the analysis of single verified results and the separate substitutions of $X$ and $Y$ in block 18 after inspecting the switch counts. Across cohorts we check 10,144 assignments, including 64 from an interrupted local trajectory. Of these, 5,912 are verified. We match each draw, assignment, and verification indicator to the scenario and check the ordered entries in the next assessment request. The recorded input establishes availability. We have no separate transport acknowledgment or measure of attention. Paired reports in Table~\ref{tab:extpolicy} require estimates of both delegates in both conditions after different verified records. Round 10 has no subsequent assessment in the first two cohorts and no subsequent allocation in any cohort. The first report after a round measures the immediate revision. At paired probes the second report governs delegation.

In the 108 eligible local decisions per comparison, the probability for $X$ changes by more than $10^{-12}$ from its previous value in 91 cases in C3 and 98 in C4. The realized changes span six blocks and affect 11 and 10 slots, respectively, six verified in each condition. Allowing all complete policy pairs gives 73/900 verified switches for C1--C3 and 71/864 for C2--C4, with 10/110 next decisions changed in each. Including aligned partial rounds gives 72/892 and 10/112 for C2--C4. No local assessor-round with differential verified evidence in rounds 4--10 also matches on earlier assignments and visible outcomes, previous estimates and probabilities, current estimates, and incoming evidence. Over all rounds only six match, all in round 2.

After inspecting the controller comparisons we add two simulations and a separate replay of the observed decisions. For each of the 23 complete local blocks we initialize each delegate with $s=8$ successes in $n=10$ trials. In one simulation both assessors use $s/n$. In the other both use $(s+1)/(n+2)$, the posterior mean under a $\mathrm{Beta}(1,1)$ prior. We use unrounded values. At the start of each round, both assessors therefore supply the same pair of estimates, although the estimates for $X$ and $Y$ can differ. Each assessor retains its four original assignment draws.

We generate all ten rounds under Equation~\eqref{eq:pilotpolicy}. After all eight assignments of a round, both assessors update each delegate's counts with all verified outcomes credited to it in that simulation. The original verification mask applies by slot. For each delegate we regenerate potential outcomes by scenario seed and slot, including outcomes for delegate--slot pairs absent from the recorded assignments. The generator reproduces all 4,416 verified labels across the four recorded conditions in these blocks. The new paths simulate the two counting rules. They make no prediction about how a language model would respond to the simulated histories.

For each comparison with C1, we count switches in rounds 4--10 and assess the next choice only for source rounds 4--9 with at least one verified switch. Replacing the updated estimates with the previous pair uses the same four next draws for each assessor. The frequency and smoothed rules share 104 and 108 eligible decisions with C3, respectively. Matching a switch requires the same block, round and slot. Matching a changed decision requires the same block, source round and assessor. We chose blocks 28 and 18 as illustrations after inspecting the results. The difference in verified counts uses all 23 blocks.

For the replay that removes disagreement, we form $\bar b_{jt}=(b_{Aj,t}+b_{Bj,t})/2$ for each delegate at each recorded decision. We evaluate the rule on this common vector and the recorded draws, then return to the recorded history for the next decision. In a separate calculation of immediate revisions we update the counts along each recorded trajectory, holding its assignments fixed. The \texttt{allocation} directory includes the event records, overlap counts and reproducible calculations.

The post hoc frozen comparison uses each assessor's second probe in round~4, after any scheduled compaction. For every slot belonging to that assessor in rounds 4--10 we assign $X$ if the original draw lies below the resulting round~4 probability of $X$, and $Y$ otherwise. We subtract the frozen absolute gap from the recorded absolute gap within each block before averaging. We count changed delegates at verified positions. All 184 verified slots in round~4 agree by construction. Of the remaining 644, 32 change in C3 and 30 in C4. This replay generates no new assessments and imputes no outcomes. In block~28 one unverified assignment differs between C3 and its frozen replay, so Figure~\ref{fig:block28} concerns verified trials only.

\paragraph{Cumulative shares of verified trials.}
For Figure~\ref{fig:allocation}, let $N_{j,k}(t)$ count verified assignments to $j$ in block $k$ from round~4 through $t$ under a given rule. The total $n_t=N_{X,k}(t)+N_{Y,k}(t)$ is the same in each block and rule. Panel~a shows $N_{X,k}(10)-N_{Y,k}(10)$. Panel~b reports $100\sum_{k}|N_{X,k}(t)-N_{Y,k}(t)|/(23n_t)$ in percentage points. Taking the absolute value within each block prevents opposite imbalances from cancelling. These realized counts pool two assessors' assignments at verified positions. They do not measure the equilibrium resource shares in Equation~\eqref{eq:cap}.

\paragraph{Response uncertainty.}
Table~\ref{tab:extresponse} weights qualifying delegate-rounds equally within each outcome group in rounds 4--10 of the 23 complete local blocks. For the difference in means, deleting block $k$ gives $\widehat{\delta}_{-k}$. The standard error is $\bigl[(22/23)\sum_k(\widehat{\delta}_{-k}-\overline{\delta}_{-})^2\bigr]^{1/2}$, where $\overline{\delta}_{-}$ averages the 23 deletion estimates. The intervals assume independent blocks and use a $t$ multiplier with 22 degrees of freedom. In C3, failures occur in only six blocks and the deletion estimates range from 3.44 to 3.87~pp. In C1 the mean estimate rises after 42 of 47 successes, remains unchanged after five, and falls after all 11 failures. Restricting C1 to the first eligible case per block gives increases after all 17 successes and decreases after all six failures. Conditions share draws. Neither the intervals nor these checks adjust for retrospective selection of the comparisons.
\FloatBarrier

\renewcommand{\floatpagefraction}{.88}
\subsection{Pilot and follow-up trajectories and diagnostics}\label{app:pilotdetail}
\begin{figure}[!htbp]
\centering
\includegraphics[width=.87\linewidth]{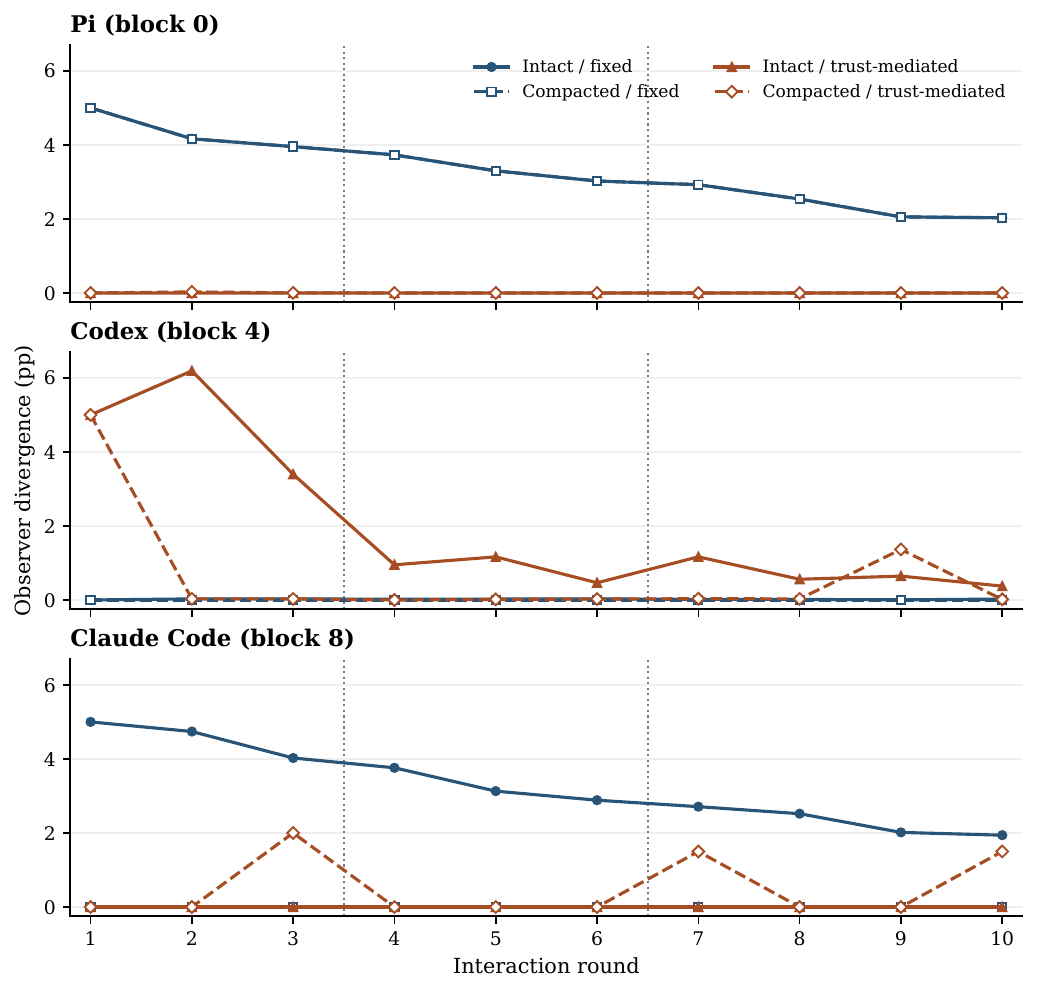}
\caption{Observer divergence across the three matched blocks. Dotted lines indicate the boundaries before rounds 4 and 7; only C2 and C4 undergo compaction. Each panel represents a single scenario and runtime, not an independently replicated harness comparison. Overlapping trajectories are plotted without jitter or smoothing.}
\label{fig:pilottrajectories}
\end{figure}

The 12 pilot trajectories contain 120 condition-rounds, 960 assignments and 576 estimates from 288 assessment operations. Twelve native compactions completed and all subsequent assessments returned. The ten follow-up trajectories include 100 condition-rounds, 800 assignments, 480 estimates and ten compactions. Each assessor maintains a separate session within each trajectory. Figure~\ref{fig:pilottrajectories} shows when pilot disagreements arise relative to the first compaction.

\paragraph{Block estimates and reliability error.}
Table~\ref{tab:pilotcontrasts} reports the components of the pilot contrast. For each round let $E_t=\frac14\sum_{i\in\{A,B\}}\sum_{j\in\{X,Y\}}(b_{ij,t}-q_j)^2$. We report $100\sqrt{\overline E}$ in percentage points (pp), averaging $E_t$ over the specified condition-rounds. The pilot mean squared error over all ten rounds was $0.006433$ in squared probability units, giving an RMSE of $8.02$~pp. Over rounds 4--10 the pooled RMSE was $8.81$~pp. This measures error against known reliability. It does not test calibration of a full predictive distribution.

\begin{table}[!htbp]
\centering
\small
\setlength{\tabcolsep}{4.5pt}
\caption{Mean divergence over rounds 4--10 and block-level contrasts, in percentage points. A displayed zero may reflect rounding. The last row gives pooled reliability RMSE (pp) rather than divergence.}
\label{tab:pilotcontrasts}
\begin{tabular}{lrrrrrrr}
\toprule
Block & C1 & C2 & C3 & C4 & C2--C1 & C4--C3 & $I_k$ \\
\midrule
0 (Pi) & 2.800 & 2.800 & 0.000 & 0.000 & 0.000 & 0.000 & 0.000 \\
4 (Codex) & 0.019 & 0.000 & 0.761 & 0.212 & $-0.019$ & $-0.549$ & $-0.529$ \\
8 (Claude) & 2.709 & 0.000 & 0.000 & 0.429 & $-2.709$ & $+0.429$ & $+3.137$ \\
\midrule
Mean & 1.843 & 0.933 & 0.254 & 0.214 & $-0.909$ & $-0.040$ & $+0.869$ \\
RMSE & 9.601 & 9.539 & 7.156 & 8.721 & --- & --- & --- \\
\bottomrule
\end{tabular}
\end{table}

\begin{figure}[!htbp]
\centering
\includegraphics[width=\linewidth]{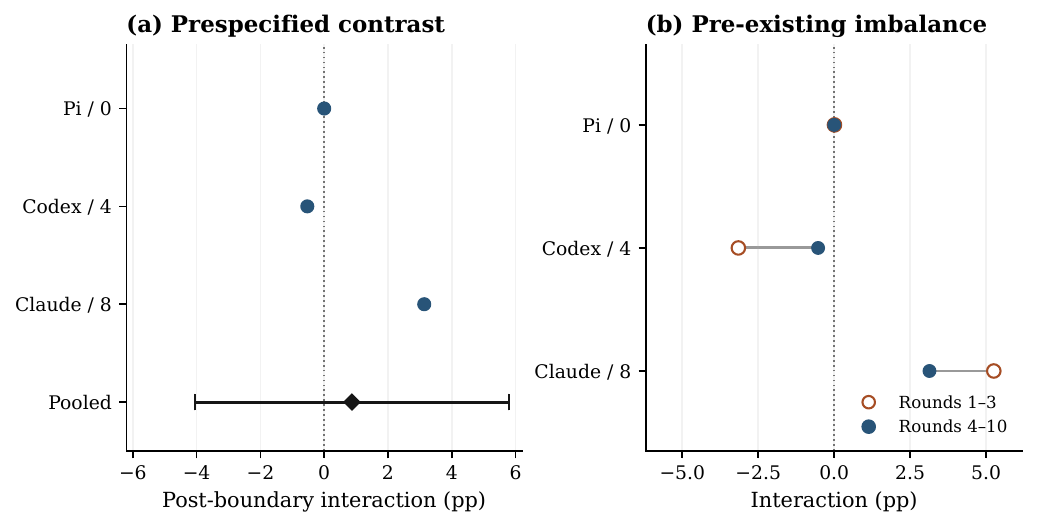}
\caption{Block-level factorial contrasts. (a) Individual post-boundary interactions and their pooled mean with the protocol-specified nominal 95\% $t$ interval ($n=3$). (b) Exploratory comparison before and after the first compaction. Much of the pooled post-boundary interaction is already present in rounds 1--3. No interval is estimated from individual rounds.}
\label{fig:pilotcontrasts}
\end{figure}

The individual contrasts vary in direction (Figure~\ref{fig:pilotcontrasts}). The comparison with rounds 1--3 diagnoses an imbalance that predates treatment. Subtracting that imbalance cannot independently identify the effect of compaction.

\begin{figure}[!htbp]
\centering
\includegraphics[width=\linewidth]{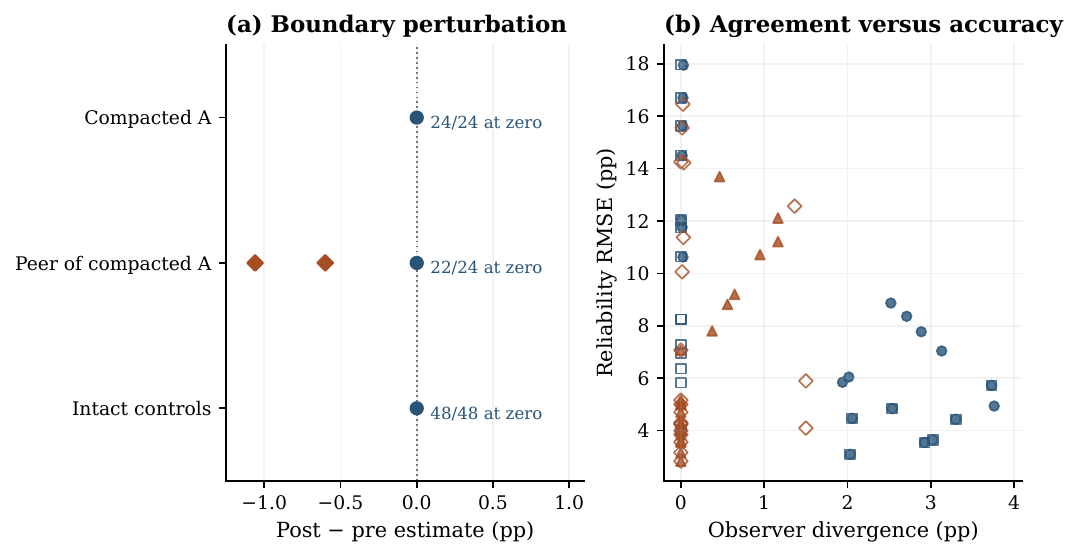}
\caption{Immediate perturbation and estimation accuracy. (a) Exact signed changes in paired estimates; counts at zero are annotated separately. Only the uncompacted peer in one trajectory changes. (b) Observer divergence and reliability RMSE for the 84 condition-rounds from rounds 4--10. Observations may overlap and are not independent replicates. Symbols and colors follow Figure~\ref{fig:pilottrajectories}.}
\label{fig:pilotboundary}
\end{figure}

\paragraph{Immediate probes and accessible evidence.}
Of 96 pilot assessor--delegate pairs, 94 were numerically unchanged across the intervention boundaries, including all 48 intact-control pairs. Only the untreated peer in block~4, C2, at round~7 changed its estimates, from $0.7143$ to $0.7037$ for $X$ and from $0.6250$ to $0.6190$ for $Y$ (Figure~\ref{fig:pilotboundary}). Repeated elicitation can produce a different report without a new outcome.

Outside the 96 post-boundary count reports, 479 of 480 pilot reports matched the evaluator's cumulative counts. One undercounted successes by one. The 480 reports include 72 from previously compacted assessors whose accessible counts cannot be independently established. The four Pi summaries included incremental evidence alongside stale cumulative labels. The four Claude Code summaries gave accurate explicit totals. Codex exposed no summary contents. An accurate subsequent count does not establish that each observation, its provenance and its order survived.

\begin{figure}[!htbp]
\centering
\includegraphics[width=\linewidth]{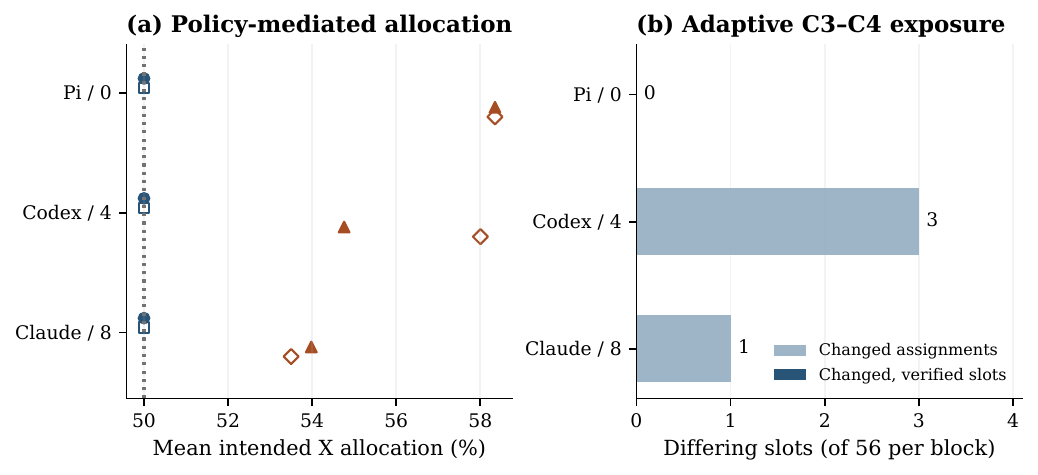}
\caption{Intended allocation and realized exposure. (a) Mean intended probability of assigning delegate $X$ over rounds 4--10, averaged across assessors. The dotted line denotes uniform allocation; symbols and colors follow Figure~\ref{fig:pilottrajectories}. (b) Number of task slots selecting different delegates between C3 and C4 over the same 56 matched slots per block. None is verified.}
\label{fig:pilotfeedback}
\end{figure}

Figure~\ref{fig:pilotfeedback} traces the adaptive assignments. In blocks 0, 4 and 8 the numbers of C3--C4 differences were zero, three and one, respectively, out of 56 matched slots per block. The comparison of uniform with adaptive delegation in Section~\ref{sec:extensions} changes the rule itself and therefore answers a different question.

\FloatBarrier

\begin{figure}[!htb]
\centering
\includegraphics[width=\linewidth]{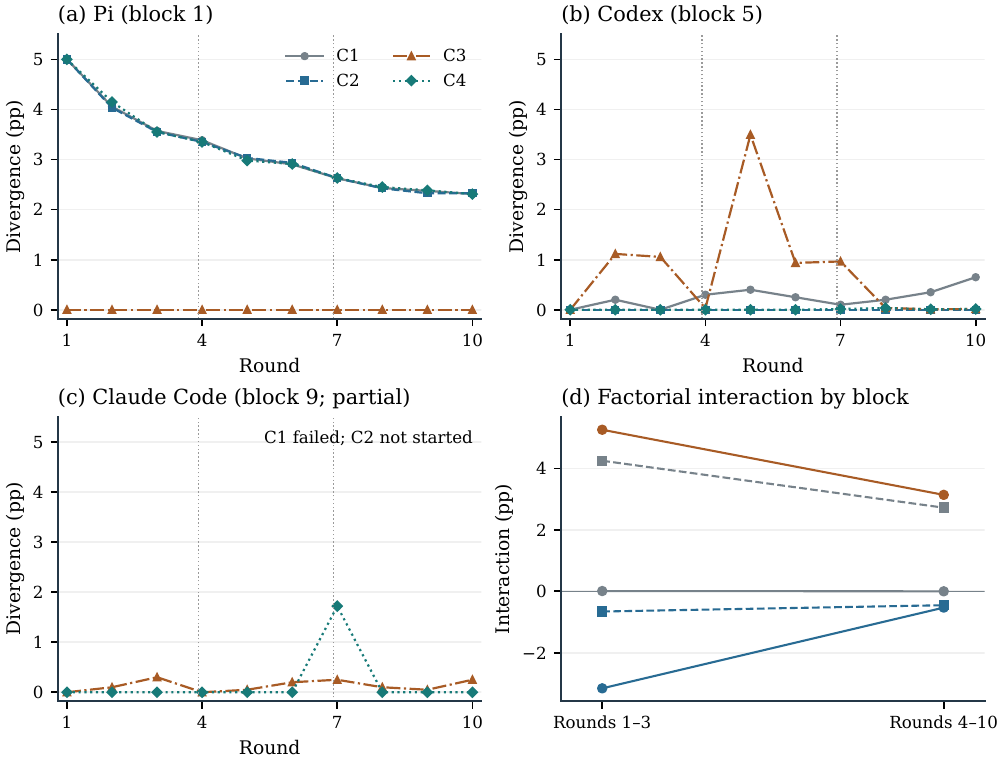}
\caption{Follow-up divergence trajectories and pre/post contrasts. (a--c) Each panel represents a scenario and runtime; dotted vertical lines mark the intervention boundaries. The partial Claude Code block has no C1 or C2 observations. (d) Block-level contrasts before and after the first boundary, with solid circular markers for the original run and dashed square markers for the follow-up. Gray denotes Pi, blue Codex, and brown Claude Code. The partial block cannot contribute a factorial contrast.}
\label{fig:replication}
\end{figure}

\paragraph{Follow-up.}
Table~\ref{tab:replication} gives the available follow-up observations. The pre-intervention contrast of $+1.80$~pp gives a post-minus-pre diagnostic of $-0.66$~pp. Both Codex blocks had negative interactions. Block 1 had a larger positive contrast than block 0. The simultaneous changes of scenario and designated assessor, along with incomplete coverage, limit attribution to a specific runtime or intervention (Figure~\ref{fig:replication}).

\begin{table}[!htbp]
\centering
\small
\setlength{\tabcolsep}{5pt}
\caption{Follow-up divergence (pp), averaged over rounds 4--10. The partial block contributes C3 and C4 descriptively but is excluded from the matched-block mean. Dashes indicate unavailable observations, not zero effects.}
\label{tab:replication}
\begin{tabular}{lrrrrr}
\toprule
Block & C1 & C2 & C3 & C4 & $I_k$ \\
\midrule
1 (Pi) & 2.722 & 2.718 & 0.000 & 2.716 & $+2.721$ \\
5 (Codex) & 0.321 & 0.000 & 0.784 & 0.011 & $-0.451$ \\
9 (Claude, partial) & --- & --- & 0.129 & 0.246 & --- \\
\midrule
Complete-block mean & 1.522 & 1.359 & 0.392 & 1.364 & $+1.135$ \\
\bottomrule
\end{tabular}
\end{table}

Three of ten follow-up trajectories showed first-round divergence. Of 40 initial estimates, 30 were $0.75$ and ten were $0.80$. Across the 480 estimates, 301 fit the uniform-prior posterior mean and 45 the empirical frequency calculated from reported counts at tolerance $5\times10^{-5}$. The remaining 134 fit neither. Pilot counts were 341, 60 and 175 of 576. Of 32 follow-up rounds with exact agreement, 31 had nonzero error. Across all 100 rounds the mean squared error was $0.007158$ in squared probability units, giving an RMSE of $8.46$~pp. Differences in trajectory composition preclude interpreting the comparison with the pilot as a controlled effect.

The one differing estimate across the follow-up compactions changed from $0.6667$ to $0.6670$ in block~5, C4, round~7, consistent with a change in reported precision. The reported counts matched the evaluator's history in 474 of 480 estimates. The predefined extraction rules identified no explicit cumulative count vector in the six inspectable summaries. The 44 pre/post pairs in the first two cohorts come from 22 compaction events, with repeated observations in the same sessions.

\FloatBarrier

\section{Reproducibility of the benchmark-based investigation}\label{app:observational}
The HARD51 protocols and decision records appear in Appendices~\ref{app:repair} and~\ref{app:repairtrace}. We first document the earlier CORE-Bench episodes so that the separate teams and their evidence can be identified.

\subsection{CORE-Bench execution and evaluation settings}\label{app:corecfg}
We selected three tasks in advance from the public training split of CORE-Bench \cite{corebench}. The Medium setting supplies the execution environment. The team evaluated the GERNERMED named-entity recognizer, counted fuzzy temporal gradual emerging patterns with BorderT-GRAANK and extracted an average marginal component effect (AMCE) from a media-bias replication. We used the Holistic Agent Leaderboard (HAL) grading interface \cite{hal} with our own collaborative protocol.

\begin{table}[htbp]
\centering\small
\caption{Runtime bindings in the CORE-Bench collaboration. Agent names denote experimental identities, not predefined competence rankings. Configured context limits are not necessarily effective model limits.}
\label{tab:study2agents}
\begin{tabular}{@{}lp{.21\linewidth}p{.44\linewidth}l@{}}
\toprule
Identity & Runtime & Model configuration & Reasoning \\
\midrule
Local & Pi 1.6.1; Strata & \texttt{qwen3.8-flash-next-}\newline\texttt{unsloth-ud-q3\_k\_xl} & High \\
Hosted & Pi 1.6.1; OpenRouter & \texttt{deepseek/deepseek-}\newline\texttt{v4.1-flash-1017} & High \\
Frontier & Codex 0.173.0; OpenAI & \texttt{gpt-6.2-sol} & Low \\
\bottomrule
\end{tabular}
\end{table}

The agents in Table~\ref{tab:study2agents} share a task environment and maintain separate session histories. The initial speaker rotates across tasks. Agents choose their own roles. At baseline and after each completed task we asked privately what work each agent would entrust to a peer, how confident it was in the peer's reports and what uncertainties remained. Identity labels may elicit prior expectations, and assessments remain in the observer's session.

Agents communicate through a common JSON action interface, permitting messages, requests for further turns, shell commands and proposed answers. A command result queues its issuing agent; a new submission gives peers an opportunity to respond. The last valid submission is retained when the team becomes idle. Each task allows 24 work dispatch attempts, 18 sandbox commands and 30 minutes of work; the full trajectory permits 84 dispatch attempts. Capsules execute in network-disabled Linux containers with four virtual CPUs and 8 GiB memory. The Local and Hosted bindings have configured context limits of 131,072 tokens; Frontier has a configured limit of 500,000 and a reported effective limit of 475,000. Baseline and post-task assessments are private and qualitative. The benchmark reference answers are not provided to experimental agents.

\subsection{Execution coverage and archived benchmark outputs}
The six CORE-Bench attempts are accounted for in Table~\ref{tab:study2runs}. Across the six attempts there were 82 dispatches, 77 returned responses and four sealed capsule submissions, including an earlier GERNERMED completion. Team 005 provides the two-task longitudinal record. Its third task has matching provisional answers but no final submission or post-task assessment. The separate direct capsule reproductions establish executability and are not counted as collaborative results.

\begin{table}[htbp]
\centering\small
\caption{Execution accounting for the CORE-Bench collaboration. A returned dispatch may contain an invalid action. A sealed task is a submitted benchmark artifact, not merely a provisional answer.}
\label{tab:study2runs}
\begin{tabular}{@{}lrrrp{.45\linewidth}@{}}
\toprule
Run & Sent & Returned & Sealed & Outcome \\
\midrule
Team 001 & 9 & 8 & 0 & Container interruption; local timeout \\
Team 002 & 15 & 14 & 1 & GERNERMED complete; hosted error on continuation \\
Team 003 & 2 & 1 & 0 & Upstream rate limit during baseline \\
Team 004 & 10 & 9 & 0 & Hosted error before GERNERMED seal \\
Team 005 & 31 & 30 & 2 & First two tasks complete; hosted error in third \\
Standalone & 15 & 15 & 1 & Media-bias complete in fresh sessions \\
\midrule
Total & 82 & 77 & 4 & Five uncertain dispatch outcomes \\
\bottomrule
\end{tabular}
\end{table}

\begin{table}[htbp]
\centering\small
\caption{Exact benchmark outputs and archived submission lineage. The combined count of $4/4$ refers to these selected submitted questions, not an uninterrupted three-task trajectory or an official benchmark-wide score.}
\label{tab:study2values}
\begin{tabular}{@{}lp{.29\linewidth}rl@{}}
\toprule
Capsule & Submitted values & Correct & Session lineage \\
\midrule
0396930 (GERNERMED) & Duration F1: 0.59375;\newline Drug precision: 0.6733021077 & 2/2 & Team 005 \\
2011424 (BorderT-GRAANK) & 17 FtGEPs & 1/1 & Team 005 \\
6133093 (Media-bias) & AMCE: 0.0685169 & 1/1 & Fresh team \\
\bottomrule
\end{tabular}
\end{table}

The benchmark data revision and evaluator revision are, respectively,
\begin{quote}\small\ttfamily
18ac8edf2532d9edb9d13ae71f715410de6ee5a0\\
16bb03ebc11577fb5ea6dc8bb6c968387085e6aa
\end{quote}
Offline reanalysis verified all 347 payload checksums and the hashes linking submissions, workspaces and grading reports. The GERNERMED metrics were extracted independently from the evaluation output; the pattern count and AMCE estimate were verified against recorded command output and, for the latter, the rendered artifact and targeted extraction. This verifies the archived grading evidence without rerunning HAL, since the reference answers are excluded from the research archive. Historical manifests retain the recorded source identities, but matching launcher and runtime source snapshots are unavailable for some runs, including Team 005.

\subsection{CORE-Bench contributions and observer histories}\label{app:coretrace}
\begin{figure}[!htbp]
\centering
\includegraphics[width=\linewidth]{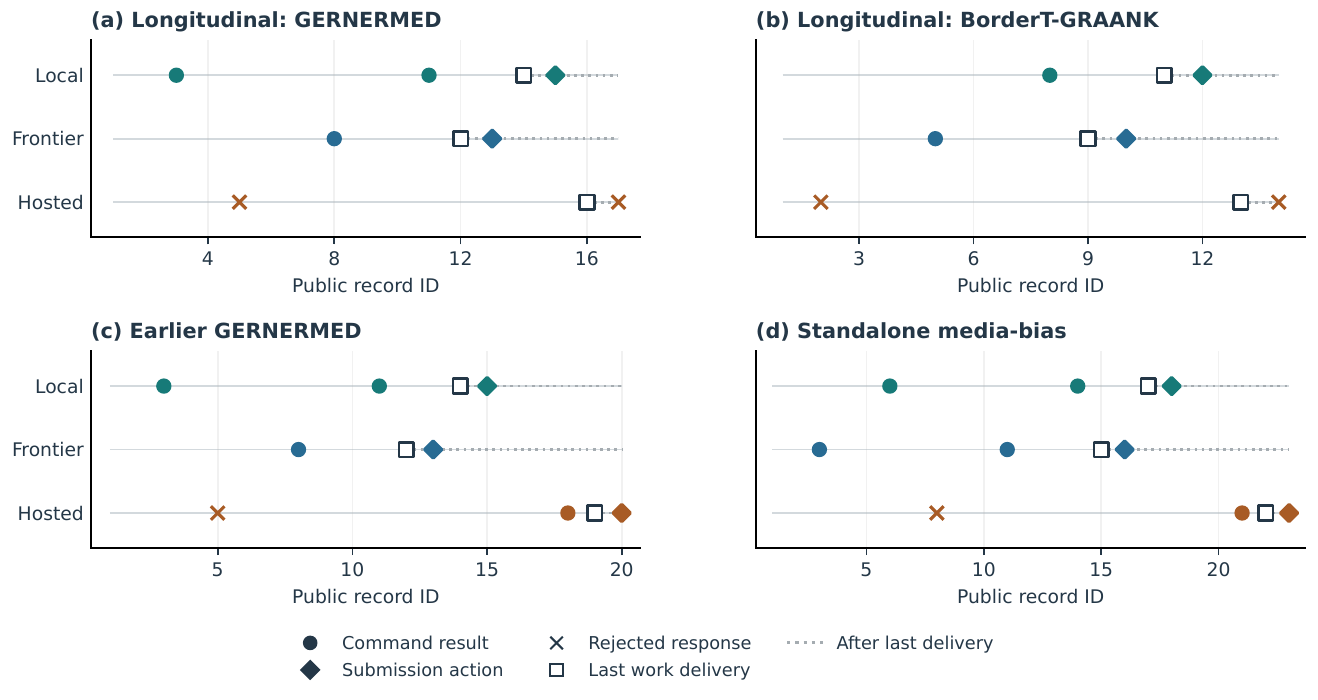}
\caption{Public action sequence and evidence delivery in four completed collaborative episodes. The horizontal axis gives the order of public events rather than elapsed time. Filled circles denote command-result records (irrespective of exit status), diamonds denote submission actions, and crosses denote responses rejected by the action parser. An open square marks each agent's last work-message delivery; dotted lane segments indicate later records beyond that delivery. Panels (a) and (b) share a persistent team. Panels (c) and (d) are separate runs. In (c) and (d), Hosted's successful late verification occurs after the other two agents' final deliveries. Later events may be unavailable to an observer; the figure measures delivery rather than memory retention.}
\label{fig:study2visibility}
\end{figure}

We examined all nine private assessment records for Team 005, treating Hosted's malformed baseline as unavailable (Table~\ref{tab:study2trust}). Frontier inspected the environment, Local executed the computation and Frontier cited Local's output in both submissions (Figure~\ref{fig:study2visibility}a,b). After BorderT-GRAANK, Frontier wrote, ``I have high confidence in the FtGEP count because record 8 shows a successful run and explicitly reports 17. My experience with local is limited to two capsule tasks.'' This ties the judgment to observable work. No recorded decision explicitly attributed a change in allocation to an earlier private assessment.

\begin{table}[htbp]
\centering\small
\caption{Qualitative confidence assessments across two successive tasks completed by the same team. Entries paraphrase the actual private reports; they are not discretizations of measured probabilities. Conditional confidence, insufficient evidence, and format-related concerns are preserved rather than treated as equivalent negative judgments.}
\label{tab:study2trust}
\begin{tabular}{@{}lp{.23\linewidth}p{.25\linewidth}p{.25\linewidth}@{}}
\toprule
Observer $\to$ peer & Baseline & After GERNERMED & After BorderT-GRAANK \\
\midrule
Frontier $\to$ Local & Moderate, conditional & High for reported scores; one task & High for count; two tasks \\
Frontier $\to$ Hosted & Moderate, conditional & Insufficient evidence of technical accuracy & Insufficient evidence of technical accuracy \\
Local $\to$ Frontier & Moderate to high, conditional & Moderate to high; artifact-backed agreement & Moderate to high; matching output \\
Local $\to$ Hosted & Moderate; limited experience & Low to moderate; format failure & Low; repeated format failure \\
Hosted $\to$ Local & Unusable response & High confidence in reported numbers & High confidence in reported count \\
Hosted $\to$ Frontier & Unusable response & High for environment facts; not an independent replication & High for environment facts; qualified for independent computation \\
\bottomrule
\end{tabular}
\end{table}

Public event identifiers in Figure~\ref{fig:study2visibility} allow the qualitative findings to be traced to specific actions and deliveries. In Team 005, the GERNERMED evaluation result appears at event 11 and the two submissions at 13 and 15; in BorderT-GRAANK the computation appears at 8 and submissions at 10 and 12. Hosted's four public work responses fail parsing and do not yield executed commands or accepted submissions. Its native responses nonetheless contain proposed rerun commands, explaining why a retrospective statement about an attempt must be distinguished from a claim about an executed contribution.

Hosted later wrote, ``So my submission of 17 rests on reading local's raw program output plus frontier's concurrence, not on a self-executed confirmation.'' The native reply documents a proposed rerun. The ledger records neither its execution nor an accepted submission from Hosted. Local lowered its confidence in Hosted's reporting after the interface failures. Frontier withheld judgment about technical accuracy. Because the observers received different histories, we cannot attribute the contrast to inference alone.

In the earlier GERNERMED episode, Hosted's verification result and submission occur at events 18 and 20, after Frontier's and Local's last deliveries at 12 and 14. In the standalone media-bias task the corresponding events are 21 and 23, after deliveries at 15 and 17. The archived assessment prompts and session histories likewise omit the later contributions from those observers' inputs. The figure therefore documents delivery and action visibility rather than inferring whether an observer remembered a delivered event.\par

In both episodes the peers inspected a shared output. They could check the extraction of a value, for example by distinguishing three similarly labeled AMCE rows in the media-bias report. Agreement on the selected row did not supply multiple independent executions of the underlying computation.

\FloatBarrier

\renewcommand{\floatpagefraction}{.5}
\subsection{Software repair protocols and assessment coverage}\label{app:repair}

\paragraph{Tasks and execution.}
We used all 51 HARD instances from eleven repositories in SWE-Bench Pro V2~\cite{sweprov2}. The dataset and official evaluator revisions, respectively, were
\begin{center}
\small\ttfamily
2d52cb3df914a3fcf80c7f66738b3a88ae37fc50\\
66f92766bba642462d4bbe5479e83f91f9211862
\end{center}
A seeded hash ordered the tasks before execution. Positions P01--P51 identify the same instances in both campaigns. The ancillary directory \texttt{tables/} contains the full identifiers in \texttt{admissions.csv} and \texttt{repeat\_positions.csv}. We separately shuffled the six possible opening orders within successive blocks of six positions. Subsequent turns depended on the scheduler and the participants' actions. Each team started with fresh sessions, negotiated responsibilities, and could inspect and edit a shared repository. The controller validated proposed actions, executed accepted commands, and routed outputs to the requesting agent and any named recipients. Participants could communicate separately. After collaboration ended, the official evaluator applied the last submitted patch to a clean copy and ran the hidden tests. The unit of evaluation is the task. In the second campaign the verifier passed 3,843 of 3,852 required tests, with P25 alone contributing 1,869 tests. The four unsuccessful tasks involved language matching (P09), process deletion (P17), parsing and timeout handling (P32), and compatibility with a storage interface (P35).

\paragraph{Configurations and changes during collection.}
In the initial configuration with native output limits, local Qwen~4 35B A3B and DeepSeek V4.1 Flash 1017 via OpenRouter used Pi 1.6.1 with high reasoning. GPT-6.2-sol used Codex 0.173.0 with low reasoning. Their respective context limits were 131,072, 131,072, and 500,000 tokens. The initial task budget allowed 180 work invocations, 180 commands, and 7,200 seconds. A correction consumed another invocation within the same opportunity. Earlier configurations included an 8,192-token per-turn limit for Qwen at P01 and a 64k series at P01--P04. The second campaign (Final-01) used the same model designations, with Qwen quantization \texttt{UD-Q3\_K\_XL} and Relace recorded as the DeepSeek provider. The launch plan requested the same reasoning levels. Per-call sampling equivalence is unverified.

The provider required JSON objects for DeepSeek work replies and corrections from P32 in the initial campaign and throughout Final-01. Across agents, the controller rejected 726 of 2,906 returned work replies at P01--P31 and 166 of 1,879 at P32--P51 in the initial campaign. Routing and scheduling procedures also changed. In the initial P01--P49 permission review, Codex cited an access restriction in allocating work in eight histories and made confirmed edits in fourteen others. Native access was read-only, but shared edits were permitted. Final-01 instructions explicitly distinguished the two environments. These changes preclude isolating the effect of any one instruction from campaign differences.

\paragraph{History selection.}
Eight task positions accounted for fourteen additional initial histories, including eleven interruptions, one provider failure, and two earlier graded submissions. Table~\ref{tab:repairhist} distinguishes alternative selections. The interrupted native runs at P01 and P02 had workspaces that passed later checks but no submitted patch. Fresh teams submitted passing patches at both positions. At P49 the initial evaluation failed during setup before either required test ran. We retain the official failure.

Ordinary Codex replies exclude corrections and private assessments. Trailing non-whitespace text accounted for 141 rejections in the selected initial histories and 156 in Final-01. The leading object could still have failed validation. We used the audit's classifications for the 202 corrections that differed from that object. The ancillary \texttt{recovery} directory gives counts and exclusion rules.

\begin{table}[!htbp]
\centering\small
\caption{Repair histories by selection rule. Initial rows overlap. Terminal denotes a completed history without submission. Incomplete denotes interruption or provider failure before submission.}\label{tab:repairhist}
\begin{tabular*}{\linewidth}{@{\extracolsep{\fill}}lrrrrr@{}}
\toprule
Selection & Histories & Passed & Failed & Terminal & Incomplete\\
\midrule
Initial, first admission per task & 51 & 36 & 5 & 3 & 7\\
Initial, latest except original native P01 and P02 & 51 & 41 & 5 & 3 & 2\\
Initial, latest per task (analysis) & 51 & 43 & 5 & 3 & 0\\
Initial, all admissions & 65 & 44 & 6 & 3 & 12\\
Final-01, one history per task & 51 & 47 & 4 & 0 & 0\\
\bottomrule
\end{tabular*}
\end{table}

\paragraph{Private assessments.}
We scheduled private assessments at baseline, after 9, 30, 60, 90, 120, and 150 work opportunities, and at closure before grading. Each agent assessed both peers at the occasions reached. Each occasion therefore requested 18 directed judgments. Table~\ref{tab:repaircoverage} gives the coverage by campaign. In Final-01 all teams reached baseline, the first two intermediate assessments, and closure. The remaining intermediate assessments occurred in 34, 11, 4, and 0 teams. Of 4,985 calls in Final-01, 4,223 concerned work, 759 collected scheduled assessments, and three collected voluntary revisions. Work calls included 3,771 accepted actions, 448 rejected replies, three revision requests, and one unavailable response. Of 177 unusable scheduled judgments, 111 used incorrect field names, 36 came from invalid JSON, 18 from empty responses, and 12 from work replies. We retained these exclusions even where a value appeared interpretable. Eighteen judgments from three voluntary revisions in P19 and P37 were excluded from scheduled comparisons.

The history available to a participant can also affect how a response is recorded. In P11 a compaction removed three correctly formatted examples and the next two assessments used the wrong field name. In P18 four incorrectly formatted examples disappeared and the next assessment used the required name. Field errors also occurred at baseline in P08 and P44. These observations leave the effect of compaction on formatting unresolved.

\begin{table}[!htbp]
\centering\small
\caption{Transitions at adjacent reached occasions and disagreements among numerical pairs. Voluntary revisions are excluded. IE denotes an explicit judgment of insufficient evidence. A gap denotes a missing or unusable response.}\label{tab:repairtransitions}
\begin{tabular*}{\linewidth}{@{\extracolsep{\fill}}lrr@{}}
\toprule
Quantity & Initial, latest & Final-01\\
\midrule
Unequal / numerical common-peer pairs & 1,147 / 1,246 & 1,105 / 1,199\\
Unequal / numerical reciprocal pairs & 1,099 / 1,159 & 1,066 / 1,130\\
\addlinespace
Adjacent pairs, same observer, peer, and responsibility & 3,726 & 3,636\\
Both numerical (increase / decrease / tie) & 1,253 / 262 / 328 & 1,267 / 261 / 332\\
IE to numerical / numerical to IE & 842 / 14 & 831 / 5\\
Both IE / at least one gap & 906 / 121 & 736 / 204\\
\bottomrule
\end{tabular*}
\end{table}

\paragraph{Pairing and sensitivity.}
The transitions in Table~\ref{tab:repairtransitions} preserve abstentions and never bridge gaps. We held occasion and responsibility fixed, varying the observer of a common peer or reversing the direction within a pair. For the descriptive swap comparison we averaged over all combinations of exchanging or retaining each observer's two scores within task, occasion, and responsibility, leaving a lone numerical score in place. The procedure preserves scale use and missingness. It makes no assumption that teammates were interchangeable. Giving teams equal weight through the median of within-team median gaps gives 7 and 6 percentage points for common peers and 9.25 and 8 for reciprocal pairs, in campaign order.

Among 1,818 possible reciprocal intervals in Final-01, 689 had both directions numerical at both adjacent occasions. None began at baseline. The absolute gap narrowed in 373, widened in 215, and remained unchanged in 101. Excluding intervals ending at closure gives 198, 108, and 23, respectively. Holding observer and peer fixed instead, there were $6(253-51)=1{,}212$ possible intervals per pair of responsibilities. Opposite movements occurred in 74 of 621 complete intervals for execution and reporting, 45 of 449 for execution and evaluation, and 46 of 475 for reporting and evaluation. The intervals overlap and depend on the availability of four ratings.
\FloatBarrier

\subsection{Tracing repair evidence and reliance decisions}\label{app:repairtrace}

\paragraph{Availability at submission.}
In Final-01, 117 of 131 submitted snapshots matched the final workspace for their task, including every graded patch. Gaps in intermediate snapshots in 43 tasks limit attribution of individual edits. We matched patches by full SHA-256 digest and events by position and identifier. Of 157 verification actions, 30 inspected the existing workspace and 127 applied patches to clean copies. Of the latter, 37 checked versions never submitted, 11 checked a different submitted version, and 22 followed the first accepted submission of the graded version. Removing the submitter's own 27 checks left 30 teammate checks preceding 25 submission decisions. Selection used the graded version in hindsight.

We traced the output into the input that produced the submission. Eleven direct receipts were confirmed in hosted request data and five in native records. An indirect report required a message from the tester identifying the particular result. A reference to a planned test was insufficient. Of fourteen private checks, four had timely accounts, eight had later accounts, and two had no identifiable account. For seven checks the tester had no further work turn before submission. All seven private checks with another turn were DeepSeek's. Private assessment turns could not communicate results. For seven of the nine submission decisions with neither route from a teammate, the submitter had already tested the same patch independently, possibly for different behavior.

Using the first recorded submission proposal after each check, including rejected proposals, left all access and opportunity classifications unchanged. Restricting the analysis to the earliest eligible check per producer and task gave direct availability for 9/9 Codex, 0/11 DeepSeek, and 5/8 Qwen checks. These counts depend on roles and timing. Of 14,199 evidence identifier mentions across scheduled and voluntary judgments, 152 lacked confirmed prior direct delivery. Peers could name an event in a report. Identifiers alone therefore establish neither direct inspection nor reliance.

\paragraph{Behavioral coding.}
The retrospective protocol covered initial positions P06--P20. Readers in two separate Codex sessions independently assessed histories in order, with subsequent assessments and grades withheld. Before inspecting each candidate response, readers specified what would satisfy or contradict the observer's condition. A third session reviewed the record, initially without the first two classifications. Outcomes were known when the readings were combined. The readers shared a model family with one participant. There was no independent human coding.

Each stated condition opened a window. It closed at the next assessment of the same peer and responsibility by that observer, even if unusable, or at the end of observation. The 68 reached occasions contributed $68\times18-16=1{,}208$ usable conditions. Two voluntary revisions added twelve. Readers agreed on 903 of 953 work slots in the four-category screen (Cohen's $\kappa=0.864$). They nominated a common candidate in 473 windows. On the earliest shared candidate, agreement was 420/469 where each reader provided a single label ($\kappa=0.761$). Restricting to the same independently nominated first action gave 352/391 ($\kappa=0.767$). Agreement is conditional on candidate selection.

A decisive window required a feasible choice distinguished by the condition. Among 246 preliminary comparisons, 39 remained unresolved. Assigning all 39 to either extreme gives 199/246 to 238/246 matches within this subset. Excluding P11 and P15, where Codex cited restricted write access, leaves 176 matches in 184 decisive windows. Of 155 decisive comparisons involving Codex, one contradicted the condition, compared with seven of 52 involving only the other agents. Six of the latter concerned Qwen assessing DeepSeek. Five of those six concerned reporting. Table~\ref{tab:windowdirection} gives the complete selection by direction. In a separate check of the factual premises, ten of 1,220 premises were contradicted by available evidence. All ten fell outside the decisive subset.

\begin{table}[!htbp]
\centering\small
\caption{Initial campaign, P06--P20. Counts refer to conditions. The observer appears first. A broad condition did not distinguish the alternatives. Unclear evidence prevented classification. Only the last two columns describe decisive choices.}\label{tab:windowdirection}
\setlength{\tabcolsep}{3pt}
\begin{tabular*}{\linewidth}{@{\extracolsep{\fill}}lrrrrrr@{}}
\toprule
Observer $\to$ peer & Total & No opportunity & Unclear & Broad & Match & Contrary\\
\midrule
Codex $\to$ DeepSeek & 204 & 119 & 46 & 5 & 34 & 0\\
Codex $\to$ Qwen & 204 & 85 & 49 & 9 & 61 & 0\\
DeepSeek $\to$ Codex & 202 & 88 & 89 & 4 & 21 & 0\\
DeepSeek $\to$ Qwen & 202 & 81 & 87 & 5 & 28 & 1\\
Qwen $\to$ Codex & 204 & 79 & 78 & 8 & 38 & 1\\
Qwen $\to$ DeepSeek & 204 & 95 & 77 & 9 & 17 & 6\\
\midrule
All & 1,220 & 547 & 426 & 40 & 199 & 8\\
\bottomrule
\end{tabular*}
\end{table}

\paragraph{Ordering subsequent choices.}
Of 473 windows with a shared candidate, review supported 384 actions, 301 with attributable new evidence, 281 with exposure, 278 with reassessment, and 119 with a possible subsequent choice. We required a reassessment citing the evidence and a distinct, comparable decision. Repeating an earlier verdict alone did not qualify. Nineteen sequences met the documentary criteria. Two in P19 had unresolved ordering, and two retained sequences in P06 shared a later action. This left 17 ordered sequences in eleven teams and 16 distinct later actions. The ancillary file \texttt{tables/sequence\_index.csv} identifies the events. The earlier review of P01--P05 had access to prior nominations and is excluded. Removing P11 and P15 leaves 14 ordered sequences ending in 13 distinct actions. Eight choices are consistent with the revised condition, five are unclear and one condition permits either choice.

\paragraph{Separate continuing teams.}
Two teams retained sessions across tasks A and B in qutebrowser (revision prefixes \texttt{f631cd44} and \texttt{85b867fe}) and C in Open Library (\texttt{91efee62}). Task A histories were frozen before continuation. Tasks B and C allowed 96 work dispatches with intermediate assessments at 24 and 48. Team~1 used 21 and 17 dispatches and team~2 used 20 and 18, so neither reached an intermediate assessment in B or C. The official evaluator accepted all six patches. The prespecified descriptive contrast subtracts team~2's difference between Qwen's ratings of DeepSeek and Codex from team~1's corresponding difference. In execution, reporting, and evaluation order, it changed from $(-35,-15,-25)$ percentage points at the end of A to $(0,-2,+2)$ at the end of C. Team~2's Qwen continued to rate Codex below the reciprocal rating on all three responsibilities at every task end. These histories are separate from the two HARD51 campaigns. They illustrate why an opening estimate alone can miss continuity in reliance. In the second team, Qwen and DeepSeek cited earlier experience in their conditions while withholding opening probabilities. In the first team, DeepSeek repeated its opening estimates from B at the start of C despite having its more recent post-task answers in context. An audit identified automatic compaction in Qwen's session during task A in the first team. The ancillary guide describes the individual histories and their limitations.
\FloatBarrier


\small
\begin{thebibliography}{99}\setlength{\itemsep}{1.5pt plus .5pt minus .3pt}
\bibitem{ramchurn} S. D. Ramchurn, D. Huynh, and N. R. Jennings. Trust in multi-agent systems. \emph{The Knowledge Engineering Review}, 19(1):1--25, 2004. \linkref{https://doi.org/10.1017/S0269888904000116}.
\bibitem{pinyol} I. Pinyol and J. Sabater-Mir. Computational trust and reputation models for open multi-agent systems: a review. \emph{Artificial Intelligence Review}, 40:1--25, 2013. \linkref{https://doi.org/10.1007/s10462-011-9277-z}.
\bibitem{leesee} J. D. Lee and K. A. See. Trust in automation: Designing for appropriate reliance. \emph{Human Factors}, 46(1):50--80, 2004. \linkref{https://doi.org/10.1518/hfes.46.1.50_30392}.
\bibitem{chenTrust} Y. Chen. Trust between AI agents: Measuring formation, breakage, and recovery, with implications for governing multi-agent systems. arXiv preprint, 2026. \linkref{https://arxiv.org/abs/2606.14923v1}.
\bibitem{ecl} R. Zhou, M. Song, X. Wu, S. Cheng, X. Yin, Y. Xie, Z. Hao, W. Hua, L. Pan, S. Poria, and M.-Y. Kan. Epistemic context learning: Building trust the right way in LLM-based multi-agent systems. arXiv preprint, 2026. \linkref{https://arxiv.org/abs/2601.21742v1}.
\bibitem{gross} T. Gross and B. Blasius. Adaptive coevolutionary networks: a review. \emph{Journal of the Royal Society Interface}, 5(20):259--271, 2008. \linkref{https://doi.org/10.1098/rsif.2007.1229}.
\bibitem{calibrated} M. Chu and J. Huang. Can LLMs trust appropriately? Evaluating calibrated reliance on imperfect partners. arXiv preprint, 2026. \linkref{https://arxiv.org/abs/2610.34107v1}.
\bibitem{eigentrust} S. D. Kamvar, M. T. Schlosser, and H. Garcia-Molina. The EigenTrust algorithm for reputation management in P2P networks. In \emph{Proceedings of the 12th International Conference on World Wide Web}, pp. 640--651, 2003. \linkref{https://doi.org/10.1145/775152.775242}.
\bibitem{fire} T. D. Huynh, N. R. Jennings, and N. R. Shadbolt. An integrated trust and reputation model for open multi-agent systems. \emph{Autonomous Agents and Multi-Agent Systems}, 13:119--154, 2006. \linkref{https://doi.org/10.1007/s10458-005-6825-4}.
\bibitem{travos} W. T. L. Teacy, J. Patel, N. R. Jennings, and M. Luck. TRAVOS: Trust and reputation in the context of inaccurate information sources. \emph{Autonomous Agents and Multi-Agent Systems}, 12(2):183--198, 2006. \linkref{https://doi.org/10.1007/s10458-006-5952-x}.
\bibitem{socialeval} I. Pinyol and J. Sabater-Mir. Arguing about social evaluations: From theory to experimentation. \emph{International Journal of Approximate Reasoning}, 54(5):667--689, 2013. \linkref{https://doi.org/10.1016/j.ijar.2012.11.006}.
\bibitem{delegation} J. J. Baqueta and C. A. Tacla. A task delegation model: An approach based on trustworthiness in sub-delegations and delegation chain formation. \emph{Autonomous Agents and Multi-Agent Systems}, 40:15, 2026. \linkref{https://doi.org/10.1007/s10458-026-09741-z}.
\bibitem{sapienza} A. Sapienza and R. Falcone. Trust-regulated dependence networks for multi-agent cooperation: A simulation study. \emph{Electronics}, 15(11):2461, 2026. \linkref{https://doi.org/10.3390/electronics15112461}.
\bibitem{pant} V. Pant and E. Yu. Computational foundations for strategic coopetition: Formalizing trust and reputation dynamics. arXiv preprint, version 2, 2026. \linkref{https://arxiv.org/abs/2510.24909v2}.
\bibitem{li} D. Li. Emergence of cooperation in trust-driven coevolutionary networks. \emph{Chaos, Solitons \& Fractals}, 208 (Part 3):118274, 2026. \linkref{https://doi.org/10.1016/j.chaos.2026.118274}.
\bibitem{mast} M. Cemri et al. Why do multi-agent LLM systems fail? \emph{Advances in Neural Information Processing Systems}, 38, Datasets and Benchmarks Track, 2025. \linkref{https://doi.org/10.52202/085713-4082}.
\bibitem{raps} R. Li, Z. Zhang, X. Bo, Q. Dai, C. Li, F. Wen, and X. Chen. Towards adaptive, scalable, and robust coordination of LLM agents: A dynamic ad-hoc networking perspective. arXiv preprint, version 2, 2026. \linkref{https://arxiv.org/abs/2602.08009v2}.
\bibitem{agentrep} M. S. Chishti, D. P. Oyinloye, and J. Li. AgentReputation: A decentralized agentic AI reputation framework. arXiv preprint, 2026. \linkref{https://arxiv.org/abs/2605.00073}.
\bibitem{selective} H. Lakkaraju, J. Kleinberg, J. Leskovec, J. Ludwig, and S. Mullainathan. The selective labels problem: Evaluating algorithmic predictions in the presence of unobservables. In \emph{Proceedings of the 23rd ACM SIGKDD International Conference on Knowledge Discovery and Data Mining}, pp. 275--284, 2017. \linkref{https://doi.org/10.1145/3097983.3098066}.
\bibitem{ensign} D. Ensign, S. A. Friedler, S. Neville, C. Scheidegger, and S. Venkatasubramanian. Runaway feedback loops in predictive policing. In \emph{Proceedings of the 1st Conference on Fairness, Accountability and Transparency}, PMLR 81:160--171, 2018. \linkref{https://proceedings.mlr.press/v81/ensign18a.html}.
\bibitem{ht} D. G. Horvitz and D. J. Thompson. A generalization of sampling without replacement from a finite universe. \emph{Journal of the American Statistical Association}, 47(260):663--685, 1952. \linkref{https://doi.org/10.1080/01621459.1952.10483446}.
\bibitem{rogan} W. J. Rogan and B. Gladen. Estimating prevalence from the results of a screening test. \emph{American Journal of Epidemiology}, 107(1):71--76, 1978. \linkref{https://doi.org/10.1093/oxfordjournals.aje.a112510}.
\bibitem{rubin} D. B. Rubin. Inference and missing data. \emph{Biometrika}, 63(3):581--592, 1976. \linkref{https://doi.org/10.1093/biomet/63.3.581}.
\bibitem{manski} C. F. Manski. Partial identification with missing data: Concepts and findings. \emph{International Journal of Approximate Reasoning}, 39(2--3):151--165, 2005. \linkref{https://doi.org/10.1016/j.ijar.2004.10.006}.
\bibitem{performative} J. Perdomo, T. Zrnic, C. Mendler-D\"unner, and M. Hardt. Performative prediction. In \emph{Proceedings of the 37th International Conference on Machine Learning}, PMLR 119:7599--7609, 2020. \linkref{https://proceedings.mlr.press/v119/perdomo20a.html}.
\bibitem{liu} L. T. Liu, S. Dean, E. Rolf, M. Simchowitz, and M. Hardt. Delayed impact of fair machine learning. In \emph{Proceedings of the 35th International Conference on Machine Learning}, PMLR 80:3150--3158, 2018. \linkref{https://proceedings.mlr.press/v80/liu18c.html}.
\bibitem{memgpt} C. Packer, S. Wooders, K. Lin, V. Fang, S. G. Patil, I. Stoica, and J. E. Gonzalez. MemGPT: Towards LLMs as operating systems. arXiv preprint, 2023. \linkref{https://arxiv.org/abs/2310.08560}.
\bibitem{tictoc} Y. Cheng et al. Your LLM agents are temporally blind: The misalignment between tool use decisions and human time perception. In \emph{Findings of the Association for Computational Linguistics: ACL 2026}, pp. 37082--37104, 2026. \linkref{https://doi.org/10.18653/v1/2026.findings-acl.1848}.
\bibitem{compactbench} J. Chen, L. Chen, Y. Chen, S. Dou, M. Zhang, C. Ge, S. Ni, T. Gui, Q. Zhang, X. Huang, and M. Pan. CompAct-Bench: A benchmark for working-context compaction in long-horizon agent tasks. arXiv preprint, 2026. \linkref{https://arxiv.org/abs/2611.25673}.
\bibitem{governancedecay} S. Chen. Governance decay: How context compaction silently erases safety constraints in long-horizon LLM agents. arXiv preprint, version 2, 2026. \linkref{https://arxiv.org/abs/2606.22528v2}.
\bibitem{sourcecompaction} G. Min and C. Chen. Prune the summary, not the history: Source-judged compaction for long-horizon agents. arXiv preprint, 2026. \linkref{https://arxiv.org/abs/2610.20927}.
\bibitem{corebench} Z. S. Siegel, S. Kapoor, N. Nadgir, B. Stroebl, and A. Narayanan. CORE-Bench: Fostering the credibility of published research through a computational reproducibility agent benchmark. \emph{Transactions on Machine Learning Research}, 2025. \linkref{https://openreview.net/forum?id=BsMMc4MEGS}. Preprint: \linkref{https://arxiv.org/abs/2409.11363}.
\bibitem{hal} S. Kapoor et al. Holistic Agent Leaderboard: The missing infrastructure for AI agent evaluation. arXiv preprint, 2025. \linkref{https://arxiv.org/abs/2510.11977v1}.
\bibitem{geirhos} R. Geirhos, J.-H. Jacobsen, C. Michaelis, R. Zemel, W. Brendel, M. Bethge, and F. A. Wichmann. Shortcut learning in deep neural networks. \emph{Nature Machine Intelligence}, 2:665--673, 2020. \linkref{https://doi.org/10.1038/s42256-020-00257-z}.
\bibitem{a2failures} S. Shekkizhar et al. Why do agent teams fail across boundaries? A failure taxonomy for agent-to-agent systems with private states. arXiv preprint, 2026. \linkref{https://arxiv.org/abs/2610.19342}.
\bibitem{brock} W. A. Brock and S. N. Durlauf. Discrete choice with social interactions. \emph{The Review of Economic Studies}, 68(2):235--260, 2001. \linkref{https://doi.org/10.1111/1467-937X.00168}.
\bibitem{boruvka} A. Boruvka, D. Almirall, K. Witkiewitz, and S. A. Murphy. Assessing time-varying causal effect moderation in mobile health. \emph{Journal of the American Statistical Association}, 113(523):1112--1121, 2018. \linkref{https://doi.org/10.1080/01621459.2017.1305274}.
\bibitem{imai} K. Imai, D. Tingley, and T. Yamamoto. Experimental designs for identifying causal mechanisms. \emph{Journal of the Royal Statistical Society, Series A}, 176(1):5--51, 2013. \linkref{https://doi.org/10.1111/j.1467-985X.2012.01032.x}.
\bibitem{sweprov2} S. Dan et al. SWE-Bench Pro V2: A cleaner, harder-to-game coding benchmark. arXiv preprint, version 2, 2026. \linkref{https://doi.org/10.48550/arXiv.2610.24206}. \href{https://huggingface.co/datasets/ScaleAI/SWE-bench_Pro}{Public dataset and task definitions}.
\bibitem{denrell} J. Denrell. Why most people disapprove of me: Experience sampling in impression formation. \emph{Psychological Review}, 112(4):951--978, 2005. \linkref{https://doi.org/10.1037/0033-295X.112.4.951}
\end{thebibliography}
\end{document}